\documentclass[a4paper,12pt,twoside,reqno]{amsart}

\usepackage[T1]{fontenc}
\usepackage[utf8]{inputenc}
\usepackage[english]{babel}

\usepackage[osf]{mathpazo}
\usepackage{eucal}
\usepackage{mathrsfs}
\usepackage{microtype}

\usepackage{amsmath,amssymb,amsthm}
\usepackage{mathtools}
\usepackage{esint}
\usepackage{upgreek}

\usepackage{graphicx}
\usepackage{array}
\usepackage{enumitem}
\usepackage{xcolor}
\usepackage{setspace}
\usepackage{tikz}
\usepackage{tikz-cd}
\usepackage{hyperref}
\usepackage{xfrac}
\allowdisplaybreaks

\makeatletter
\@ifundefined{CMcal}{\DeclareMathAlphabet{\CMcal}{OMS}{cmsy}{m}{n}}{}
\makeatother

\theoremstyle{plain}
\newtheorem{theorem}{Theorem}[section]
\newtheorem{corollary}[theorem]{Corollary}
\newtheorem{proposition}[theorem]{Proposition}
\newtheorem{lemma}[theorem]{Lemma}

\theoremstyle{definition}
\newtheorem{definition}[theorem]{Definition}
\newtheorem{assumption}[theorem]{Assumption}

\theoremstyle{remark}
\newtheorem{remark}[theorem]{Remark}

\numberwithin{equation}{section}
\numberwithin{figure}{section}
\numberwithin{table}{section}

\newcommand{\R}{\mathbb{R}}
\newcommand{\N}{\mathbb{N}}
\newcommand{\C}{\mathbb{C}}

\newcommand{\Z}{\mathbb{Z}}

\newcommand{\unit}{\boldsymbol{1}}

\newcommand{\s}[1]{\CMcal{#1}}

\newcommand{\bb}[1]{\mathscr{#1}}
\newcommand{\rr}[1]{\mathfrak{#1}}
\newcommand{\n}[1]{\mathbb{#1}}

\newcommand{\ketbra}[2]{|#1\rangle\langle#2|}
\newcommand{\expo}[1]{\,\mathrm{e}^{#1}\,}
\newcommand{\dd}{\,\mathrm{d}}
\newcommand{\ii}{\mathrm{i}}
\newcommand{\nnnorm}[1]{\lvert\hspace{-0.08em}\rvert\hspace{-0.08em}\rvert#1%
  \lvert\hspace{-0.08em}\rvert\hspace{-0.08em}\rvert}

\DeclarePairedDelimiter{\norm}{\lVert}{\rVert}

\newcommand{\virg}[1]{\lq\lq#1\rq\rq}
\newcommand{\ie}{\textsl{i.\,e.\,}}

\newcommand{\cf}{\textsl{cf}.\,}

\DeclareMathOperator{\Mat}{Mat}

\DeclareMathOperator{\re}{Re}

\DeclareMathOperator{\Ran}{Ran}

\DeclareMathOperator{\supp}{supp}

\DeclareMathOperator{\spec}{spec}
\DeclareMathOperator{\Aut}{Aut}

\DeclareMathOperator{\diam}{diam}
\DeclareMathOperator{\dist}{dist}

\newlength{\dhatheight}

\newcommand{\HH}{\s{H}}

\newcommand{\bk}{\mathbf{k}}

\newcommand{\bz}{\mathbf{z}}
\newcommand{\bl}{\mathbf{l}}

\newcommand{\bR}{\mathbf{R}}

\newcommand{\bx}{\mathbf{x}}

\newcommand{\ip}[2]{\langle #1, #2\rangle}
\newcommand{\ap}{\mathfrak{a}^{+}}
\newcommand{\am}{\mathfrak{a}^{-}}
\newcommand{\bp}{\mathfrak{b}^{+}}
\newcommand{\bmm}{\mathfrak{b}^{-}}
\newcommand{\Da}{\mathrm{D}_{\mathfrak a}}
\newcommand{\Db}{\mathrm{D}_{\mathfrak b}}
\newcommand{\Dd}{\mathrm{D}}
\newcommand{\lB}{\ell_{B}}
\newcommand{\eB}{\epsilon_{B}}

\newcommand{\bxi}{\boldsymbol{\xi}}
\newcommand{\bu}{\mathbf{u}}

\newcommand{\HHa}{\HH_{\mathfrak a}}
\newcommand{\HHb}{\HH_{\mathfrak b}}

\newcommand{\dGamma}{\mathrm{d}\Gamma}

\hypersetup{
  colorlinks=true,
  linkcolor=purple,
  citecolor=teal,
  urlcolor=blue,
  filecolor=magenta,
  breaklinks=true,
  bookmarksopen=true,
  pdftitle={Perturbed free magnetic dynamics},
  pdfauthor={Giuseppe De Nittis},
}

\newcommand{\bK}{\mathbf{K}}

\begin{document}

\title[Perturbed free magnetic dynamics]{Perturbed free magnetic dynamics}

\author[G. De~Nittis]{Giuseppe De Nittis}
\address[G. De~Nittis]{Facultad de Matem\'aticas \& Instituto de F\'isica,
  Pontificia Universidad Cat\'olica de Chile, Santiago, Chile.}
\email{gidenittis@uc.cl}
\date{\today}

\begin{abstract}
This is the third paper in a series on continuum fermion systems in a uniform magnetic field, described through the {\rm CAR} $C^*$-algebra generated by the magnetic coherent-state frame. In the second paper, we showed that the free dynamics generated by functions of the Landau Hamiltonian is \emph{strictly local}. Here, we introduce a bounded background potential and study the resulting perturbed dynamics. We establish its existence and show that it is generated by local Hamiltonians for arbitrary bounded potentials. Stronger assumptions are needed to obtain locality. Measuring phase-space distances with the \emph{cyclotron metric}, we prove a phase-space Combes--Thomas estimate which yields finite propagation speed for potentials with exponentially decaying Fourier transforms. Remarkably, the propagation velocity is uniform in the Landau level and proportional to the strength of the potential, thereby reproducing the scaling of the semiclassical drift. For potentials with stretched-exponential Fourier decay, we obtain a corresponding level-uniform stretched-exponential bound. These estimates lead to Lieb--Robinson bounds for local observables and show that the perturbed dynamics maps local observables into almost-local ones. Throughout, the non-orthogonality of the frame is handled through an explicit frame calculus.
\end{abstract}

\maketitle
\tableofcontents

\section{Introduction}\label{sec:intro}

Lieb and Robinson showed in 1972 that the dynamics of a quantum spin system with
short--range interactions propagates information with a finite group velocity
\cite{Lieb-Robinson}. The commutator of a time--evolved local observable with an observable
supported far away is exponentially small outside a \virg{light cone}, whose slope is the
\emph{Lieb--Robinson velocity}. The natural setting is that of the quasi--local algebra of the
lattice \cite{Bratteli-Robinson-1}. For more than three decades the bound received
comparatively little attention. Its systematic use began in the mid 2000s, when it was
recognized as the mechanism behind the exponential clustering of correlations in gapped
ground states \cite{Hastings-Koma,Nachtergaele-Sims}. Since then Lieb--Robinson bounds and the
associated quasi--local maps have become a standard instrument in the study of quantum
lattice systems \cite{Nachtergaele-Sims-Young}, and we refer to \cite{Chen-Lucas-Yin} for a
recent survey.

\smallskip

In the continuum the situation is different, since there is no lattice on which to measure
the support of an observable, and ultraviolet problems appear. Lieb--Robinson bounds have
been obtained for lattices of harmonic and anharmonic oscillators
\cite{Nachtergaele-Raz-Schlein-Sims}, which have unbounded local Hilbert spaces, and for
many--body fermions in $\R^d$ whose pair interaction is ultraviolet regularized
\cite{Gebert-Nachtergaele-Reschke-Sims,Hinrichs-Lemm-Siebert}. The regularization is not a
mere technicality. For a broad class of pair potentials the Heisenberg dynamics of continuum
fermions is not norm continuous and does not leave the {\rm CAR} algebra invariant
\cite{Siebert-discontinuity}, and it can be constructed as a group of automorphisms only on
an extension of the {\rm CAR} algebra \cite{Siebert-TL}. Very recently, a Lieb--Robinson
bound without ultraviolet cutoff has been proved for one--dimensional continuum fermions
with a smooth, bounded, finite--range pair potential, for initial states with controlled
local particle number and energy \cite{Lemm-Lu-Singh}. A different route, proposed in
\cite{BDN-LR}, is to \emph{induce} a lattice structure on the continuum from a
well--localized frame of the one--particle space, and to measure locality through the frame.
This is the route followed in the present series of works. In \cite{DeNittis-AQL} it was
shown that the magnetic coherent states of the two--dimensional Landau Hamiltonian, labelled
by a point of a spatial lattice and by a Landau level, endow the {\rm CAR} algebra of the
plane with an \emph{asymptotic quasi--local structure}. The local algebras are generated by
the field operators of the frame vectors. Since the frame is not orthogonal, local algebras
of disjoint regions do not graded--commute exactly, but only asymptotically. Nevertheless,
the {\rm CAR} algebra keeps the role of the quasi--local algebra, and inside it sits the
Fr\'echet $\ast$--algebra $\rr A_\infty$ of \emph{almost--local} observables, whose elements
are approximated by local ones faster than any inverse power of the size of the region. In
\cite{DeNittis-free} this framework was put in motion for the free dynamics, and a rigidity
principle emerged. A Bogoliubov dynamics preserves every local algebra if and only if its
one--body generator is a function of the Landau Hamiltonian, and such strictly local
dynamics have vanishing Lieb--Robinson velocity.

\smallskip

The purpose of this paper is to test the locality notion provided by the frame on the
simplest dynamics which does not preserve it. We consider the Landau Hamiltonian $h_B$ with
a chemical potential $\mu$ and a bounded real background potential $w$,
\[
h_{B,\mu,\varsigma}\;=\;h_B-\mu\unit+\varsigma w\;,
\]
and the Bogoliubov dynamics $\tau^\varsigma$ that it generates on the {\rm CAR} algebra
\cite{Araki}. The existence of this dynamics is trivial, since it is the second
quantization of a one--body unitary group. In the lattice theory, for general interactions,
Lieb--Robinson bounds are also the tool by which the infinite--volume dynamics is
constructed \cite{Nachtergaele-Sims-Young}. Here the dynamics is given for free, and the
question is a different one: whether the asymptotic quasi--local structure of the frame is
the right notion of locality, that is, whether it detects a finite propagation speed, a
Lieb--Robinson bound and the persistence of almost--locality along the time evolution. By the
rigidity principle $\tau^\varsigma$ does not preserve the local algebras for $\varsigma\neq0$,
so that every locality property has to be established on $\rr A_\infty$. Since the dynamics
is quasi--free, everything reduces to one--body estimates, and the answer depends only on the
interplay between the frame and the background perturbation. This makes the model a clean test case
before inter-particle interactions are switched on.

\smallskip

The problem raised in this work is not trivial for three reasons. The first is that the frame is not
orthogonal, so that every step in which a lattice argument would use orthogonality has to
be redone. The technical identities needed for this purpose are collected in a toolkit called \emph{frame calculus}. The
second, and more substantial, reason is that a potential which is local in the plane need
not be local in the frame. Locality in the frame is locality in phase space, and a local
potential couples distant Landau levels. If the energy separation is measured by the number
of Landau levels, as in \cite{DeNittis-AQL}, even a potential as simple as
\[
w_{\bk_0}(\bx)\;:=\;\cos(\bk_0\cdot\bx)\;,\qquad \bx\in\R^2
\] 
is not local. It becomes local if the energy separation is measured by
the difference of the cyclotron radii, in units of the magnetic length $\lB$. Since the
$r$--th Landau level has cyclotron radius $\sqrt{2r}\,\lB$, this amounts to saying that two
Landau levels $r$ and $r'$ are at distance $\sqrt2\,|\sqrt r-\sqrt{r'}|$, and not $|r-r'|$.
This leads to
the \emph{cyclotron metric} $d_\star$ on the index set of the frame (see Definition \ref{def:d-star}), which changes neither
the frame nor the algebra $\rr A_\infty$. The third reason is the price to pay: the cyclotron
metric has no bounded geometry, since about $\sqrt r$ Landau levels lie within unit distance
of the $r$--th one. An expansion of the propagator in the frame pays this factor at every
order, and produces a \virg{light cone} which opens like $\sqrt r$ at the $r$--th level. We avoid
this by estimating the propagator on the Hilbert space, before any expansion in the frame,
through a phase--space version of the Combes--Thomas estimate \cite{Combes-Thomas}.

\smallskip

Some properties hold for every bounded background perturbation. The algebra of local observables is a core
for the generator of $\tau^\varsigma$, and the dynamics is the limit of the dynamics generated
by the local Hamiltonians, uniformly on compact time intervals
(Theorem~\ref{theo:core-perturbed}). Moreover, over one cyclotron period the fast cyclotron
motion returns to the identity, up to parity and a gauge phase, so that the dynamics at
integer multiples of the period is the iteration of a single Floquet automorphism. To first
order in $\varsigma$ this automorphism is generated by the projection of $w$ on the Landau
levels, and distinct Landau levels are not coupled (Theorem~\ref{thm:floquet}).

\smallskip

Locality in the frame requires more. We call a potential \emph{admissible} if its matrix in
the dual frame decays in the cyclotron metric, and we show that this is the case whenever
the Fourier--Stieltjes measure of $w$ has an exponential or stretched--exponential tail
(Theorem~\ref{theo:fourier-admissible}). This includes band--limited, analytic periodic,
Gaussian and compactly supported Gevrey potentials. Admissibility has a natural reading in the
language of quantum lattice systems (Section~\ref{sub:interactions}). In the frame the second
quantization of $w$ is an interaction of range two, and admissibility controls the decay of
its pair terms. What is missing, compared with the lattice setting, is a uniform bound on
the terms acting on a single site, and the reason is again the lack of bounded geometry of the
cyclotron metric. The Fourier classes, in turn, do not bound sums of norms of
interaction terms. They control, in operator norm, the conjugation of $w$ by the phase--space
weight (Proposition~\ref{prop:conj-potential}), and it is this control that drives the
propagation estimates.

\smallskip

The main result is a level--uniform finite propagation speed. For a potential whose
Fourier--Stieltjes measure has an exponential moment, and for every rate $\lambda>0$ in an
interval fixed by that moment, we prove (Theorem~\ref{thm:light-cone})
\begin{equation}\label{eq:const_e}
\bigl|\ip{\chi_{\gamma'}}{\expo{\ii th_{B,\mu,\varsigma}}\chi_\gamma}\bigr|\;\leqslant\;
e_\lambda\;\expo{-\frac{\lambda}{2\sqrt2}\left[d_\star(\gamma,\gamma')-v_\lambda|t|\right]_+}\;,
\qquad e_\lambda\;:=\;1+\expo{\lambda^2}\;,
\end{equation}
uniformly in the Landau levels of the frame vectors $\chi_\gamma$ and $\chi_{\gamma'}$, where
$[x]_+:=\max\{x,0\}$. The velocity $v_\lambda$ is proportional to $|\varsigma|$ and
decreases, as $\lambda\downarrow0$, to a value $v_0$ which bounds the semiclassical
$\mathbf E\times\mathbf B$ drift speed in the background with the same scaling. For
potentials with a stretched--exponential tail, as the compactly supported Gevrey ones, the
same holds with a stretched--exponential decay and a region of non--decay which grows
superballistically (Theorem~\ref{thm:gevrey-cone}). Combined with the subspace coupling of
\cite{DeNittis-AQL}, this yields a Lieb--Robinson bound at the level of the CAR algebra
(Theorem~\ref{thm:pert-LR}), that is
\[
\bigl\|[\tau^\varsigma_t(A),B]_{\rm gr}\bigr\|\;\leqslant\;
\frac{2\pi\,|\Lambda_1|\,|\Lambda_2|}{\sqrt{m(\Lambda_1)\,m(\Lambda_2)}}\;
\norm A\,\norm B\;e_\lambda\,
\expo{-\frac{\lambda}{2\sqrt2}\left[d_\star(\Lambda_1,\Lambda_2)-v_\lambda|t|\right]_+}\;,
\]
for homogeneous observables $A$ and $B$ localized in finite regions $\Lambda_1$ and $\Lambda_2$, with
$m(\Lambda)$ the smallest eigenvalue of the local Gram matrix of the frame. The prefactor is
already present at $t=0$, as a consequence of the non--orthogonality of the frame, and does
not depend on the background. Finally, the dynamics maps local observables into almost--local
ones, with seminorms which grow polynomially in time (Theorem~\ref{thm:almost-local}). Here
a rotation trick replaces the factor exponential in $|\Lambda|$ of the expansion in ordered
monomials of \cite{DeNittis-AQL} by a polynomial one.

\smallskip

The answer to the question raised above is therefore positive. The asymptotic quasi--local
structure of the frame detects the finite propagation speed of the perturbed dynamics,
provided that distances in the energy direction are measured by the cyclotron radius, and
the velocity it detects has the physical scaling of the drift. Two limitations should be
mentioned. The propagation bounds are proved for the Fourier classes, not for all admissible
potentials. They rest on the representation of $w$ as a superposition of plane waves, which
allows the phase--space weight to be commuted through $w$, while admissibility controls the
matrix elements of $w$ only one at a time. Whether Lieb--Robinson bounds hold for every
admissible potential is an open question. Moreover, almost--locality is proved here as a
membership statement. Whether $\tau^\varsigma_t$ is a continuous automorphism of the
Fr\'echet algebra $\rr A_\infty$ remains open, as it does for the magnetic translations
\cite[Open Problem~4.17]{DeNittis-AQL}.

\smallskip

 \noindent
{\bf Organization of the paper.}
The paper is organized as follows. {\bf Section~\ref{sec:frames}} recalls the results of
\cite{DeNittis-AQL} and \cite{DeNittis-free}, and establishes the tensor factorization of the
frame and the frame calculus. {\bf Section~\ref{sec:d-phi}} introduces the reparametrizations of
the energy part of the metric, shows that the frame and the algebraic structures do not depend on them,
and fixes the cyclotron metric. {\bf Section~\ref{sec:perturbed}} introduces the admissible and the
Fourier--Stieltjes potentials, and proves the phase--space Combes--Thomas estimate.
{\bf Section~\ref{sec:background}} describes the background as an interaction and studies the
perturbed dynamics: local generation, stroboscopic structure, propagation bounds,
Lieb--Robinson bounds and almost--locality. {\bf Appendix~\ref{app:proofs}} collects all the proofs.

 \smallskip

 \noindent
{\bf Acknowledgements.}
The author gratefully acknowledges the support provided by the grant \emph{Fondecyt Regular - 1230032}. The author would also like to thank Sven Bachmann, Rahul Hingorani, Bruno Nachtergaele, Stefan Teufel for numerous stimulating and insightful discussions related to this work.

 \smallskip

 \noindent
{\bf Conflict of interest statement.}
 The author certifies that they have no affiliations with or involvement in any organization or entity with any financial interest (such as honoraria; educational grants; participation in speakers' bureaus; membership, employment, consultancies, stock ownership, or other equity interest; and expert testimony or patent-licensing arrangements), or non--financial interest (such as personal or professional relationships, affiliations, knowledge or beliefs) in the subject matter or materials discussed in this manuscript.

\smallskip

\noindent
{\bf Data availability statement.}
No datasets were generated or analyzed during the current study. The scripts used to perform the symbolic and numerical verifications supporting the results of this work are available from the author upon reasonable request.

\smallskip
\noindent
{\bf Use of artificial intelligence statement.}
During the preparation of this work, the author used Claude \emph{Opus 5.5} (Anthropic) to improve the linguistic quality, grammatical accuracy, and readability of the manuscript. The tool was also employed to cross-check the algebraic consistency and overall correctness of the calculations presented in the various theorems, as well as to support and streamline the bibliographic search process. All AI-generated outputs were subsequently thoroughly reviewed, independently verified, and edited by the author, who takes full responsibility for the mathematical accuracy, academic integrity, and final scientific content of the published article.

\section{Preliminaries}
\label{sec:frames}\label{sec:recap}

We recall the structural results of \cite{DeNittis-AQL} and \cite{DeNittis-free} on which
the present paper rests, and we add two elementary but crucial facts: the tensor
factorization of the magnetic frame (Lemma~\ref{lem:tensor}) and the frame calculus
(Lemma~\ref{lem:frame-calculus}).
The proofs of all the results stated in this section are deferred to Appendix~\ref{ap:proof_recap}.

\subsection{The magnetic frame}
\label{sub:landau}

On $\HH:=L^2(\R^2)$ the Landau Hamiltonian $ h_B:=\eB(\ap\am+\sfrac12)$ has spectrum
$\{\epsilon_r:=\eB(r+\sfrac12)\}_{r\in\N_0}$, with infinitely degenerate eigenspaces
$\HH_r:=\pi_r\HH$, called the Landau levels. Here $\pi_r$ denotes the Landau projection onto the level $r$ and $\lB$ is the magnetic length. The magnetic
translations $t_\bz$, with $\bz\in\R^2$,  
commute with $ h_B$ and satisfy
\begin{equation*}
t_\bz\,t_{\bz'}\;=\;\expo{-\frac{\ii}{2\lB^2}(\bz\times\bz')}\,t_{\bz+\bz'}\;,
\qquad t_\bz^*\;=\;t_{-\bz}\;.
\end{equation*}
The coherent states $\chi_{\bz,r}:=t_\bz\psi_{r,0}$ are eigenvectors of $ h_B$ according to 
$h_B\chi_{\bz,r}=\epsilon_r\chi_{\bz,r}$, with overlaps \cite[Lem.~2.4]{DeNittis-AQL}
\begin{equation}\label{eq:overlap}
\ip{\chi_{\bz,r}}{\chi_{\bz',r'}}\;=\;\delta_{r,r'}\,
\expo{\frac{\ii}{2\lB^2}(\bz\times\bz')}\,\expo{-\frac{|\bz-\bz'|^2}{4\lB^2}}\;.
\end{equation}
Sampling the centres on the lattice $\s L:=\ell_1\Z\times\ell_2\Z$ gives the index space
$\Gamma:=\s L\times\N_0\ni\gamma=(\bl,r)$, with metric
\begin{equation}\label{eq:Xi-22}
d(\gamma,\gamma')\;:=\;\tfrac{1}{\lB}|\bl-\bl'|_1+|r-r'|\;.
\end{equation}
We write $[\gamma]_r:=r$ for the energy label. The family $\{\chi_\gamma\}_{\gamma\in\Gamma}$
is an overcomplete frame if and only if the flux per cell is $f_B:=\ell_1\ell_2\lB^{-2}<2\pi$
\cite[Thm.~2.11]{DeNittis-AQL}, which we assume. 
The associated frame
bounds will be denoted as $0<c_-\leqslant c_+$.
The space $(\Gamma,d)$ is uniformly summable
and homogeneous of dimension $3$ \cite[Lem.~2.10]{DeNittis-AQL}, namely
\begin{equation}\label{eq:unif-summ-cos}
m_\epsilon\;:=\;\sup_{\gamma\in\Gamma}\sum_{\gamma'\in\Gamma}
\expo{-\epsilon\,d(\gamma,\gamma')}\;<\;\infty\;,\qquad\epsilon>0\;,
\end{equation}
and
\begin{equation}\label{eq:vol_boun}
|\Lambda|\;\leqslant\;{\rr V(\Lambda)}\;:=\;\kappa_B\bigl(1+\diam\Lambda\bigr)^3\;,
\qquad\Lambda\in\s P_f(\Gamma)\;.
\end{equation}
The frame is almost--orthogonal \cite[Prop.~2.15]{DeNittis-AQL}:
\begin{equation}\label{eq:magloc}
\bigl|\ip{\chi_\gamma}{\chi_{\gamma'}}\bigr|\;\leqslant\;g_\lambda\,
\expo{-\lambda\,d(\gamma,\gamma')}\;,\qquad g_\lambda\;:=\;\expo{2\lambda^2}\;,
\qquad\lambda>0\;.
\end{equation}

\smallskip

The synthesis operator $\Dd:\ell^2(\Gamma)\to\HH$ is defined by $\Dd e_\gamma:=\chi_\gamma$, with $e_\gamma$ the canonical basis of 
$\ell^2(\Gamma)$. The associated \emph{frame operator} is $S=\Dd\Dd^*\in\bb{B}(\HH)$ and the \emph{Gram operator} is $G:=\Dd^*\Dd\in\bb{B}(\ell^2(\Gamma))$. The frame
bounds  give $c_-\unit\leqslant S\leqslant c_+\unit$ and
$\spec(G)\subseteq\{0\}\cup[c_-,c_+]$, $0$ being an eigenvalue by overcompleteness. $S$
commutes with every $\pi_r$ \cite[Prop.~2.14]{DeNittis-AQL}, and the reconstruction
formula reads
\begin{equation}\label{eq:rec_can}
\psi\;=\;\sum_{\gamma\in\Gamma}\ip{S^{-1}\chi_\gamma}{\psi}\;\chi_\gamma\;,
\qquad
\imath_\Lambda\;:=\;\sum_{\gamma\in\Lambda}\ketbra{\chi_\gamma}{S^{-1}\chi_\gamma}\;,
\end{equation}
where the truncations 
$\imath_\Lambda$ converge strongly to $\unit$, together with their adjoints
\cite[Lem.~2.5]{DeNittis-AQL}. We denote by $G^+$ the (Moore--Penrose) pseudo--inverse of
$G$, and by $P_G:=GG^+$ the orthogonal projection onto $\Ran(G)=(\ker\Dd)^\perp$. The
canonical dual frame is $\{S^{-1}\chi_\gamma\}_{\gamma\in\Gamma}$. Its localization properties depend on $G^+$, as established in Lemma~\ref{lem:G-plus-loc} below.

\subsection{Canonical tensor factorization}
\label{sub:tens_fact}

The following factorization is implicit in the construction of \cite{DeNittis-AQL} and
will be used repeatedly. Let $\ap,\am$ be the cyclotron ladder operators, and $\bp,\bmm$
the guiding--centre ladder operators, so that $[\am,\ap]=[\bmm,\bp]=\unit$ and the two pairs
commute. Let $\psi_{n,m}$ be the orthonormal basis generated from $\psi_{0,0}$ by $\ap$
and $\bp$. We denote by $\rr{n}:=\ap\am$ and $\rr{m}:=\bp\bmm$ the number operators of the cyclotron
and of the guiding--centre oscillator, respectively, so that
$\rr{n}\,\psi_{n,m}=n\,\psi_{n,m}$ and $\rr{m}\,\psi_{n,m}=m\,\psi_{n,m}$. In particular
$h_B=\eB\bigl(\rr{n}+\sfrac12\unit\bigr)$, and $\rr n$ counts the Landau levels.
This basis identifies
\begin{equation}\label{eq:tensor}
\HH\;\simeq\;\HHa\otimes\HHb\;,\qquad \psi_{n,m}\;\mapsto\;|n\rangle\otimes|m\rangle\;,
\qquad \HHa\;\simeq\;\HHb\;\simeq\;\ell^2(\N_0)\;.
\end{equation}

\begin{lemma}\label{lem:tensor}
Let 
\[\Da(\zeta)
\;:=\;\expo{\zeta\ap-\overline\zeta\am}\;,\qquad
\Db(\xi)\;:=\;\expo{\xi\bp-\overline\xi\bmm}\;,
\]
$\zeta,\xi\in\C$, and for $\bz,\bk\in\R^2$ set
\begin{equation}\label{eq:xi-zeta}
\begin{aligned}
\xi_\bz\;&:=\;\frac{z_1+\ii z_2}{\sqrt2\,\lB}\;,\\
\zeta_\bk\;&:=\;\frac{\lB\,(k_1-\ii k_2)}{\sqrt2}\;,\qquad
\zeta'_\bk\;:=\;\xi_{\lB^2\bk^\perp}\;=\;\frac{\ii\lB\,(k_1+\ii k_2)}{\sqrt2}\;,
\end{aligned}
\end{equation}
with $\bk^\perp:=(-k_2,k_1)$, so that $|\xi_\bz|=\sfrac{|\bz|}{(\sqrt2\lB)}$ and
$|\zeta_\bk|=|\zeta'_\bk|=\sfrac{\lB|\bk|}{\sqrt2}$. Under \eqref{eq:tensor} one has: 
\begin{enumerate}[label=\emph{(\roman*)}]
\item  $t_\bz=\unit\otimes
\Db(\xi_\bz)$;
\item $\chi_{(\bl,r)}=|r\rangle\otimes g_{\bl}$, with $g_\bl:=\Db(\xi_\bl)|0\rangle$ a
coherent state of the guiding--centre oscillator;
\item  under the further
identification $\ell^2(\Gamma)\simeq\ell^2(\N_0)\otimes\ell^2(\s L)$ one has
$S=\unit\otimes S_{\rm gc}$ and $G=\unit\otimes G_{\rm gc}$, where
\[
S_{\rm gc}\;:=\;\sum_{\bl\in\s L}\ketbra{g_\bl}{g_\bl}\;,\qquad \text{and}\qquad [G_{\rm gc}]_{\bl,\bl'}\;:=\;\ip{g_\bl}{g_{\bl'}}\;,
\] and  in particular $S^{-1}$, $G^+$ and $P_G$
are energy--diagonal with \emph{level--independent} blocks;
\item for $\bk\in\R^2$, the plane wave splits as $\expo{\ii\bk\cdot\bx}=\Da(\zeta_\bk)\otimes\Db(\zeta_\bk')$.
\end{enumerate}
\end{lemma}

\smallskip

Item (iii) sharpens \cite[Prop.~2.14]{DeNittis-AQL} in the sense that not only does $S$ commute with the
Landau projections, it acts on all the levels by the same operator. Item (iv) is the
factorization of a plane wave into a cyclotron displacement and a guiding--centre
translation, and it is the reason why a plane wave displaces a frame vector by the same
amount $\lB|\bk|$ in the two directions of the cyclotron metric
(Definition~\ref{def:d-star}).

\smallskip

From \eqref{eq:overlap} and for $\gamma=(\bl,r)$ and
$\gamma'=(\bl',r')$ one has 
\begin{equation*}
\bigl[G\bigr]_{\gamma,\gamma'}\;=\;\delta_{r,r'}\;[G_{\rm gc}]_{\bl,\bl'}\;=\;\delta_{r,r'}\;
\expo{\frac{\ii}{2\lB^{2}}(\bl\times\bl')}\;
\expo{-\frac{1}{4\lB^{2}}|\bl-\bl'|^{2}}\;.
\end{equation*}

\subsection{The frame calculus}
\label{sub:frame-calculus}

For a bounded operator $x\in\bb{B}(\HH)$ we use three matrices on $\ell^2(\Gamma)$:
\begin{equation}\label{eq:three-matrices}
[x]^\circ\;:=\;\Dd^*x\Dd\;,\qquad N_x\;:=\;\Dd^*S^{-1}x\Dd\;,\qquad
W_x\;:=\;\Dd^*S^{-1}xS^{-1}\Dd\;,
\end{equation}
with entries $\ip{\chi_\gamma}{x\chi_{\gamma'}}$, $\ip{S^{-1}\chi_\gamma}{x\chi_{\gamma'}}$
and $\ip{S^{-1}\chi_\gamma}{xS^{-1}\chi_{\gamma'}}$ respectively. The first is the
\emph{frame matrix}, for which explicit formulas are available (Lemma~\ref{lem:planewave}).
The second is the \emph{transfer matrix}, which describes the action of $x$ on the frame, namely
\begin{equation}\label{eq:ac_on_fr}
x\chi_{\gamma'}\;=\;\sum_{\gamma\in\Gamma}[N_x]_{\gamma,\gamma'}\chi_\gamma\;.
\end{equation}
The third is the
\emph{dual matrix}, which gives the hopping coefficients of \cite{DeNittis-free}. The same
definitions apply to unbounded operators $x$ with $\{\chi_\gamma,S^{-1}\chi_\gamma\}\subset\s D(x)$ (magnetic compatibility condition).

\begin{lemma}\label{lem:frame-calculus}
The following identities hold:
\begin{enumerate}[label=\emph{(\roman*)}]
\item $\Dd^*S^{-1}=G^+\Dd^*$, $S^{-1}\Dd=\Dd G^+$, and $\Dd G^+\Dd^*=\unit$;
\item $N_x=G^+[x]^\circ$, $W_x=G^+[x]^\circ G^+$ and $[x]^\circ=GW_xG$;
\item the mapping $x\mapsto N_x$ is an algebra homomorphism, $N_{xy}=N_xN_y$, with 
\[N_{\unit}\;=\;P_G\;,\qquad
N_x=P_GN_x=N_xP_G\;;
\]
\item $[xy]^\circ=[x]^\circ\,G^+\,[y]^\circ$ and $W_{xy}=W_x\,G\,W_y$.
\end{enumerate}
\end{lemma}

\smallskip

In a lattice (orthonormal) basis all the three matrices coincide and all the identities
are trivial. Items (iii) and (iv) are the frame version of the  correspondence between the matrix of a product and the
product of the matrices. The following result is a direct consequence.
\begin{corollary}\label{cor:ineq:1}
For every ${\bf c}\in\ell^2(\Gamma)$ one has $\|\Dd{\bf c}\|^2\leqslant c_+\|{\bf c}\|^2$. Moreover,  for every
$\psi\in\HH$ and $\Lambda\subseteq\Gamma$ one gets
\[
\bigl\|(\unit-\imath_\Lambda)\psi\bigr\|^2\;\leqslant\;c_+\sum_{\gamma\notin\Lambda}
\bigl|\ip{S^{-1}\chi_\gamma}{\psi}\bigr|^2\;.
\]
\end{corollary}

\smallskip

Since $\gamma\mapsto \ip{S^{-1}\chi_\gamma}{\psi}$ is in $\ell^2(\Gamma)$,
the right--hand side tends to $0$ along any increasing exhaustion of $\Gamma$, which
recovers the strong convergence $\imath_\Lambda\to\unit$ of \cite[Lem.~2.5]{DeNittis-AQL}. The
bound on $\Dd$ cannot be reversed: $\Dd$ has a non--trivial kernel, because the frame is
overcomplete, so $\norm{\Dd{\bf c}}$ admits no lower bound in terms of $\norm{\bf c}$. As a consequence,  the tail of an expansion can be bounded from above, never from
below.

\subsection{The asymptotic quasi--local structure}
\label{sub:frechet-recall}

On the {\rm CAR} algebra $\rr A\equiv\rr A(\HH)$ every unitary $u$ induces the Bogoliubov
automorphism $\alpha_u(a(\phi)):=a(u\phi)$. We denote by $\vartheta_\theta$ the gauge group and by
$\sigma=\vartheta_\pi$ the parity. The frame field operators $a_\gamma:=a(\chi_\gamma)$ satisfy
\begin{equation*}
\{a_\gamma,a^*_{\gamma'}\}\;=\;\ip{\chi_\gamma}{\chi_{\gamma'}}\,\unit\;,
\qquad\{a_\gamma,a_{\gamma'}\}\;=\;0\;.
\end{equation*}
The local algebras $\rr A_\Lambda:=\rr A(\HH_\Lambda)=C^*(\{a_\gamma\}_{\gamma\in\Lambda})
\simeq\Mat_{2^{|\Lambda|}}(\C)$, $\Lambda\in\s P_f(\Gamma)$, generate the dense subalgebra
$\rr A_{\rm loc}$ \cite[Lem.~2.13]{DeNittis-AQL}. Observables
in disjoint regions graded--commute only asymptotically. For $\Lambda_1,\Lambda_2\in\s P_f
(\Gamma)$ let $\pi_{\Lambda_j}$ be the orthogonal projection onto $\HH_{\Lambda_j}:={\rm span}\{\chi_\gamma\;|\;\gamma\in\Lambda_j\}$. We denote by
$\delta(\Lambda_1,\Lambda_2):=\|\pi_{\Lambda_2}\pi_{\Lambda_1}\|$
the subspace angle between $\HH_{\Lambda_1}$ and $\HH_{\Lambda_2}$, and let $m(\Lambda)>0$ be the smallest
eigenvalue of the local Gram matrix $G_\Lambda=[\ip{\chi_\gamma}{\chi_{\gamma'}}]_{\gamma,
\gamma'\in\Lambda}$.

\begin{proposition}[{\cite[Prop.~3.8, Lem.~3.9, Prop.~3.10]{DeNittis-AQL}}]
\label{prop:subspace-coupling}
Let $V_1,V_2\subset\HH$ be finite--dimensional subspaces with orthogonal projections
$\pi_{V_1},\pi_{V_2}$, and dimensions $d_{V_1},d_{V_2}$, respectively. Let $A\in\rr A(V_1)$, $B\in\rr A(V_2)$ be homogeneous. Then
\begin{equation}\label{eq:almost-comm-gr-delta}
\bigl\|[A,B]_{\rm gr}\bigr\|\;\leqslant\;2\pi\,\min\{d_{V_1},d_{V_2}\}\;
\norm A\,\norm B\;\bigl\|\pi_{V_2}\pi_{V_1}\bigr\|\;.
\end{equation}
For $V_j=\HH_{\Lambda_j}$ and every $\lambda>0$,
\begin{equation*}
\bigl\|\pi_{\Lambda_2}\pi_{\Lambda_1}\bigr\|\;=\;\delta(\Lambda_1,\Lambda_2)\;\leqslant\;g_\lambda\,
\sqrt{\frac{|\Lambda_1||\Lambda_2|}{m(\Lambda_1)\,m(\Lambda_2)}}\;
\expo{-\lambda\,d(\Lambda_1,\Lambda_2)}\;,
\end{equation*}
and $m(\Lambda+(\bl,0))=m(\Lambda)$ for $\bl\in\s L$.
\end{proposition}

\smallskip

The proof of \cite[Prop.~3.8]{DeNittis-AQL} uses only that $\HH_{\Lambda_1}$ and
$\HH_{\Lambda_2}$ are finite--dimensional subspaces, and gives the factor $2\pi\min\{d_{V_1},d_{V_2}\}$ which can be weakened by the estimate $\min\{x,y\}\leqslant\sqrt{xy}$. This is the form
\eqref{eq:almost-comm-gr-delta} in which it will be applied in the following. 
Since the frame is overcomplete,
$\inf_\Lambda m(\Lambda)=0$.
However, the precise dependence of $m(\Lambda)$ on 
$|\Lambda|$ is an open question (see \cite[Open Problem~3.12]{DeNittis-AQL}).

\smallskip

The trace--preserving conditional expectations $\n E_\Lambda:\rr A\to\rr A_\Lambda$ are
unital completely positive projections of norm one, bimodule maps over $\rr A_\Lambda$,
tower compatible \emph{on nested regions} \cite[Prop.~4.3]{DeNittis-AQL}. They act on the
generators by $\n E_\Lambda(a^\sharp(\phi))=a^\sharp(\pi_\Lambda\phi)$
\cite[Lem.~4.4]{DeNittis-AQL}, and commute with every trace--preserving automorphism that
maps $\rr A_\Lambda$ onto some $\rr A_{\Lambda'}$, in the form $\alpha\circ\n E_\Lambda=\n
E_{\Lambda'}\circ\alpha$ \cite[Lem.~4.6]{DeNittis-AQL}. With the balls
$\Lambda_n(\gamma_0):=\{\gamma\,|\,d(\gamma,\gamma_0)\leqslant n\}$, the almost--local
seminorms are
\begin{equation}\label{eq:norm_p}
\norm{A}_{k,\gamma_0}\;:=\;\norm A+\sup_{n\in\N_0}
\bigl\|A-\n E_{\Lambda_n(\gamma_0)}(A)\bigr\|\,(1+n)^k\;,\qquad k\in\N_0\;,
\end{equation}
and are  equivalent for different base points
\cite[Lem.~4.8]{DeNittis-AQL}. We write $\norm{\,\cdot\,}_k:=\norm{\,\cdot\,}_{k,0}$ and
$\rr A_k$ for the set where it is finite. The almost--local algebra defined by $\rr
A_\infty:=\bigcap_{k\in\N_0}\rr A_k$ is a Fr\'echet $\ast$--algebra containing $\rr A_{\rm loc}$
densely. Moreover, $\norm{AB}_k\leqslant5\norm A_k\norm B_k$ and
$\norm{A-\n E_{\Lambda_n}(A)}_k\leqslant\sfrac{2}{1+n}\norm A_{k+1}$
\cite[Thm.~4.9]{DeNittis-AQL}.

\medskip

The magnetic translations lift to automorphisms $\alpha_\bz(a(\phi)):=a(t_\bz\phi)$. For
$\bl\in\s L$, $\alpha_\bl(\rr A_\Lambda)=\rr A_{\Lambda+(\bl,0)}$ and $\alpha_\bl$ is
an isometry of the seminorms up to a shift of the base point \cite[Lem.~4.11]
{DeNittis-AQL}. For general $\bz$ one only knows $\alpha_\bz(\rr A_{\rm loc})\subset\rr
A_\infty$, with local bounds \cite[Lem.~4.14, Lem.~4.15]{DeNittis-AQL}. Whether
$\alpha_\bz$ is a continuous automorphism of the Fr\'echet algebra $\rr A_\infty$
is an open question (see
\cite[Open Problem~4.17]{DeNittis-AQL}). The $C^*$-dynamical system given by $\rr A$ and the magnetic translations is
graded asymptotically abelian \cite[Thm.~1.4]{DeNittis-AQL}.

\subsection{Free dynamics and strictly local dynamics}
\label{sec:free}

A self--adjoint $h$ generates the Bogoliubov dynamics
$\tau_t(a(\phi)):=a(\expo{\ii th}\phi)$. The Liouvillian $\n{L}$ which generates the dynamics according to  $\tau_t=\expo{\ii t\n{L}}$ acts as
$\n{L}(a(\phi))=-a(h\phi)$ for $\phi\in\s D(h)$. The 
one-particle Hamiltonian $h$
 is called \emph{magnetically compatible}
\cite[Ass.~3.3]{DeNittis-free} if $\{\chi_\gamma,S^{-1}\chi_\gamma\}_{\gamma\in\Gamma}\subset
\s{D}(h)$. For such $h$ the hopping coefficients and the local Hamiltonians are
\begin{equation}\label{eq:hopp_coef}
H^{\Lambda}\;:=\;\sum_{\gamma,\gamma'\in\Lambda}h(\gamma,\gamma')\,a^{*}_\gamma
a_{\gamma'}\;,\qquad h(\gamma,\gamma')\;:=\;[W_h]_{\gamma,\gamma'}\;.
\end{equation}
The associated local dynamics are
\begin{equation*}
\tau^{\Lambda}_t(A)\;:=\;\expo{\ii tH^{\Lambda}}A\,\expo{-\ii tH^{\Lambda}}\;,\qquad A\in\rr A\;.
\end{equation*}

\begin{proposition}[{\cite[Prop.~3.6, Thm.~3.7]{DeNittis-free}}]\label{lem:cardine-gen}
Let $h$ be magnetically compatible with
\begin{equation}\label{eq:hip_conv}
\lim_{\Lambda\nearrow\Gamma}\,\bigl\|h(\imath_\Lambda^{*}-\unit)\chi_{\gamma}\bigr\|\;=\;0\;,
\qquad\gamma\in\Gamma\;.
\end{equation}
Then $\lim_\Lambda[H^{\Lambda},A]=\n{L}(A)$ for $A\in\rr{A}_{\mathrm{loc}}$. If moreover
$\rr{A}_{\mathrm{loc}}$ is a core for $\n{L}$, then the family $\{H^{\Lambda}\}_{\Lambda\in\s P_f(\Gamma)}$ is a $0$--chain
realizing $\n{L}$,  and in turn $\tau^{\Lambda}_t(A)\to\tau_t(A)$ in norm for every $A\in\rr{A}$,
uniformly for $t$ in compact intervals.
\end{proposition}

The convergence is not uniform on $\R$ \cite[Rem.~3.8]{DeNittis-free}. Let $\bb{M}_B$ be the
class of the self--adjoint operators $f( h_B)$ with $f$ real and Borel.

\begin{theorem}[Rigidity {\cite[Thm.~4.4, Prop.~4.7, Prop.~4.8]{DeNittis-free}}]
\label{theo:rigidity}
The Bogoliubov dynamics of a magnetically compatible $h$ preserves every $\rr A_\Lambda$ if
and only if $h\in\bb{M}_B$. In that case, for $h=f( h_B)$ one has
$\tau_t(a_{(\bl,r)})=\expo{-\ii tf(\epsilon_r)}a_{(\bl,r)}$ and $\rr{A}_{\mathrm{loc}}$ is a
core for $\n{L}$. Moreover,  $\tau_t$ restricts to an isometry of every seminorm \eqref{eq:norm_p},
so that $\tau_t\in\Aut(\rr A_\infty)$. If moreover $|f(\epsilon_r)|\leqslant c(1+r)^{m}$,
then $\rr{A}_\infty$ is a core for $\n{L}$ and $\n L$ is Fr\'echet continuous on $\rr
A_\infty$.
\end{theorem}

For $h_{B,\mu}= h_B-\mu\unit$ the dynamics $\tau_{B,\mu}$ is periodic up to the gauge
group, $\tau_{B,\mu,T}=\sigma\circ\vartheta_{-\mu T}$ with $T=\sfrac{2\pi}{\eB}$
\cite[Prop.~4.10]{DeNittis-free}, and every strictly local dynamics has vanishing
Lieb--Robinson velocity: $\|\{\tau_t(a_\gamma),a^*_{\gamma'}\}\|=|\ip{\chi_\gamma}
{\chi_{\gamma'}}|$ for all $t$. The hopping coefficients of $h=f(h_B)$ are
$h(\gamma,\gamma')=\delta_{r,r'}f(\epsilon_r)[G^+]_{\gamma,\gamma'}$
\cite[Lem.~4.11]{DeNittis-free}, with $G^+$ energy--diagonal by Lemma~\ref{lem:tensor}.

\section{Reparametrization of the energy metric}
\label{sec:d-phi}

The metric \eqref{eq:Xi-22} measures the separation of two frame vectors by the
number of Landau levels between them. That is a choice, and not the only natural
one. Since  the frame vector $\chi_{(\bl,r)}$ is concentrated on a cyclotron orbit of
radius $\sqrt{2r}\,\lB$, one may just as well measure the separation by the
difference of the \emph{radii}. The estimates of Section~\ref{sec:perturbed} will
turn out to require precisely this, for reasons that are quantitative and have
nothing to do with the operator--algebraic set--up.
The purpose of this section is to make the choice harmless. We single out the
class of admissible reparametrizations, we show
that the \emph{frame} structure is strictly independent of the choice  and that the \emph{algebraic} structure
of Section~\ref{sub:frechet-recall}  is likewise unaffected. 
The proofs of all the results stated in this section are deferred to Appendix~\ref{ap:proof_S0}.

\subsection{Allowed reparametrizations of the metric}
\label{sub:d-phi-allowed}
We first fix the class of admissible reparametrizations of the energy label.

\begin{definition}[Reparametrized metric]\label{def:d-phi}
Let $\phi:\N_0\to[0,\infty)$ satisfy
\begin{enumerate}[label={($\phi$\arabic*)}]
\item $\phi(0)=0$ and $\phi$ is strictly increasing;
\item the increments $\theta_r:=\phi(r+1)-\phi(r)$ are bounded with
\[
\theta_{\max}\;:=\;\sup_{r\in\N_0}\theta_r\;<\;\infty\;;
\]
\item $\phi$ is bounded below by a positive power, namely there are $c_\phi>0$ and
$\alpha\in(0,1]$ with $\phi(r)\geqslant c_\phi\bigl((1+r)^{\alpha}-1\bigr)$ for
every $r\in\N_0$.
\end{enumerate}
The associated \emph{reparametrized metric} on $\Gamma$ is
\begin{equation}\label{eq:d-phi}
d_{\phi}(\gamma,\gamma')\;:=\;\frac{1}{\lB}\bigl|\bl-\bl'\bigr|_{1}
\;+\;\bigl|\phi(r)-\phi(r')\bigr|\;,
\qquad\gamma=(\bl,r)\,,\ \gamma'=(\bl',r')\;.
\end{equation}
The original metric \eqref{eq:Xi-22} is the case $\phi(r)=r$, for which
$\theta_{\max}=1$ and $\alpha=1$.
\end{definition}

\smallskip

Condition {($\phi$1)} is what makes
\eqref{eq:d-phi} a metric, {($\phi$2)} what keeps it dominated by $d$ defined by \eqref{eq:Xi-22}, and
{($\phi$3)} what keeps the index space summable. In particular {($\phi$2)}
forces $\alpha\leqslant1$ in \emph{($\phi$3)}. It is worth noting that all the admissible
reparametrizations lie on one side of $d$, which is the extreme
admissible case.

\smallskip

For the next result we will need the \emph{generalized inverse} of $\phi$ 
\begin{equation}\label{eq:phi-inverse}
\phi^{-1}(s)\;:=\;\max\bigl\{r\in\N_0\;|\;\phi(r)\leqslant s\bigr\}\;
\qquad s\geqslant0\;.
\end{equation}
In fact,
since $\phi(0)=0$ and $\phi(r)\to\infty$ by {($\phi$3)}, $\phi^{-1}$
is well defined, non--decreasing, and satisfies $\phi^{-1}(\phi(r))=r$ for every
$r\in\N_0$ by the strict monotonicity {($\phi$1)}.

\begin{lemma}\label{lem:d-phi-geometry}
Under \emph{($\phi$1)--($\phi$3)} the function \eqref{eq:d-phi} is a metric on
$\Gamma$, invariant under the lattice translations
$\gamma\mapsto\gamma+(\bl,0)$. Moreover the following properties hold:
\begin{enumerate}[label=\emph{(\roman*)}]
\item \textup{(}domination\textup{)}
\[
d_{\phi}(\gamma,\gamma')\;\leqslant\;\max\{1,\theta_{\max}\}\,d(\gamma,\gamma')\;,
\qquad\forall\,\gamma,\gamma'\in\Gamma\;;
\]
\item \textup{(}comparison of balls\textup{)} writing
\[
\Lambda^{\phi}_{k}(\gamma_0)\;:=\;\{\gamma\,|\,d_{\phi}(\gamma,\gamma_0)\leqslant k\}\;,
\qquad\gamma_0\;=\;(\bl_0,r_0)\;,
\]
one has
\begin{equation}\label{eq:ball-comparison}
\Lambda_{k}(\gamma_0)\;\subseteq\;\Lambda^{\phi}_{\,\max\{1,\theta_{\max}\}k}(\gamma_0)\;,
\qquad
\Lambda^{\phi}_{k}(\gamma_0)\;\subseteq\;\Lambda_{\psi(k,r_0)}(\gamma_0)\;,
\end{equation}
where
\[
\psi(k,r_0)\;:=\;k+\phi^{-1}\bigl(\phi(r_0)+k\bigr)
\;\leqslant\;c\,(1+k)^{\frac{1}{\alpha}}\,(1+r_0)^{\frac{1}{\alpha}}\;,
\]
with $c\equiv c(\alpha,c_{\phi},\theta_{\max})$;
\item \textup{(}volume growth and summability\textup{)} there is
$\kappa_{\phi}>0$ such that, for all $\gamma=(\bl,r)$ and all $\rho\geqslant0$,
\begin{equation}\label{eq:vol-phi}
\left|\bigl\{\gamma'\,|\,d_{\phi}(\gamma,\gamma')\leqslant\rho\bigr\}\right|\;\leqslant\;
\kappa_{\phi}\,(1+\rho)^{2+\frac{1}{\alpha}}\,(1+r)^{\frac{1}{\alpha}}\;,
\end{equation}
and consequently, for every $\epsilon>0$,
\begin{equation}\label{eq:unif-summ-phi}
m^{\phi}_{\epsilon}(\gamma)\;:=\;\sum_{\gamma'\in\Gamma}
\expo{-\epsilon\,d_{\phi}(\gamma,\gamma')}\;\leqslant\;
c_{\epsilon}\,(1+r)^{\frac{1}{\alpha}}\;<\;+\infty\;,
\end{equation}
with $c_{\epsilon}=O(\epsilon^{-3-\sfrac{1}{\alpha}})$.
\end{enumerate}
\end{lemma}

\smallskip

The three items of Lemma~\ref{lem:d-phi-geometry} are uniform in the lattice
label and degrade in the energy one. In fact  $(\Gamma,d_{\phi})$ is homogeneous under the lattice, by the
invariance under lattice translations, but it is not homogeneous in the energy
direction. The pointwise domination {(i)}, and with it the first inclusion
of {(ii)}, is therefore uniform, whereas the reverse inclusion of
{(ii)} and the two weights of {(iii)} are not.

\smallskip

It is convenient to give the exponent of the weight a name of its own. We write
$\varkappa=\varkappa(\phi)\geqslant0$ for the least exponent for which
\eqref{eq:vol-phi} and \eqref{eq:unif-summ-phi} hold with $(1+r)^{\varkappa}$ in
place of $(1+r)^{\sfrac1\alpha}$, so that item {(iii)} of
Lemma~\ref{lem:d-phi-geometry} provides the bound
\begin{equation}\label{eq:kappa-bound}
\varkappa\;\leqslant\;\frac{1}{\alpha}\;,
\end{equation}
while $\varkappa=0$ is the case in which no weight is needed at all. The
inequality \eqref{eq:kappa-bound} is in general strict, and for the choice that
will be made in Section~\ref{sub:cyclotron} it is strict by a factor of four.
In fact for $\alpha=\sfrac12$ the saturated bound gives the weight $(1+r)^{2}$, against
the exact $(1+r)^{\sfrac12}$ of Lemma \ref{lem:star-volume}. The loss comes from two
one--sided estimates, the replacement of $\phi(r_{0})$ by $\theta_{\max}r_{0}$ and
the bound on the number of levels in a ball by $\phi^{-1}$ evaluated at the upper
endpoint alone.

\smallskip

Equations \eqref{eq:vol-phi} and \eqref{eq:unif-summ-phi} are the
reparametrized versions of the two geometric inputs \eqref{eq:unif-summ-cos} and
\eqref{eq:vol_boun} of $(\Gamma,d)$. Restated for finite subsets in the form of \eqref{eq:vol_boun}, item
{(iii)} reads
\begin{equation}\label{eq:vol-phi-set}
|\Lambda|\;\leqslant\;{\rr V_{\phi}(\Lambda)}\;:=\;
\kappa_{\phi}\bigl(1+\diam_{\phi}\Lambda\bigr)^{2+\frac{1}{\alpha}}\,
\bigl(1+\underline r_{\Lambda}\bigr)^{\varkappa}\;,
\qquad \underline r_{\Lambda}\;:=\;\min_{\gamma\in\Lambda}\,[\gamma]_{r}\;,
\end{equation}
for $\Lambda\in\s P_f(\Gamma)$, where $[\gamma]_{r}$ denotes the $r$-component of $\gamma$.
The raising of the exponent from $3$ to $2+\sfrac1\alpha$ is immaterial (a
homogeneity dimension is only a number). What is not immaterial is the second factor which implies that  the bound
depends on {where} $\Lambda$ sits in the energy direction, and not only on its
size. 
For a generic reparametrization $(\Gamma,d_{\phi})$ therefore still has
polynomial volume growth, but it no longer satisfies the uniform summability
\eqref{eq:unif-summ-cos}, nor is it homogeneous in the sense of
\eqref{eq:vol_boun}, where the bound on the balls is uniform in the centre and not
merely polynomial at each fixed centre. This can be expressed by saying that $(\Gamma,d_{\phi})$ generically fails to have \emph{bounded
geometry}. The failure is intrinsic, and is governed by a single quantity.
 
\begin{lemma}\label{lem:bounded-geometry}
Let $\phi$ satisfy \emph{($\phi$1)--($\phi$3)} and set
\begin{equation*}
\delta_{\phi}\;:=\;\sup_{r\in\N_0}\;
\left|\bigl\{r'\in\N_0\ \bigl|\ \bigl|\phi(r')-\phi(r)\bigr|\leqslant1\bigr\}\right|\;,
\end{equation*}
the \emph{density of the Landau levels in the coordinate $\phi$}. The following are
equivalent:
\begin{enumerate}[label=\emph{(\alph*)}]
\item $(\Gamma,d_{\phi})$ satisfies the uniform summability
\eqref{eq:unif-summ-cos}, that is $\sup_{\gamma}(m^{\phi}_{\epsilon}(\gamma))<\infty$ for
every $\epsilon>0$;
\item $(\Gamma,d_{\phi})$ is homogeneous of dimension $3$ in the sense of
\eqref{eq:vol_boun}, that is there is $\kappa>0$ with
$|\Lambda|\leqslant\kappa\,(1+\diam_{\phi}\Lambda)^{3}$ for every
$\Lambda\in\s P_f(\Gamma)$;
\item $\delta_{\phi}<\infty$.
\end{enumerate}
In this case \emph{($\phi$3)} holds with $\alpha=1$ and, by \emph{(b)}, the weight of
\eqref{eq:vol-phi} and \eqref{eq:unif-summ-phi} disappears, $\varkappa=0$. A sufficient
condition is $\theta_{\min}:=\inf_{r}(\theta_{r})>0$, which is equivalent to the
equivalence of the two metrics,
\begin{equation}\label{eq:metric-equivalence}
\min\{1,\theta_{\min}\}\,d\;\leqslant\;d_{\phi}\;\leqslant\;\max\{1,\theta_{\max}\}\,d\;.
\end{equation}
It is not necessary, however, since $\delta_{\phi}<\infty$ is compatible with
$\theta_{\min}=0$.
\end{lemma} 

\smallskip
 
Bounded geometry is thus a property of the level density alone. It does not
require $d_{\phi}$ to be equivalent to $d$, but it does force $\phi$ to
grow at least linearly (see \eqref{eq:density-to-linear} in the proof of Lemma~\ref{lem:bounded-geometry}), hence exactly linearly in view of
{($\phi$2)}, so that every sublinear reparametrization pays the weight. The
cyclotron metric $d_\star$ of Definition~\ref{def:d-star} is the canonical case for which $\delta_{\star}=\infty$ and
$\varkappa=\sfrac12$.

\subsection{Invariance of the frame structure}
\label{sub:frame-invariant}
A reparametrization acts on the energy label alone, and the frame does not see
that label. On the energy diagonal $r=r'$ one has $|\phi(r)-\phi(r')|=0$ for \emph{every}
$\phi$, so that $d_{\phi}(\gamma,\gamma')=\lB^{-1}|\bl-\bl'|_{1}$ there,
independently of $\phi$. This applies to the overlaps \eqref{eq:overlap} that are energy--diagonal. Therefore, the
almost--orthogonality \eqref{eq:magloc} holds in every reparametrized metric, with
the same rates \emph{and the same constants}. More precisely
\begin{equation*}
\bigl|\ip{\chi_{\gamma}}{\chi_{\gamma'}}\bigr|\;\leqslant\;
g_{\lambda}\,\expo{-\lambda\,d_{\phi}(\gamma,\gamma')}\;,
\qquad g_{\lambda}\;=\;\expo{2\lambda^{2}}\;,\qquad\forall\,\lambda>0\;,
\end{equation*}
for every admissible $\phi$.

\smallskip

More generally,
call $A\in\bb{B}(\ell^{2}(\Gamma))$ \emph{energy--diagonal} if
$[A]_{\gamma,\gamma'}=\delta_{r,r'}[A]_{\gamma,\gamma'}$. For such an $A$,
\begin{equation}\label{eq:energy-diagonal-equal}
\bigl|[A]_{\gamma,\gamma'}\bigr|
\expo{\nu\,d_{\phi}(\gamma,\gamma')^{p}} 
\;=\;
\bigl|[A]_{\gamma,\gamma'}\bigr|
\expo{\nu\,d_{\phi'}(\gamma,\gamma')^{p}}
\end{equation}
for every pair of admissible reparametrizations $\phi,\phi'$, every $\nu>0$ and
every $0<p\leqslant1$.
Let us introduce the \emph{Jaffard norm} with \emph{rate} $\nu>0$ and \emph{exponent} $0<p\leqslant 1$. For $A\in\bb{B}(\ell^{2}(\Gamma))$ this is
\begin{equation}\label{eq:jaffard-p}
\nnnorm{A}_{\nu,p}^\phi\;:=\;\max\left\{
\begin{aligned}
&\sup_{\gamma\in\Gamma}\left(\sum_{\gamma'\in\Gamma}|[A]_{\gamma,\gamma'}|
\expo{\nu d_\phi(\gamma,\gamma')^p}\right),\\
&\sup_{\gamma'\in\Gamma}\left(\sum_{\gamma\in\Gamma}|[A]_{\gamma,\gamma'}|
\expo{\nu d_\phi(\gamma,\gamma')^p}\right)
\end{aligned}
\right\}
\end{equation}
in the metric space $(\Gamma,d_\phi)$.
  For $p=1$ we will use the short notation $\nnnorm{A}_{\nu}^\phi\equiv\nnnorm{A}_{\nu,1}^\phi$. From \eqref{eq:energy-diagonal-equal} it follows 
$\nnnorm{A}^{\phi}_{\nu,p}=\nnnorm{A}^{\phi'}_{\nu,p}$ independently of the choice of the 
reparametrizations $\phi,\phi'$ whenever $A$ is {energy--diagonal}.
For the choice $\phi(r)=r$ which yields the original metric \eqref{eq:Xi-22}, we will use the simplified notations $\nnnorm{A}_{\nu,p}$, and $\nnnorm{A}_{\nu}$ for $p=1$.

\smallskip

There is a large family of energy--diagonal elements of $\bb{B}(\ell^{2}(\Gamma))$ that are relevant in this work.
 For every $f\in L^\infty(\R)$ let $[f(S)]^\circ:=\Dd^*f(S)\Dd\in\bb{B}(\ell^{2}(\Gamma))$ be the operator with matrix elements  $\langle\chi_\gamma, f(S)\chi_{\gamma'}\rangle$ according to \eqref{eq:three-matrices}.
By \cite[Prop.~2.14]{DeNittis-AQL} $[f(S)]^\circ$ turns out to be energy--diagonal and the considerations above apply. 
In particular, for $f\equiv1$ one recovers the Gram operator $G$, and for $f(x)=x^{-1}$ one recovers $N_{\unit}=P_G$, according to Lemma~\ref{lem:frame-calculus}\,(iii).
A similar consideration holds for the operators $K_f:=\Dd^*f(h_B)\Dd\in\bb{B}(\ell^{2}(\Gamma))$
with matrix elements  $[K_f]_{\gamma,\gamma'}:=\langle\chi_\gamma, f(h_B)\chi_{\gamma'}\rangle$. These are  
the frame matrices of the elements of $\bb M_B$. Their dual matrices
$W_{f(h_B)}=G^+K_fG^+$ are the hopping coefficients of \cite[Lem.~4.11]{DeNittis-free}.
By Lemma~\ref{lem:tensor}\,(iii) all these operators have, moreover, level--independent
blocks.

\smallskip

Let $\bb{D}_{\nu,p}\subset\bb{B}(\ell^{2}(\Gamma))$ denote the set of energy--diagonal
operators of finite Jaffard norm $\nnnorm{\,\cdot\,}_{\nu,p}$. By
\eqref{eq:energy-diagonal-equal} neither this set nor its norm depends on the
reparametrization $\phi$. Note that the Jaffard norm \eqref{eq:jaffard-p} is a weighted Schur norm. Its
submultiplicativity therefore follows from the triangle inequality and the subadditivity
of $x\mapsto x^p$ alone, with no summability condition on the metric space. Summability
enters only when a \emph{pointwise} bound on the matrix elements is turned into a finite
Jaffard norm. For energy--diagonal operators only the summability of the lattice $\s L$ enters.
In fact define the
 constant
\begin{equation}\label{eq:m-sp}
m^{\rm sp}_\epsilon\;:=\;\sup_{\bl\in\s L}\left(\sum_{\bl'\in\s L}\expo{-\epsilon\frac{|\bl-\bl'|_1}{\lB}}\right)\;=\;
\coth\left(\frac{\epsilon\ell_1}{2\lB}\right)\coth\left(\frac{\epsilon\ell_2}{2\lB}\right)\;<\;\infty\;,
\end{equation}
for $\epsilon>0$.
If $A$ is energy--diagonal and $|[A]_{\gamma,\gamma'}|\leqslant a\,\expo{-\lambda d(\gamma,\gamma')}$, then
$A\in\bb D_{\nu,1}$ for every $\nu<\lambda$, with $\nnnorm{A}_{\nu,1}\leqslant a\,m^{\rm sp}_{\lambda-\nu}$.

\begin{proposition}[The energy--diagonal Jaffard algebras]
\label{prop:diagonal-algebra}
Let $\nu>0$ and $0<p\leqslant1$.
\begin{enumerate}[label=\emph{(\roman*)}]
\item $\bb{D}_{\nu,p}$, endowed with $\nnnorm{\,\cdot\,}_{\nu,p}$, is a Banach
$\ast$--algebra, 
\[
\nnnorm{AB}_{\nu,p}\;\leqslant\;\nnnorm{A}_{\nu,p}\nnnorm{B}_{\nu,p}\;,\qquad \nnnorm{A^*}_{\nu,p}\;=\;\nnnorm{A}_{\nu,p}\;.
\]
In particular it is stable under the
holomorphic functional calculus relative to its own spectrum. None of this depends on
$\phi$.
\item  If $A\in\bb D_{\nu,1}$ is invertible in
$\bb B(\ell^2(\Gamma))$ (resp. self--adjoint with $0$ an isolated point of its spectrum), then
$A^{-1}$  (resp. the Moore--Penrose inverse $A^+$), belongs to $\bb D_{\nu',1}$ for some
$0<\nu'\leqslant\nu$.
\item  For $0<p<1$, $\bb D_{\nu,p}$ is
inverse--closed in $\bb B(\ell^2(\Gamma))$. In particular, if $A\in\bb D_{\nu,p}$ is invertible in $\bb
B(\ell^2(\Gamma))$ (resp. self--adjoint with $0$ an isolated point of its spectrum), then $A^{-1}\in\bb D_{\nu,p}$ (resp. $A^{+}\in\bb D_{\nu,p}$), at the \emph{same} rate. 
\end{enumerate}
\end{proposition}

\smallskip

\begin{remark}[Gelfand--Raikov--Shilov condition]
The difference between (ii) and (iii) is the Gelfand--Raikov--Shilov (GRS) dichotomy. A
submultiplicative weight $v$ satisfies the GRS condition
$\lim_{n\to\infty}v(nx)^{1/n}=1$ \cite{GelfandRaikovShilov} if and only if $v(x)\leqslant
C_\epsilon\expo{\epsilon|x|}$ for every $\epsilon>0$ \cite[Prop.~1]{FernandezGalbisToft}. The
weights $\expo{\nu|x|^p}$ satisfy it for $p<1$ and violate it for $p=1$. For GRS weights
the weighted Schur algebra, which is exactly the algebra defined by the Jaffard norm
\eqref{eq:jaffard-p}, is inverse--closed \cite[Thm.~6, Cor.~7]{GroechenigLeinert2006},
which is (iii). For the exponential weight it is not, and the rate loss in (ii) cannot be
avoided (see \cite[Rem.~1 after
Cor.~7]{GroechenigLeinert2006}). That some exponential rate survives is the classical
result recalled in \cite[\S\,1]{GroechenigLeinert2006}, see also \cite{Jaffard}. Item (ii)
gives it with explicit control of the rate. \hfill$\blacktriangleleft$
\end{remark}

\smallskip

For a
product in which only \emph{one} factor is energy--diagonal,  the case that
matters for background potentials discussed in Section \ref{sec:perturbed}, the statement one needs is the
following.

\begin{lemma}\label{lem:conv-diagonal}
Let $A,B\in \bb{B}(\ell^{2}(\Gamma))$, with $A$ energy--diagonal and
\[
\big|[A]_{\gamma,\gamma'}\big|\;\leqslant\: a\,\expo{-\lambda
d(\gamma,\gamma')}\;,\qquad \big|[B]_{\gamma,\gamma'}\big|\leqslant b\,\expo{-\nu d_{\phi}(\gamma,\gamma')^p}\;,
\]
for some $a,b,\lambda,\nu>0$ and $0<p\leqslant1$. 
Let $0<\eta\leqslant\nu$, with $\eta<\lambda$ if $p=1$. Then
\begin{equation*}
\max\left\{\bigl|[AB]_{\gamma,\gamma'}\bigr|\,,\ \bigl|[BA]_{\gamma,\gamma'}\bigr|\right\}\;\leqslant\;
a\,b\;M_{\lambda,\eta,p}\;\expo{-\eta\, d_{\phi}(\gamma,\gamma')^p}
\end{equation*}
where
\[
M_{\lambda,\eta,p}\;:=\;\sup_{\bl\in\s L}\left(\sum_{\bl'\in\s{L}}\expo{-\lambda \left(\frac{|\bl-\bl'|_1}{\lB}\right)+\eta \left(\frac{|\bl-\bl'|_1}{\lB}\right)^p}\right)\;<\;\infty\;,
\]
independently of $\phi$. In particular, for $p<1$ there is no
loss of rate.
\end{lemma}

The energy--diagonal operator that enters everywhere is $G^+$. Its localization follows
from a Combes--Thomas argument on $\ell^2(\Gamma)$.

\begin{lemma}[Localization of $G^+$]\label{lem:G-plus-loc}
There are $\nu_\ast>0$ and $C_\ast>0$  (depending only on frame bounds $c_\pm$ and the lattice parameters  $\lB,\ell_1,\ell_2$)
such that
\[
\bigl|[G^{+}]_{\gamma,\gamma'}\bigr|\;\leqslant\;C_\ast\,\expo{-\nu_\ast d(\gamma,\gamma')}\;,
\qquad\gamma,\gamma'\in\Gamma\;,
\]
and $G^+\in\bb D_{\nu,1}$ for every $\nu<\nu_\ast$. Since $G^+$ is energy--diagonal, the
same bound holds with $d$ replaced by any $d_\phi$.
\end{lemma}

\smallskip

\begin{remark}[Localization of the dual frame]\label{rem:dual-frame}
Lemma~\ref{lem:G-plus-loc} gives direct access to the localization of the canonical dual
frame established in \cite[Lem.~2.17, Lem.~2.18]{DeNittis-AQL}. By
Lemma~\ref{lem:frame-calculus}\,(i), $S^{-1}\chi_\gamma=S^{-1}\Dd e_\gamma=\Dd G^+e_\gamma$, that is
\begin{equation}\label{eq:dual-expansion}
S^{-1}\chi_{(\bl,r)}\;=\;\sum_{\bl'\in\s L}[G^+]_{(\bl',r),(\bl,r)}\,\chi_{(\bl',r)}\;,
\end{equation}
the sum running over the level of $\gamma=(\bl,r)$ only, since $G^+$ is energy--diagonal.
Let $0<\eta<\nu_\ast$, with $\nu_\ast,C_\ast$ the constants of Lemma~\ref{lem:G-plus-loc} and
$m^{\rm sp}_\epsilon$ as in \eqref{eq:m-sp}.
Inserting \eqref{eq:overlap}, which holds for
arbitrary centres $\bz\in\R^2$, in \eqref{eq:dual-expansion}, and using
$|\bl-\bz|_1\leqslant|\bl-\bl'|_1+\sqrt2\,|\bl'-\bz|$ together with
$\expo{-\sfrac{x^2}{4}}\leqslant\expo{2\eta^2-\sqrt2\eta x}$, one gets
\[
\bigl|\ip{S^{-1}\chi_{(\bl,r)}}{\chi_{(\bz,r')}}\bigr|\;\leqslant\;\delta_{r,r'}\,
C_\ast\,\expo{2\eta^2}\,m^{\rm sp}_{\nu_\ast-\eta}\;\expo{-\eta\frac{|\bl-\bz|_1}{\lB}}\;,
\qquad\bz\in\R^2\;.
\]
This improves \cite[Lem.~2.18]{DeNittis-AQL}: the decay holds from the origin, with no
offset $2\sqrt{2r}$, uniformly in the level. This is consistent with
Lemma~\ref{lem:tensor}, by which the overlap equals $\delta_{r,r'}\ip{S_{\rm gc}^{-1}g_\bl}{g_\bz}$
and does not depend on $r$ at all.
\hfill$\blacktriangleleft$
\end{remark}

\subsection{Invariance of the algebraic structure}
\label{sub:alg-invariant}

The algebra $\rr{A}$, the local algebras $\rr{A}_{\Lambda}$, $\rr{A}_{\rm loc}$ and the
conditional expectations $\n{E}_{\Lambda}$ depend only on the finite subsets of $\Gamma$,
hence not on $\phi$. The seminorms \eqref{eq:norm_p} do depend on the metric, through the
balls. We denote by $\norm{\,\cdot\,}^{\phi}_{k}$, $\rr{A}^{\phi}_{k}$ and
$\rr{A}^{\phi}_{\infty}$ the objects defined with $d_\phi$. The two filtrations are
related by a polynomial reparametrization of the radius, which super--polynomial decay
does not see.

\begin{proposition}
\label{prop:algebras-invariant}
Assume {($\phi$1)--($\phi$3)} in Definition \ref{def:d-phi}. Then for every $k\in\N_0$
\begin{equation*}
\rr{A}_{k}\;\subseteq\;\rr{A}^{\phi}_{k}\;\subseteq\;
\rr{A}_{\lfloor\alpha k\rfloor}\;,
\end{equation*}
$\lfloor x\rfloor$ being the integer part of $x$ and $\alpha\in(0,1]$ as in ($\phi$3). Consequently
$\rr{A}^{\phi}_{\infty}=\rr{A}_{\infty}$ as Fr\'echet $\ast$--algebras.
\end{proposition}

Taken together, Section~\ref{sub:frame-invariant} and Proposition
\ref{prop:algebras-invariant} say that the choice of $\phi$ is free as far as the
frame and the algebras are concerned. It will be fixed instead by certain requirements 
 coming from the matrix elements of the background
perturbations, as we will see in Section~\ref{sec:perturbed}.

\subsection{The cyclotron metric}
\label{sub:cyclotron}
We can now introduce the reparametrization of the metric that will play the central role in this work.
\begin{definition}[Cyclotron metric]\label{def:d-star}
The \emph{cyclotron metric} is the reparametrized metric \eqref{eq:d-phi}
associated with the critical choice $\phi_\star(r):=\sqrt{2r}$,
\begin{equation}\label{eq:d-star}
\begin{aligned}
d_{\star}(\gamma,\gamma')\;:&=\;\frac{1}{\lB}\bigl|\bl-\bl'\bigr|_{1}
\;+\;\sqrt{2}\,\Bigl|\sqrt{r}-\sqrt{r'}\,\Bigr|\\
&=\;\frac{\bigl|\bl-\bl'\bigr|_{1}}{\lB}
\;+\;\frac{\bigl|R_{\rm cyc}(r)-R_{\rm cyc}(r')\bigr|}{\lB}\;,
\end{aligned}
\end{equation}
with $R_{\rm cyc}(r):=\sqrt{2r}\,\lB$ the cyclotron radius of the $r$--th Landau
level. 
\end{definition}

\smallskip

The cyclotron metric measures a displacement in \emph{phase space}, in units of the magnetic length. The
spatial summand measures the displacement of the guiding centre $\bR$, the energetic one
the displacement of the cyclotron radius. Since the classical orbit at level $r$ has radius
$\lB\sqrt{2r+1}\simeq\lB\sqrt{2r}$, the quantity $\sqrt{2r}$ is the cyclotron radius in units
of $\lB$, and $\sqrt2\,|\sqrt r-\sqrt{r'}|$ is the difference of the two radii. The
normalization is dictated by the plane waves. By Lemma~\ref{lem:tensor}\,(iv),
$\expo{\ii\bk\cdot\bx}=\Da(\zeta_\bk)\otimes\Db(\zeta'_\bk)$. A momentum kick $\bk$ does not move the particle. In fact $\bx=\bR+\bxi$ is unchanged at the
instant of the kick. It only transfers the vector $\lB^2\bk^\perp$ from the cyclotron
coordinate $\bxi$ to the guiding centre $\bR$. On a frame vector $\chi_{(\bl,r)}$ this has two
effects of the same size. The centre $\bl$ is translated by $\lB^2\bk^\perp$, that is by
$\lB|\bk|$ in units of $\lB$. The cyclotron oscillator is displaced by $\zeta_\bk$, so that,
semiclassically, its radius $\sqrt{2\rr{n}}$ changes by at most $\sqrt2\,|\zeta_\bk|=\lB|\bk|$.
A plane wave therefore moves a frame vector by $\lB|\bk|$ in both directions of
\eqref{eq:d-star}, up to the comparison between $|\cdot|_1$ and the euclidean norm in the
spatial one. This explains the relative weights of the two summands, and shows that only
high frequencies, which move frame vectors far in both directions at once, can obstruct
the locality of a potential (Section~\ref{sub:fourier-criterion}).

\smallskip

For the cyclotron metric the constants of Lemma~\ref{lem:d-phi-geometry} can be
computed in closed form, and are better than the general bounds. 
First of all the increments are $\theta_r=\sfrac{\sqrt{2}}{(\sqrt{r+1}+\sqrt{r})}$, which decrease from $\theta_0=\sqrt2$. Therefore 
\[
\theta_{\max}\;=\;\sup_{r\in\N_0}\theta_r\;=\;\theta_0\;=\;\sqrt{2}\;.
\]
Moreover, for $\phi_\star$ condition {($\phi$3)} holds with $\alpha=\sfrac12$ and
$c_{\phi_\star}=\sqrt2$, both optimal. The other constants follow from the next result.
\begin{lemma}\label{lem:star-volume}
For every $\gamma=(\bl,r)\in\Gamma$ and $\rho\geqslant0$,
\[
\Bigl|\bigl\{\gamma'\,\big|\,d_\star(\gamma,\gamma')\leqslant\rho\bigr\}\Bigr|\;\leqslant\;
c_{\s L}\,(1+\rho)^3\Bigl(1+2\sqrt{2r}+\frac{\rho}{2}\Bigr)\;,
\]
where
\[
c_{\s L}\;:=\;\Bigl(1+\frac{2\lB}{\ell_1}\Bigr)\Bigl(1+\frac{2\lB}{\ell_2}\Bigr)\;.
\]
Consequently $m^\star_\epsilon(\gamma)\leqslant C_\epsilon(1+r)^{\sfrac12}$, with $C_\epsilon=O(\epsilon^{-5})$
as $\epsilon\downarrow0$.
\end{lemma}

\smallskip

Comparing with \eqref{eq:vol-phi} and \eqref{eq:unif-summ-phi} one infers that the best exponent in \eqref{eq:kappa-bound} is $\varkappa=\sfrac12$,
 and not $\sfrac1\alpha=2$. 
 Thus, comparing with \eqref{eq:vol-phi-set} one infers that $(\Gamma,d_\star)$ has volume growth
of exponent $4$, against the $3$ of $(\Gamma,d)$, but only with the level--dependent weight
$(1+\underline r_\Lambda)^{\sfrac12}$. The energy label, measured through the cyclotron radius $\sqrt{2r}$,
counts as a two--dimensional variable, so that $\Gamma$ is seen as a four--dimensional phase
space, guiding--centre plane times cyclotron plane. Near the bottom of the spectrum a ball of
radius $\rho$ contains $\asymp\rho^4$ points, while at height $r\gg\rho^2$ it contains
$\asymp\sqrt r\,\rho^3$.

\smallskip

A direct computation gives the sharp comparison
\begin{equation}\label{eq:d-star-vs-d}
d_{\star}\;\leqslant\;d+\bigl(\sqrt{2}-1\bigr)\;
\end{equation}
between the cyclotron metric and the original metric.
Indeed 
\[
\sqrt2\big|\sqrt r-\sqrt{r'}\big|\;=\;\frac{\sqrt2|r-r'|}{\sqrt r+\sqrt{r'}}\;\leqslant\;|r-r'|
\] as soon as
$\sqrt r+\sqrt{r'}\geqslant\sqrt2$. Therefore $d_\star\leqslant d$ except on the pairs
$\{(\bl,0),(\bl',1)\}$, where $d_\star=d+(\sqrt2-1)$. This is sharper than the bound
$d_\star\leqslant\sqrt2\,d$ of Lemma~\ref{lem:d-phi-geometry}\,(i) 
with $\theta_{\max}=\sqrt2$.
In the opposite direction, $\theta_r\to0$ when $r\to\infty$, so that
$\theta_{\min}=0$. Therefore, by Lemma~\ref{lem:bounded-geometry}, no bound $d\leqslant C\,d_\star$
holds. In fact the two metrics are not even \emph{quasi--isometric}. 
Indeed no bound
$d\leqslant A\,d_\star+B$, with constants $A,B\geqslant0$, holds either, since on the pairs $\{(\bl,r),(\bl,2r)\}$ one has $d=r$ and $d_\star=(2-\sqrt2)\sqrt r$. Therefore,
the quasi--isometry condition is violated for $r$ large enough, whatever the choice of the
constants.

\smallskip

We write throughout $\bb{W}^{\star}$, $\nnnorm{\,\cdot\,}^{\star}$
and $m^{\star}_{\nu}$ for the objects associated with the cyclotron metric $d_\star$.
By Section~\ref{sub:frame-invariant} and Proposition
\ref{prop:algebras-invariant} the choice of $d_\star$ does not affect the frame, nor $\rr{A}$,
$\rr{A}_{\rm loc}$ or $\rr{A}_{\infty}$.

\section{The Landau Hamiltonian and background perturbations}
\label{sec:perturbed}
In this section we introduce the one--body Hamiltonian that generates the perturbed free
magnetic dynamics, isolate the background potentials that
are local in the frame, and prove the phase--space Combes--Thomas estimate on which all the
dynamical results of Section~\ref{sec:background} rest. The proofs are deferred to
Appendix~\ref{ap:proof_S1}.

\subsection{Chemical potential and background perturbations}
\label{sub:pert-ham}

The Landau Hamiltonian with \emph{chemical potential} $\mu\in\R$ is the shifted operator
\[
 h_{B,\mu}\;:=\; h_{B}-\mu\,\unit\;.
\]
It is self--adjoint on the same domain as the unperturbed operator, $\s{D}( h_{B,\mu})
=\s{D}( h_{B})$, and its spectrum is the corresponding shift of the Landau spectrum,
\[
\spec( h_{B,\mu})\;=\;\spec( h_{B})-\mu\;=\;\left.\bigl\{\epsilon_r-\mu\ \right|\
r\in\N_0\bigr\}\;.
\]

\smallskip

Let $w\in L^{\infty}(\R^2)$ be a real--valued \emph{background potential}, normalized by
$\norm{ w}_\infty=1$, acting on $\HH$ as a bounded multiplication operator, and
consider the \emph{perturbed} Landau Hamiltonian
\begin{equation*}
 h_{B,\mu,\varsigma}\;:=\; h_{B,\mu}+\varsigma\, w\;,\qquad\varsigma\in\R\;.
\end{equation*}
Since $\varsigma w$ is bounded and symmetric, the Kato--Rellich theorem ensures that
$ h_{B,\mu,\varsigma}$ is self--adjoint on the unperturbed domain
$\s{D}( h_{B,\mu,\varsigma})=\s{D}( h_{B})$.

\subsection{Admissible background potentials}
\label{sub:admissible}

Throughout this subsection $\phi$ is a reparametrization as in Definition~\ref{def:d-phi}
and $d_{\phi}$ the associated metric \eqref{eq:d-phi}. Decay will be measured by the
functions
\begin{equation}\label{eq:xi-class}
\xi_{\nu,p}(x)\;:=\;\expo{-\nu\,x^{p}}\;,\qquad \nu>0\,,\quad 0<p\leqslant1\;,
\end{equation}
already used in \cite[\S\,2.1]{BachmannLange2022}. Only two properties of
\eqref{eq:xi-class} will be used: the \emph{logarithmic superadditivity}
$\xi_{\nu,p}(x+y)\geqslant\xi_{\nu,p}(x)\xi_{\nu,p}(y)$, which amounts to
$(x+y)^{p}\leqslant x^{p}+y^{p}$ valid for $p\leqslant1$, and the splitting
\begin{equation*}
\xi_{\nu,p}(x+y)\;\leqslant\;\xi_{\frac{\nu}{2},p}(x)\;\xi_{\frac{\nu}{2},p}(y)\;,
\end{equation*}
which follows from $(x+y)^{p}\geqslant\max\{x,y\}^{p}\geqslant\sfrac12(x^{p}+y^{p})$.

\smallskip

A \emph{potential} is a bounded self--adjoint $w\in\bb{B}(\HH)$ with $\norm{w}=1$, the main
case being multiplication by a real $w\in L^{\infty}(\R^{2})$ with $\norm{w}_\infty=1$.
Its dual matrix $W_w$ and frame matrix $[w]^\circ$ are those of \eqref{eq:three-matrices}.

\begin{assumption}[Admissible background potentials]\label{ass:W}
Let $\nu>0$ and $0<p\leqslant1$. A potential $w$ is \emph{admissible at rate $\nu$ and
exponent $p$, relative to $\phi$}, if there is a constant $C>0$ with
\begin{equation}\label{eq:W-assumption-star}
\bigl|[W_w]_{\gamma,\gamma'}\bigr|\;\leqslant\;C\;
\xi_{\nu,p}\bigl(d_{\phi}(\gamma,\gamma')\bigr)\;,
\qquad\forall\,\gamma,\gamma'\in\Gamma\;,
\end{equation}
where $[W_w]_{\gamma,\gamma'}:=\ip{\chi_\gamma}{S^{-1} wS^{-1}\chi_{\gamma'}}$.
In such a case we write $w\in\bb{W}^{\phi}_{\nu,p}$, and
\begin{equation}\label{eq:W-assumption-star2}
\norm{w}_{\bb W^{\phi}_{\nu,p}}\;:=\;\sup_{\gamma,\gamma'\in\Gamma}\left(\frac{\bigl|[W_w]_{\gamma,\gamma'}\bigr|}{\xi_{\nu,p}\bigl(d_\phi(\gamma,\gamma')\bigr)}\right)\;,
\end{equation}
for the best constant in \eqref{eq:W-assumption-star}.
\end{assumption}

\begin{proposition}\label{prop:W-monotone}
Each $\bb{W}^{\phi}_{\nu,p}$ is a vector space and
$\norm{\,\cdot\,}_{\bb W^{\phi}_{\nu,p}}$ a norm on it. Moreover:
\begin{enumerate}[label=\emph{(\roman*)}]
\item $\bb{W}^{\phi}_{\nu',p}\subseteq\bb{W}^{\phi}_{\nu,p}$ for $\nu'\geqslant\nu$,
and $\bb{W}^{\phi}_{\nu,p'}\subseteq\bb{W}^{\phi}_{\nu,p}$ for $p'\geqslant p$;
\item if $|\phi(r)-\phi(r')|\leqslant c|\psi(r)-\psi(r')|$ for all $r,r'\in\N_0$, then
\[
\bb{W}^{\psi}_{\nu,p}\;\subseteq\;\bb{W}^{\phi}_{\nu',p}\;,
\]
with $\nu':=\nu \max\{1,c\}^{-p}\leqslant \nu$.
\end{enumerate}
\end{proposition}

\smallskip

For $w=\unit$ one has $W_{\unit}=G^{+}$ by Lemma~\ref{lem:frame-calculus}, so that
$\unit\in\bb{W}^{\phi}_{\nu,1}$ for every $\phi$ and $\nu\leqslant\nu_{\ast}$ by
Lemma~\ref{lem:G-plus-loc}. 

\smallskip

Let us now compare the spaces $\bb{W}_{\nu,p}$ associated with the original metric $d$
with the spaces $\bb{W}^{\star}_{\nu,p}$ defined by the cyclotron metric $d_\star$. One has
$\bb{W}_{\nu,p}\subseteq\bb{W}^{\star}_{\nu,p}$ for every $\nu$ and $p$, as a consequence of
the bound
\begin{equation}\label{eq:norM_incl}
\norm{w}_{\bb W^{\star}_{\nu,p}}\;\leqslant\;\expo{\nu(\sqrt2-1)^p}\norm{w}_{\bb W_{\nu,p}}
\end{equation}
which follows from $\expo{-\nu d^p}\leqslant\expo{\nu(\sqrt2-1)^p}\expo{-\nu d_\star^p}$, a
consequence of \eqref{eq:d-star-vs-d}, and of $(x+y)^p\leqslant x^p+y^p$. The inclusion is
strict for every $\nu>0$ if $p<1$, and for every $\nu<\nu_\ast$ if $p=1$
(Proposition~\ref{prop:strict}).

\smallskip

We close this section by showing that the norm \eqref{eq:W-assumption-star2}, initially
defined in terms of the matrix $W_w$, could equivalently have been defined in terms of the
frame matrix $[w]^\circ$, up to constants and, for $p=1$, up to an arbitrarily small loss
of rate. This is a consequence of  {Lemma} \ref{lem:frame-calculus}  (ii) which proves $W_w=G^{+}[w]^{\circ}G^{+}$ and $[w]^\circ=GW_wG$
and of the following result.

\begin{lemma}\label{lem:bridge}
If
$|[w]^\circ_{\gamma,\gamma'}|\leqslant b\,\xi_{\nu,p}(d_\phi(\gamma,\gamma'))$, then
$w\in\bb W^\phi_{\eta,p}$, with norm  
\[
\norm{w}_{\bb W^{\phi}_{\eta,p}}\;\leqslant\; C_\ast^2\,M^2\,b
\]
where $\eta=\nu$ if $p<1$, and $\eta$ is any number with $\eta<\min\{\nu,\nu_\ast\}$
if $p=1$. The constants $C_\ast$ and $\nu_\ast$ are those of Lemma~\ref{lem:G-plus-loc}, and
the constant $M$ depends only on $\nu_\ast,\eta,p$ and on the lattice.  
\end{lemma}

\smallskip

The converse holds with the same proof, with $G$ in place of $G^+$. In particular, since $G$ is
energy--diagonal with Gaussian decay, hence exponential decay at every rate, no loss of
rate occurs in that direction.

\subsection{Fourier--Stieltjes potentials}
\label{sub:fourier-criterion}
In this subsection we identify explicit subclasses of admissible potentials, characterized
by the behaviour of their Fourier transform at large momenta. The starting point is the
class of \emph{Fourier--Stieltjes potentials}, namely Fourier transforms of finite measures,
\begin{equation}\label{eq:FS}
w(\bx)\;=\;\int_{\R^2}\dd m_w(\bk)\;\expo{\ii\bk\cdot\bx}\;,\qquad
\norm{w}_{\rm F}\;:=\;|m_w|(\R^2)\;<\;\infty\;,
\end{equation}
where $m_w$ is a complex Borel measure on $\R^2$ and $|m_w|$ denotes its total variation,
so that $\norm{w}_{\rm F}$ is the total variation norm of $m_w$. We assume moreover that
$m_w(-\mathtt{E})=\overline{m_w(\mathtt{E})}$ for every Borel set $\mathtt{E}\subseteq\R^2$, where
$-\mathtt{E}:=\{-\bk\,|\,\bk\in \mathtt{E}\}$ is the reflection of $\mathtt{E}$ through the origin. This symmetry is
equivalent to $w$ being real. Finally, by dominated convergence $w$ is bounded and continuous, with
$\norm{w}_\infty\leqslant\int_{\R^2}\dd|m_w|=\norm{w}_{\rm F}$.

\smallskip

The definition above covers potentials with $\hat w\in L^1(\R^2)$, for which
\[
\dd m_w(\bk)\;=\;\frac{1}{2\pi}\,\hat w(\bk)\,\dd\bk\;.
\]
It also covers \emph{periodic} potentials with absolutely summable Fourier coefficients. If
$w$ is periodic with respect to a lattice $\s L_w\subset\R^2$, its Fourier series
\[
w(\bx)\;=\;\sum_{\bK\in\s L_w^\ast}c_\bK\,\expo{\ii\bK\cdot\bx}
\] 
runs over the dual lattice
\[
\s L_w^\ast\;:=\;\bigl\{\bK\in\R^2\;\big|\;\bK\cdot
\bl\in2\pi\Z\ \ \forall\ \bl\in\s L_w\bigr\}\;,
\]
and 
\[
m_w\;=\;\sum_{\bK\in\s L_w^\ast}c_\bK\,\delta_\bK
\] 
is a discrete measure supported on
$\s L_w^\ast$, with $\norm{w}_{\rm F}=\sum_{\bK\in\s L_w^\ast}|c_\bK|$ and $c_{-\bK}=\overline{c_\bK}$.

\smallskip

Two classes will be used in the following:
\begin{align*}
\bb F_a\;&:=\;\Bigl\{w\;\Big|\;\int_{\R^2}\dd|m_w|(\bk)\; \expo{a|\bk|}\;<\;\infty\Bigr\}\;,
\qquad a>0\;,\\
\bb F_{a,\beta}\;&:=\;\Bigl\{w\;\Big|\;|m_w|\bigl(\{|\bk|>K\}\bigr)\;\leqslant\; C_w\,\expo{-aK^\beta}
\ \ \forall K\geqslant0\Bigr\}\;,\qquad a,\beta>0\;.
\end{align*}
The class $\bb F_a$ contains the
\emph{band--limited} potentials (if $m_w$ has compact support, then $w\in\bb F_a$ for every
$a$), the potentials with $|\hat w(\bk)|\leqslant C\expo{-a'|\bk|}$ for some $a'>a$, and, for
$a$ small enough, the \emph{analytic periodic} potentials. The classes $\bb F_{a,\beta}$ with
$\beta<1$ contain the compactly supported \emph{Gevrey potentials}
(Corollary~\ref{cor:gevrey}).

\begin{lemma}\label{lemma:comp:F}
One has $\bb F_a\subseteq\bb F_{a,1}\subseteq\bb F_{a'}$ for every $a'<a$.
\end{lemma}

\smallskip

Hence, for $\beta=1$, the two families of classes coincide up to an arbitrarily small loss in the rate.

\smallskip

The next result, which relates the Fourier properties of $w$ to its admissibility in the
sense of Assumption~\ref{ass:W}, rests on two technical ingredients: the factorization of a
plane wave into a guiding--centre translation and a cyclotron displacement
(Lemma~\ref{lem:planewave}), and a Combes--Thomas estimate for the displacement operator in
the radial variable (Lemma~\ref{lem:displacement-radial}).

\smallskip

\begin{theorem}[Fourier criterion for admissibility]\label{theo:fourier-admissible}
Let $w\in\bb F_{a,\beta}$ and set
\begin{equation}\label{eq:fourier-rate}
\nu_{\rm F}(a,\beta)\;:=\;\frac{a}{(4\sqrt2\,\lB)^{\beta}}\;,\qquad
\nu_\kappa(a)\;:=\;\frac12\,\kappa^{-1}\left(\frac{\sqrt2\,a}{\lB}\right)\;,
\end{equation}
with $\kappa$ as in \eqref{def:kappa}. Then $w$ is an admissible background potential relative to the cyclotron metric, \ie $w\in \bb{W}^{\star}_{\nu,p}$ with
exponent $p:=\min\{\beta,1\}$. More precisely:
\begin{enumerate}[label=\emph{(\roman*)}]
\item if $0<\beta<1$, then $w\in\bb{W}^{\star}_{\nu,\beta}$ for every
$\nu<\nu_{\rm F}(a,\beta)$;
\item if $\beta=1$, then $w\in\bb{W}^{\star}_{\nu,1}$ for every
$\nu<\min\{\nu_{\rm F}(a,1),\nu_\kappa(a),\nu_\ast\}$, with $\nu_\ast$ given in
Lemma~\ref{lem:G-plus-loc};
\item if $\beta>1$, then $w\in\bb{W}^{\star}_{\nu,1}$ for every $\nu<\nu_\ast$.
\end{enumerate}
In all cases
\[
\norm{w}_{\bb W^{\star}_{\nu,p}}\;\leqslant\; c\,(C_w+\norm{w}_{\rm F})\;,
\]
with $c$ depending on $\nu,a,\beta,\lB$ and on the frame constants only.
\end{theorem}
\smallskip

The constants in \eqref{eq:fourier-rate} are not optimized. The restriction $\nu<\nu_\ast$
for $p=1$ comes only from the passage from $[w]^\circ$ to $W_w$
(Lemma~\ref{lem:bridge}). In fact, for the frame matrix $[w]^\circ$ itself, case (iii)
holds at every rate. Observe that $\nu_\kappa(a)\geqslant\nu_{\rm F}(a,1)$ if and only if
$a\leqslant\lB\log(2)$, so that for such $a$ the condition on the rate in (ii) simplifies to
$\nu<\min\{\nu_{\rm F}(a,1),\nu_\ast\}$. For larger $a$, however, the rate is limited by
$\nu_\kappa(a)$, as a consequence of the exponential growth of $\kappa$ in
Lemma~\ref{lem:displacement-radial}, even though this limitation is presumably not sharp.
The decay of the Fourier tail is what controls the radial direction. High frequencies
displace the cyclotron orbit and couple distant Landau levels. The criterion of Theorem \ref{theo:fourier-admissible} is only
sufficient, and we do not know whether admissibility can hold for potentials with a
slower Fourier tail.

\smallskip

To conclude this section, we illustrate Theorem~\ref{theo:fourier-admissible} on some concrete examples.

\begin{corollary}[Band--limited potentials]\label{cor:bandlimited}
If $\supp m_w\subseteq\{|\bk|\leqslant R\}$ for some $R>0$, then for every
$\lambda\geqslant0$
\[
\bigl|[w]^\circ_{\gamma,\gamma'}\bigr|\;\leqslant\;\norm{w}_{\rm F}\; a_{\lambda,R}
\;
\expo{-\lambda d_\star(\gamma,\gamma')}\;,\qquad\gamma,\gamma'\in\Gamma\;,
\]
where
\[
a_{\lambda,R}\;:=\;\expo{\frac{\kappa(\lambda)\lB R}{\sqrt{2}}+\sqrt2\lambda\lB R+2\lambda^2}\;.
\]
As a consequence, $w\in\bb W^\star_{\nu,1}$ for every $\nu<\nu_\ast$, with $\nu_\ast$ as in Lemma~\ref{lem:G-plus-loc}.
\end{corollary}

\smallskip

Corollary~\ref{cor:bandlimited} applies in particular to periodic potentials with finitely
many harmonics. One of the simplest examples is
\begin{equation}\label{pot_cos}
w_{\bk_0}(\bx)\;:=\;\cos(\bk_0\cdot\bx)\;=\;\frac{1}{2}\left(\expo{\ii\bk_0\cdot\bx}
+\expo{-\ii\bk_0\cdot\bx}\right)\;,\qquad\bk_0\neq0\;,
\end{equation}
for which the associated measure is supported on $\{\pm\bk_0\}$ and $\norm{w_{\bk_0}}_{\rm F}=1$. Therefore,
Corollary~\ref{cor:bandlimited} yields $w_{\bk_0}\in \bb W^\star_{\nu,1}$ for every $\nu<\nu_\ast$.

\smallskip

For periodic potentials with infinitely many harmonics, the following
result holds.

\begin{corollary}[Periodic potentials]\label{cor:periodic}
Let $w$ be a real potential, periodic with respect to a lattice $\s L_w$, with Fourier
expansion $w(\bx)=\sum_{\bK\in\s L^\ast_w}c_\bK\,\expo{\ii\bK\cdot\bx}$ and
\[
|c_\bK|\;\leqslant\;C_w\,\expo{-a|\bK|^\beta}\;,\qquad \bK\in\s L^\ast_w\;,
\]
for some $a,\beta>0$. Then $w\in\bb F_{a',\beta}$ for every $a'<a$, and $w\in\bb F_{a'}$
for every $a'<a$ if $\beta=1$. Consequently $w\in\bb W^\star_{\nu,p}$ with $p=\min\{\beta,1\}$,
for every $\nu$ in the corresponding range (i)--(iii) of Theorem~\ref{theo:fourier-admissible}.
In particular, a real--analytic periodic potential has exponentially decaying Fourier
coefficients, i.e.\ it satisfies the hypothesis with $\beta=1$ and some $a>0$, and hence
$w\in\bb W^\star_{\nu,1}$ for every $\nu<\min\{\nu_{\rm F}(a,1),\nu_\kappa(a),\nu_\ast\}$.
\end{corollary}

\begin{remark}[Periodicity vs. quasi--periodicity]\label{rem:quasi-periodic}
Let $w$ be periodic with respect to a lattice $\s L_w$. By the Weyl relations of the magnetic
translations, the frame matrices $[w]^\circ$, $G^+$ and $W_w$ are then invariant, up to a
magnetic phase, under simultaneous shifts by the common periods of $\s L$ and $\s L_w$. When
the two lattices are incommensurate, their dependence on the lattice site is therefore only
quasi--periodic. This is not an intrinsic feature of the problem, since the frame lattice
$\s L$ is constrained only by the density condition $\ell_1\ell_2<2\pi\lB^2$. It can be
chosen commensurate with $\s L_w$, by taking its sides to be sufficiently small integer
fractions of two orthogonal periods of $w$. This is possible whenever $\s L_w$ contains two
orthogonal vectors, as for square, rectangular and hexagonal lattices, but not for almost
every oblique lattice. The magnetic phase, on the other hand, becomes trivial on a
sublattice only if the magnetic flux through a unit cell of $\s L_w$ fulfills a rationality condition. \hfill$\blacktriangleleft$
\end{remark}

\smallskip

For potentials localized in space the natural class is the Schwartz class $\s S(\R^2)$,
but rapid decay of $w$ alone does not place $w$ in any class $\bb F_{a,\beta}$. In fact the Fourier
transform of a Schwartz function decays faster than any polynomial, but in general not as
a stretched exponential. Compact support makes this sharper. A non--zero smooth function
of compact support is never in $\bb F_a$, since an exponentially decaying Fourier transform
would make it real analytic, hence identically zero by the identity principle. It lies in some $\bb F_{a,\beta}$ with $\beta<1$ only if it
belongs to a Gevrey class, which is not the case for a general smooth bump.
Theorem~\ref{theo:fourier-admissible} therefore covers only part of the Schwartz class,
namely the potentials with a stretched--exponential Fourier tail, which include the
Gaussians, the functions that extend analytically to a strip around $\R^2$, and the
compactly supported Gevrey functions.

\begin{corollary}[Localized potentials]\label{cor:localized}
Let $w$ be a real potential whose Fourier transform satisfies
\[
|\hat w(\bk)|\;\leqslant\;C\,\expo{-a|\bk|^\beta}\;,\qquad\bk\in\R^2\;,
\]
for some $C,a,\beta>0$. Then $w\in\bb F_{a',\beta}$ for every $a'<a$, and the conclusions
of Theorem~\ref{theo:fourier-admissible} hold with $a$ replaced by any $a'<a$.
\end{corollary}

\smallskip

In particular, a Gaussian potential 
\[
w_\sigma(\bx)\;=\;\expo{-\frac{|\bx|^2}{2\sigma^2}}\;,\qquad \sigma>0\;,
\]  
for which
$\beta=2$, is admissible and $w_\sigma\in\bb W^\star_{\nu,1}$ for every $\nu<\nu_\ast$, in view of
Theorem~\ref{theo:fourier-admissible} 
(iii).

\smallskip

Potentials with jump discontinuities, such as characteristic functions of compact sets,
are not Fourier--Stieltjes transforms, since the latter are continuous, and are therefore
not covered by Theorem~\ref{theo:fourier-admissible}. Smoothness and compact support are
not sufficient either. As observed above, the Fourier transform of a smooth compactly
supported function never decays exponentially and, in general, not even as a stretched
exponential. Among compactly supported potentials, the relevant regularity class is that
of {Gevrey functions}. A smooth function $w:\R^2\to\R$ is a \emph{Gevrey potential} of
order $s\geqslant1$ if there are $C,R>0$ such that
\begin{equation}\label{eq:gevrey}
\sup_{\bx\in\R^2}\bigl|\partial^\alpha w(\bx)\bigr|\;\leqslant\;C\,R^{|\alpha|}\,(\alpha!)^s
\qquad\text{for every multi--index }\alpha\in\N_0^2\;.
\end{equation}
The class of such potentials is denoted by $\s G^s(\R^2)$ (see \cite[Chap.~1]{Rodino} for the general theory of Gevrey classes). For $s=1$ it consists of the
real--analytic functions with uniformly bounded derivatives, and it contains no non--zero
function of compact support. For $s>1$ it does.

\begin{corollary}[Compactly supported Gevrey potentials]\label{cor:gevrey}
Let $w\in\s G^s(\R^2)$, with $s>1$, be real and of compact support. Let $R$ be the
constant in \eqref{eq:gevrey}. Then
\[
|\hat w(\bk)|\;\leqslant\;C'\,\expo{-\epsilon|\bk|^\frac{1}{s}}\;,\qquad
\epsilon\;:=\;\left(\expo{}\sqrt2\,R\right)^{-\frac{1}{s}}\;,
\]
for some $C'>0$. Consequently $w\in\bb W^\star_{\nu,\sfrac{1}{s}}$ for every
$\nu<\nu_{\rm F}(\epsilon,\sfrac{1}{s})$.
\end{corollary}

\smallskip

The function
\[
w_{\rm bump}(\bx)\;:=\;\expo{-\frac{1}{1-|\bx|^2}}\,\chi_{\{|\bx|<1\}}(\bx)
\]
is a prototypical example of the potentials covered by Corollary~\ref{cor:gevrey}.
It is smooth, supported in the closed unit disc, and belongs to $\s G^2(\R^2)$ \cite[Chap.~1]{Rodino}. Therefore, $w_{\rm bump}\in\bb W^\star_{\nu,\sfrac{1}{2}}$ for every
$\nu<\nu_{\rm F}(\epsilon,\sfrac12)$. The same holds for
its translates and dilations $w_{\rm bump}((\bx-\bx_0)/L)$, for every $\bx_0\in\R^2$ and $L>0$, with $R$ replaced by $R/L$.

\smallskip

We close this section by showing that the inclusion
$\bb W_{\nu,p}\subseteq\bb W^\star_{\nu,p}$, which follows from \eqref{eq:norM_incl}, is
strict. This is not a technicality. The original metric $d$ is too \virg{rigid} to accommodate
even the simplest physical background potentials, whereas the cyclotron metric $d_\star$
does.  To prove
strictness it suffices to exhibit a potential in $\bb W^\star_{\nu,p}$ that does not
belong to $\bb W_{\nu,p}$. Our candidate is the simplest periodic potential
$w_{\bk_0}$ of \eqref{pot_cos}, which lies in $\bb W^\star_{\nu,1}$ for every
$\nu<\nu_\ast$ by Corollary~\ref{cor:bandlimited}, hence in $\bb W^\star_{\nu,p}$ for
every $\nu>0$ if $p<1$  (since $\expo{-\nu'x}\leqslant C\,\expo{-\nu x^p}$ for $p<1$). The
next result shows that it cannot be controlled in the metric $d$.

\begin{proposition}[Strictness of the inclusion]\label{prop:strict}
Let $w_{\bk_0}$ be the potential \eqref{pot_cos}. Then $w_{\bk_0}\notin\bb W_{\nu,p}$
for any $\nu>0$ and $0<p\leqslant1$. Consequently
$\bb W_{\nu,p}\subsetneq\bb W^\star_{\nu,p}$ for every $\nu>0$ if $0<p<1$, and for every
$\nu<\nu_\ast$ if $p=1$.
\end{proposition}

\subsection{The phase--space Combes--Thomas estimate}
\label{sub:phase-space-CT}

The admissibility condition controls the matrix elements of $w$ individually. For the
dynamics this is not enough. In the cyclotron metric, the number of Landau levels within
unit $d_\star$--distance of the level $r$ grows like $\sqrt r$, and a bound obtained by
expanding the propagator in the frame would pay this factor at every order of the
expansion. We therefore estimate the propagator directly on the Hilbert space, and expand
in the frame only at the end. 
{It is at this point that the Fourier classes of
Section~\ref{sub:fourier-criterion} take the place of the admissibility classes. The estimate
on the Hilbert space requires commuting the weight $\expo{\lambda\rr d_\gamma}$ (see Definition \ref{def:X-gamma}) through $w$,
and this is done plane wave by plane wave, through the representation \eqref{eq:FS}
(Corollary~\ref{cor:CT-planewave} and Proposition~\ref{prop:conj-potential}). An admissible
potential which is not a Fourier--Stieltjes transform with the tail conditions defining
$\bb F_a$ or $\bb F_{a,\beta}$ is not covered by this argument.}

\begin{definition}[Phase--space distance operator]\label{def:X-gamma}
For $\gamma=(\bl,r)\in\Gamma$ let 
\[
\rr{m}_\bl\;:=\;t_\bl\,\bp\bmm\,t_\bl^*
\] 
be the number operator of
the guiding--centre oscillator centred at $\bl$. In the factorization
\eqref{eq:tensor}, set the operator
\[
\begin{aligned}
\rr d_\gamma\;&:=\;\bigl|\sqrt{2\rr{n}}-\sqrt{2r}\,\unit\bigr|\otimes\unit\;+\;\unit\otimes\sqrt{2\rr{m}_\bl}\;,\\
\qquad
\rr d^{(n)}_\gamma\;&:=\;\min\bigl\{|\sqrt{2\rr{n}}-\sqrt{2r}\,\unit|,n\,\unit\bigr\}\otimes\unit\;+\;
\unit\otimes\min\bigl\{\sqrt{2\rr{m}_\bl},n\,\unit\bigr\}\;,
\end{aligned}
\]
with $n\in\N$.
\end{definition}

\smallskip

The operator $\rr d_\gamma$ measures, in units of $\lB$, the phase--space distance from the
cyclotron orbit of radius $\sqrt{2r}\,\lB$ centred at $\bl$. Its first term measures the
deviation of the cyclotron radius from $\sqrt{2r}\,\lB$, and its second term the distance
of the guiding centre from $\bl$. On frame vectors $\rr d_\gamma$ reproduces the cyclotron
metric: heuristically, $\rr d_\gamma\chi_{\gamma'}\approx d_\star(\gamma,\gamma')\,\chi_{\gamma'}$.
The next results make this precise.

\smallskip

Let us first observe that both $\rr d_\gamma$ and $\rr d^{(n)}_\gamma$ commute with $h_B$. In
fact, in the factorization \eqref{eq:tensor} one has $h_B=\eB\bigl(\rr{n}+\sfrac12\unit\bigr)\otimes
\unit$, while $\rr d_\gamma$ and $\rr d^{(n)}_\gamma$ are 
functions of the strongly commuting pair $\rr{n}\otimes\unit$,
$\unit\otimes \rr{m}_\bl$, and commute with $h_B$ in the strong sense, i.e.\ their spectral
measures commute.
Moreover, $\rr d^{(n)}_\gamma$ is bounded, with
$\norm{\rr d^{(n)}_\gamma}\leqslant2n$, since each of its two terms is bounded by $n$.

\smallskip

By the tensor representation of Lemma~\ref{lem:tensor} one knows that $\chi_\gamma=|r\rangle\otimes t_\bl|0\rangle$, 
$\rr{n}|r\rangle=r|r\rangle$ and $\rr{m}_\bl\,t_\bl|0\rangle=t_\bl\bp\bmm|0\rangle=0$. Thus
$\chi_\gamma$ is a joint eigenvector of $\rr{n}\otimes\unit$ and $\unit\otimes \rr{m}_\bl$ with
eigenvalues $r$ and $0$, respectively. This yields 
\[
F(\rr{n}\otimes\unit,\unit\otimes \rr{m}_\bl)\chi_\gamma\;=\;F(r,0)\chi_\gamma\;,
\]
for every Borel function $F$ and every $\gamma\in\Gamma$. Since $\rr d_\gamma$ and $\rr d^{(n)}_\gamma$ are functions of $\rr{n}\otimes\unit$ and
$\unit\otimes \rr{m}_\bl$ which vanish at the joint eigenvalue $(r,0)$, one gets
$\rr d_\gamma\chi_\gamma=\rr d^{(n)}_\gamma\chi_\gamma=0$.
Consequently,
\[
\expo{\pm\lambda \rr d_\gamma}\chi_\gamma\;=\;\expo{\pm\lambda \rr d^{(n)}_\gamma}\chi_\gamma\;=\;\chi_\gamma\;,\qquad \lambda\in\R\;,
\]
the vector $\chi_\gamma$ lying in the domain of the unbounded operator
$\expo{\lambda \rr d_\gamma}$.

\smallskip

Since $\rr d_\gamma$ is unbounded, the dynamical estimates will be carried out with the
truncations $\rr d^{(n)}_\gamma$. The two are related through the Borel calculus. Writing
$\rr d_\gamma=F_\gamma(\rr{n}\otimes\unit,\unit\otimes \rr{m}_\bl)$ and
$\rr d^{(n)}_\gamma=F^{(n)}_\gamma(\rr{n}\otimes\unit,\unit\otimes \rr{m}_\bl)$, one has
$F^{(n)}_\gamma=F_\gamma$ where both terms of $F_\gamma$ are at most $n$, and
$F_\gamma\geqslant F^{(n)}_\gamma\geqslant n$ elsewhere. Hence, for $\lambda\geqslant0$,
\begin{equation}\label{eq:trunc-conv}
\bigl\|\expo{-\lambda \rr d^{(n)}_\gamma}-\expo{-\lambda \rr d_\gamma}\bigr\|\;\leqslant\;
\expo{-\lambda n}\;,\qquad n\in\N\;,
\end{equation}
uniformly in $\gamma$. The next result shows that $\expo{-\lambda \rr d_\gamma}$ is
exponentially small on the frame vectors far from $\chi_\gamma$ in the cyclotron metric.
\begin{lemma}[Phase--space Combes--Thomas estimate]\label{lem:phase-space-CT0}
For every $\gamma,\gamma'\in\Gamma$ and $\lambda\geqslant0$, one has
\begin{equation}\label{eq:CT-frame}
\bigl\|\expo{-\lambda \rr d_\gamma}\chi_{\gamma'}\bigr\|\;\leqslant\;e_\lambda\,
\expo{-\frac{\lambda}{2\sqrt2}\,d_\star(\gamma,\gamma')}\;
\end{equation}
with $e_\lambda$ 
defined in \eqref{eq:const_e}.
By \eqref{eq:trunc-conv}, the same bound holds for $\expo{-\lambda \rr d^{(n)}_\gamma}$ up to
an additive error $\expo{-\lambda n}$.
\end{lemma}

\smallskip

The weight $\expo{\lambda \rr d_\gamma}$ can be commuted through the background potential at
a controlled cost. By \eqref{eq:FS} it suffices to do so for plane waves, and this
follows directly from the radial Combes--Thomas estimate of
Lemma~\ref{lem:displacement-radial}, applied to each factor of the tensor
decomposition of Lemma~\ref{lem:tensor}\,(iv).

\begin{corollary}\label{cor:CT-planewave}
For every $\gamma\in\Gamma$, $n\in\N$, $\lambda\in\R$ and $\bk\in\R^2$,
one has
\begin{equation}\label{eq:CT-planewave}
\left\|\expo{\lambda \rr d^{(n)}_\gamma}\expo{\ii\bk\cdot\bx}\expo{-\lambda \rr d^{(n)}_\gamma}-
\expo{\ii\bk\cdot\bx}\right\|\;\leqslant\;\expo{\sqrt2\,\kappa(|\lambda|)\lB|\bk|}-1\;,
\end{equation}
where the function $\kappa$ is defined in \eqref{def:kappa}.
In particular the bound is uniform in $n$ and $\gamma$.
\end{corollary}

\smallskip

The next quantity measures the cost of conjugating a Fourier--Stieltjes potential by the
weights $\expo{\lambda \rr d^{(n)}_\gamma}$. For $w$ as in \eqref{eq:FS} set
\begin{equation}\label{eq:nu-w}
\nu_w(\lambda)\;:=\;\int_{\R^2}\dd|m_w|(\bk)\;\Bigl(\expo{\sqrt2\,\kappa(\lambda)\lB|\bk|}-1\Bigr)\;
\in\;[0,\infty]\;,\qquad\lambda\geqslant0\;,
\end{equation}
where $\kappa$ is defined in \eqref{def:kappa}.
If $w\in\bb F_a$, then $\nu_w$ is finite on the interval
\begin{equation}\label{def:I_a}
\s I_a\;:=\;\bigl\{\lambda\geqslant0\;\big|\;\sqrt2\,\kappa(\lambda)\lB\leqslant a\bigr\}\;,
\end{equation}
where it is continuous, increasing and convex, with $\nu_w(0)=0$ and
\begin{equation}\label{eq:nu-small}
\lim_{\lambda\downarrow0}\frac{\nu_w(\lambda)}{\lambda}\;=\;4\lB\int_{\R^2}\dd|m_w|(\bk)\;|\bk|\;
.
\end{equation}
In fact, for $\lambda\in\s I_a$ the integrand is bounded by $\expo{a|\bk|}$, which is
$|m_w|$--integrable since $w\in\bb F_a$. Finiteness and continuity follow by dominated
convergence. Monotonicity and convexity follow from those of $\kappa$ and of the
exponential. Finally, $\sfrac{\kappa(\lambda)}{\lambda}\to2\sqrt2$ as $\lambda\downarrow0$, and
$\lambda^{-1}\bigl(\expo{\sqrt2\kappa(\lambda)\lB|\bk|}-1\bigr)$ converges to
$4\lB|\bk|$. For $\lambda$ small the integrand is dominated by a multiple of $|\bk|\expo{a'|\bk|}$ with
$a'<a$, and \eqref{eq:nu-small} follows.

\smallskip

The bound on plane waves extends by integration to every Fourier--Stieltjes potential,
the cost of the conjugation being measured by $\nu_w(\lambda)$.

\begin{proposition}[Conjugated potentials]\label{prop:conj-potential}
Let $w\in\bb F_a$ and $\lambda\in\s I_a$. For every $\gamma\in\Gamma$ and $n\in\N$ the
operator
\[
\rr v^{(n)}_{\gamma,\lambda}\;:=\;\expo{\lambda \rr d^{(n)}_\gamma}\,w\,\expo{-\lambda \rr d^{(n)}_\gamma}-w
\]
is bounded, with $\norm{\rr v^{(n)}_{\gamma,\lambda}}\leqslant\nu_w(\lambda)$ uniformly in
$\gamma$ and $n$. Consequently, for all $\gamma,\gamma'\in\Gamma$,
\begin{equation}\label{eq:CT-admissible}
\bigl|[w]^\circ_{\gamma',\gamma}\bigr|\;\leqslant\;e_\lambda
\left(\norm{w}+\nu_w(\lambda)\right)\;\expo{-\frac{\lambda}{2\sqrt2}\,d_\star(\gamma,\gamma')}\;,
\end{equation}
with $e_\lambda$ 
defined in \eqref{eq:const_e}.
\end{proposition}

\smallskip

Together with Lemma~\ref{lem:bridge}, inequality \eqref{eq:CT-admissible} gives a second
proof of Theorem~\ref{theo:fourier-admissible} for $w\in\bb F_a$. However, the rate is worse, since it inherits the factor $\sfrac{1}{2\sqrt2}$ of
\eqref{eq:CT-frame}, and $\lambda$ is restricted to $\s I_a$. The real use of the proposition is dynamical. Since
$\rr d^{(n)}_\gamma$ commutes with $h_B$, conjugating the full Hamiltonian
$h_{B,\mu,\varsigma}=h_{B,\mu}+\varsigma w$ only produces the bounded perturbation
$\varsigma \rr v^{(n)}_{\gamma,\lambda}$. The same argument therefore controls the propagator
$\expo{\ii th_{B,\mu,\varsigma}}$ (Section~\ref{sub:propagator}).

\subsection{The admissibility condition in the original metric}
\label{sub:in-d}

It is instructive to read the admissibility condition \eqref{eq:W-assumption-star} for
the cyclotron metric in terms of the original metric $d$ of \eqref{eq:Xi-22}. For
$\gamma=(\bl,r)$, $\gamma'=(\bl',r')$ one has
\[
\bigl|\phi_\star(r)-\phi_\star(r')\bigr|\;=\;\sqrt2\,\bigl|\sqrt r-\sqrt{r'}\bigr|\;=\;
\frac{\sqrt2\,|r-r'|}{\sqrt r+\sqrt{r'}}\;,
\]
so that, for $p=1$, the condition $w\in\bb W^\star_{\nu,1}$ reads
\begin{equation*}
\bigl|[W_w]_{\gamma,\gamma'}\bigr|\;\leqslant\;C\;
\expo{-\nu\frac{|\bl-\bl'|_1}{\lB}}\;
\expo{-\sqrt{2}\,\nu\frac{|r-r'|}{\sqrt{r}+\sqrt{r'}}}\;.
\end{equation*}
The decay in the Landau index is therefore not uniform: its rate is $\nu$ per unit of
cyclotron radius, not per Landau level. Let $\Delta:=|r-r'|$ and $r_-:=\min\{r,r'\}$. At
the bottom of the spectrum, $r_-=0$, the energetic factor is $\expo{-\nu\sqrt{2\Delta}}$,
i.e.\ of the form \eqref{eq:xi-class} with $p=\sfrac12$. For $r_-\gg\Delta$ it is
approximately $\expo{-\nu(\sfrac{\Delta}{\sqrt{2r_-}})}$, a pure exponential whose rate degrades like
$r_-^{-\sfrac{1}{2}}$. Thus a single bound in $d_\star$ encodes what, in $d$, appear as two
unrelated behaviours. Nor can the energetic factor be replaced by a pure exponential in
$\Delta$ with a prefactor depending on the base point only. In fact, for fixed $r_-$ and every
$\nu'>0$, $\expo{-\sqrt2\nu\sfrac{\Delta}{(\sqrt{r_-+\Delta}+\sqrt{r_-})}}\expo{\nu'\Delta}$ is
unbounded as $\Delta\to\infty$. That the classes $\bb W_{\nu,p}$ and $\bb W^\star_{\nu,p}$
are actually different, and not only their defining bounds, is the content of
Proposition~\ref{prop:strict}.

\section{Perturbed free magnetic dynamics}
\label{sec:background}

By Theorem~\ref{theo:rigidity}, outside $\bb{M}_B$ the dynamics no longer preserves the
local structure exactly. This section replaces exact preservation by approximate
locality, in the form of a \virg{light cone} and of Lieb--Robinson bounds. Throughout,
\begin{equation}\label{eq:short}
h_\varsigma\;\equiv\;h_{B,\mu,\varsigma}\;=\;h_{B,\mu}+\varsigma w\;,\qquad
\tau^\varsigma_t\;\equiv\;\tau_{B,\mu,\varsigma,t}\;,\qquad
\n L_\varsigma\;\equiv\;\n L_{B,\mu,\varsigma}\;,
\end{equation}
for the one-particle Landau Hamiltonian perturbed by the
bounded background potential 
$w$ (normalized by $\norm{w}=1$), the induced quasi--free Bogoliubov dynamics, and its Liouvillian, respectively. For Fourier--Stieltjes potentials
the constants also depend on $\norm{w}_{\rm F}\geqslant\norm{w}$. The hypotheses on $w$ are
stated separately in each result. \emph{Boundedness} suffices for the existence, the core
property and the local generation of the dynamics (Section~\ref{sub:core-pert}) and for its
stroboscopic structure (Section~\ref{sub:interaction-picture}). \emph{Admissibility} gives
the locality of the hopping coefficients (Section~\ref{sub:hopping-new}) and of the
Liouvillian. The Fourier classes $\bb F_a$ and $\bb F_{a,\beta}$ give the finite propagation
speed (Section~\ref{sub:propagator}), the Lieb--Robinson bounds (Section~\ref{sub:LR-manybody})
and the almost--locality of the dynamics (Section~\ref{sub:almost-local}). For these last three properties admissibility alone is not sufficient for the arguments
given here, and we need the Fourier classes. Whether this is a technical limitation or an
intrinsic one is not known to us. The proofs are deferred to Appendix~\ref{ap:proof_S3}.

\subsection{Hopping coefficients and local Hamiltonians}
\label{sub:hopping-new}
The perturbed Hamiltonian enters the many--body dynamics through its hopping coefficients.
Recall from \eqref{eq:hopp_coef} that the hopping coefficients of a one--body Hamiltonian
$h$ are the entries of its dual matrix,
\[
h(\gamma,\gamma')\;=\;[W_h]_{\gamma,\gamma'}\;=\;\ip{S^{-1}\chi_\gamma}{h\,S^{-1}\chi_{\gamma'}}\;,
\qquad\gamma,\gamma'\in\Gamma\;,
\]
that is, the matrix elements of $h$ between vectors of the dual frame. For the perturbed
Hamiltonian they split into a Landau part, which is diagonal in the level index, and a
background part, whose decay is precisely what admissibility controls.

\begin{lemma}\label{lem:hopping-decay-new}
The hopping coefficients of $h_{\varsigma}\equiv h_{B,\mu,\varsigma}$ are
\begin{equation}\label{eq:hopping-exact}
h_{\varsigma}(\gamma,\gamma')\;=\;\delta_{r,r'}\,(\epsilon_r-\mu)\,[G^+]_{\gamma,\gamma'}
\;+\;\varsigma\,[W_w]_{\gamma,\gamma'}\;,\qquad\gamma,\gamma'\in\Gamma\;.
\end{equation}
If $w\in\bb W^\star_{\nu,p}$, then
\begin{equation}\label{eq:hopping-new}
\bigl|h_{\varsigma}(\gamma,\gamma')\bigr|\;\leqslant\;
\delta_{r,r'}\,|\epsilon_r-\mu|\,C_\ast\,\expo{-\nu_\ast d_\star(\gamma,\gamma')}\;+\;
|\varsigma|\,\norm{w}_{\bb W^{\star}_{\nu,p}}\;\xi_{\nu,p}\bigl(d_{\star}(\gamma,\gamma')\bigr)\;.
\end{equation}
\end{lemma}

\smallskip

The two terms in \eqref{eq:hopping-new} behave differently. The Landau part carries the
unbounded weight $|\epsilon_r-\mu|$, but only within the diagonal blocks $r=r'$. Off these
blocks the coefficients reduce to $\varsigma[W_w]_{\gamma,\gamma'}$, and are therefore
bounded by $|\varsigma|\,\norm{w}_{\bb W^{\star}_{\nu,p}}\,\xi_{\nu,p}(d_\star)$, with no energy
weight at all. On the other hand, the exact energy diagonality of the free hopping
coefficients \cite[Lem.~4.11]{DeNittis-free} is lost. The background couples distinct
Landau levels, and their coupling decays in the cyclotron metric $d_\star$, not in the
original metric $d$.

\smallskip

The local Hamiltonians $H^\Lambda$ of \eqref{eq:hopp_coef} are quadratic in the field
operators, so the local dynamics they generate is again quasi--free. The next result
identifies its one--body Hamiltonian. Since the frame is not orthogonal, this is \emph{not} the
orthogonal compression of $h$ to $\HH_\Lambda:={\rm span}\{\chi_\gamma\}_{\gamma\in\Lambda}$,
but the oblique compression defined by the truncated reconstruction operator $\imath_\Lambda$
of \eqref{eq:rec_can}.

\smallskip

Let $h$ be magnetically compatible and $\Lambda\in\s P_f(\Gamma)$.  The operator
\[
h_\Lambda\;:=\;\imath_\Lambda\,h\,\imath_\Lambda^{*}\;=\;\sum_{\gamma,\gamma'\in\Lambda}h(\gamma,\gamma')\,
\ketbra{\chi_\gamma}{\chi_{\gamma'}}
\]
has finite rank and range in $\HH_\Lambda$, and is self--adjoint since
$h(\gamma,\gamma')=\overline{h(\gamma',\gamma)}$. We use the convention
\[
\dGamma\bigl(\ketbra{\phi}{\psi}\bigr)\;:=\;a^*(\phi)\,a(\psi)\;,
\]
extended by linearity to all trace--class (and in particular all finite--rank) operators on $\HH$ (\cf 
\cite[Prop.~3.4]{DeNittis-free}).

\begin{lemma}\label{lem:dGamma-local}
Let $h$ be magnetically compatible and $\Lambda\in\s P_f(\Gamma)$. Then
\[
H^\Lambda\;=\;\dGamma(h_\Lambda)\;,\qquad
\tau^\Lambda_t\bigl(a(\phi)\bigr)\;=\;a\bigl(\expo{\ii th_\Lambda}\phi\bigr)\;,\qquad
\phi\in\HH\;.
\]
\end{lemma}

\smallskip

In general $h_\Lambda\neq\pi_\Lambda h\pi_\Lambda$
where $\pi_\Lambda$ is the orthogonal
projection onto $\HH_\Lambda$.
Already for $\Lambda=\{\gamma\}$ and
$h=h_{B,\mu}$ one has $h_\Lambda=(\epsilon_r-\mu)\norm{S^{-1}\chi_\gamma}^2
\ketbra{\chi_\gamma}{\chi_\gamma}$, while $\pi_\Lambda h\pi_\Lambda=(\epsilon_r-\mu)
\ketbra{\chi_\gamma}{\chi_\gamma}$, and $\norm{S^{-1}\chi_\gamma}\neq1$ for a non--tight frame.
Thus, Lemma~\ref{lem:dGamma-local} states that the local dynamics is quasi--free and is generated by the \emph{oblique compression} $h_\Lambda$
rather than by the \emph{orthogonal} one $\pi_\Lambda h\pi_\Lambda$.

\subsection{From background potentials to interactions}
\label{sub:interactions}
In the theory of quantum lattice systems a dynamics is specified by an
\emph{interaction}, that is, a map $\Phi$ which assigns to every finite region $X$ a
self--adjoint element $\Phi(X)$ of the local algebra $\rr{A}_X$, and the locality of the
dynamics is controlled by norms of $\Phi$ which weigh the size of $\Phi(X)$ against the
diameter of $X$ \cite{Nachtergaele-Sims-Young}. The quasi--free dynamics $\tau^\varsigma$
fits into this scheme, since in the frame the second quantization of $w$ is an interaction
of range two. In this subsection we make this dictionary explicit, and we show what
admissibility and the Fourier classes mean in this language.

\begin{definition}[Background interaction]\label{def:Phi-w}
Let $w$ be a potential. The \emph{background interaction} $\Phi_w$ is the map on $\s P_f(\Gamma)$
defined by
\[
\begin{aligned}
\Phi_w(\{\gamma\})\;&:=\;[W_w]_{\gamma,\gamma}\,a^*_\gamma a_\gamma\;,&&\\
\Phi_w(\{\gamma,\gamma'\})\;&:=\;[W_w]_{\gamma,\gamma'}\,a^*_\gamma a_{\gamma'}+
[W_w]_{\gamma',\gamma}\,a^*_{\gamma'} a_{\gamma}\;,&&\qquad\text{if}\;\;\gamma\neq\gamma'\;,\\
\Phi_w(X)\;&:=\;0\;,&&\qquad \text{if}\;\;|X|\geqslant3\;.
\end{aligned}
\]
\end{definition}

\smallskip

Since $w$ and $S^{-1}$ are self--adjoint, $[W_w]_{\gamma',\gamma}=\overline{[W_w]_{\gamma,\gamma'}}$,
and therefore every $\Phi_w(X)$ is a self--adjoint even element of $\rr A_X$. By
Lemma~\ref{lem:hopping-decay-new} and Lemma~\ref{lem:dGamma-local}, and since the hopping
coefficients depend linearly on the one--body Hamiltonian, the local Hamiltonians of the
perturbed dynamics split on $\Lambda\in\s P_f(\Gamma)$ as
\[
H^\Lambda_\varsigma\;=\;H^\Lambda_{B,\mu}\;+\;\varsigma\sum_{X\subseteq\Lambda}\Phi_w(X)\;,
\]
with $H^\Lambda_{B,\mu}$ the local Hamiltonian induced by the one--body Landau operator
$h_{B,\mu}$, whose hopping coefficients are
$\delta_{r,r'}\,(\epsilon_r-\mu)\,[G^+]_{\gamma,\gamma'}$ (cf.\ Lemma~\ref{lem:hopping-decay-new}).
The perturbed dynamics is thus generated by a free part
with unbounded but energy--diagonal coefficients, which by Theorem~\ref{theo:rigidity}
generates a strictly local dynamics, plus a bounded interaction of range two. 
The lattice
analogue is a system with unbounded on--site terms and bounded couplings  (as for the lattices
of oscillators of \cite{Nachtergaele-Raz-Schlein-Sims}). There are, however, two differences. The local
algebras of disjoint regions do not graded--commute, and the free part is not on--site, its
coefficients $[G^+]_{\gamma,\gamma'}$ being only localized (Lemma~\ref{lem:G-plus-loc}).

\smallskip

Interactions are measured by the following norms. Let $d_\phi$ be a reparametrized metric
and $F:[0,\infty)\to(0,1]$ a non--increasing function with $F(0)=1$. For an interaction
$\Phi$ on $\Gamma$ set
\begin{equation}\label{eq:F-norm}
\norm{\Phi}_{F,\phi}\;:=\;\sup_{\gamma,\gamma'\in\Gamma}\left(
\frac{1}{F\bigl(d_\phi(\gamma,\gamma')\bigr)}\sum_{X\ni\gamma,\gamma'}\norm{\Phi(X)}\right)\;.
\end{equation}
For quantum lattice systems the norms \eqref{eq:F-norm} are used together with a
\emph{uniform summability} of $F$ of the type
$\sup_{\gamma}(\sum_{\gamma'}F(d_\phi(\gamma,\gamma')))<\infty$, along with a convolution property
of $F$ \cite{Nachtergaele-Sims-Young}. The supremum in \eqref{eq:F-norm} contains two
pieces of information of a different nature. For $\gamma\neq\gamma'$ it measures the
\emph{range} of the interaction, and for $\gamma=\gamma'$ the total strength of the terms
acting on a single site.

\smallskip

In the rest of this section we study what the admissibility of a potential means for the
associated interaction. We start from a simple observation. For every $\gamma\in\Gamma$ and $\gamma'\neq\gamma\in\Gamma$ one has
\[
\norm{\Phi_w(\{\gamma\})}\;=\;\bigl|[W_w]_{\gamma,\gamma}\bigr|\;,\qquad
\norm{\Phi_w(\{\gamma,\gamma'\})}\;\leqslant\;2\,\bigl|[W_w]_{\gamma,\gamma'}\bigr|.
\]
Indeed, for a unit vector $\phi$ the CAR relations imply that $a^*(\phi)a(\phi)$ is a non--zero orthogonal projection, of norm one.
Moreover $\norm{a^*(\phi)a(\psi)}\leqslant\norm\phi\,\norm\psi$.
The two relations then follow from $\norm{\chi_\gamma}=1$ and from the hermiticity
$[W_w]_{\gamma',\gamma}=\overline{[W_w]_{\gamma,\gamma'}}$. In other words, the frame matrix of $w$
controls the size of every term of $\Phi_w$. 
Combined with admissibility, this observation gives at once the decay of the pair terms. If
$w\in\bb W^\phi_{\nu,p}$, then
\[
\sum_{X\ni\gamma,\gamma'}\norm{\Phi_w(X)}\;\leqslant\;2\,\norm{w}_{\bb W^\phi_{\nu,p}}\,
\xi_{\nu,p}\bigl(d_\phi(\gamma,\gamma')\bigr)\;,\qquad\gamma\neq\gamma'\;,
\]
since $\Phi_w$ vanishes on regions with more than two points, so that $\{\gamma,\gamma'\}$ is
the only region contributing to the sum, and its frame coefficient is bounded by
\eqref{eq:W-assumption-star2}. Moreover,
\begin{equation}\label{eq:bound_norm}
\sum_{X\ni\gamma}\norm{\Phi_w(X)}\;\leqslant\;2\,\norm{w}_{\bb W^\phi_{\nu,p}}\,
\sum_{\gamma'\in\Gamma}\xi_{\nu,p}\bigl(d_\phi(\gamma,\gamma')\bigr)\;,
\end{equation}
in view of the same bound, since the regions containing $\gamma$ are $\{\gamma\}$ and the
pairs $\{\gamma,\gamma'\}$ with $\gamma'\neq\gamma$, and the diagonal term is accounted for by
$\xi_{\nu,p}(0)=1$. The first estimate concerns the range of $\Phi_w$, the second the total
strength of the terms acting on a single site. Whether the latter is bounded uniformly in
$\gamma$ depends only on the summability of $\xi_{\nu,p}$ on $(\Gamma,d_\phi)$. For the  original metric $d$ one has the following result.
\begin{proposition}
\label{prop:Phi-w}
Let $w$ be a potential and $\Phi_w$ the associated background interaction.
For the original metric $d$ (with $\phi={\rm id}$) the function $\xi_{\nu,p}$ is uniformly summable on
$(\Gamma,d)$, and $w\in\bb W_{\nu,p}$ implies
\[
\norm{\Phi_w}_{\xi_{\nu,p},{\rm id}}\;\leqslant\;2\,M_{\nu,p}\,\norm{w}_{\bb W_{\nu,p}}\;,\qquad
M_{\nu,p}\;:=\;\sup_{\gamma\in\Gamma}\left(\sum_{\gamma'\in\Gamma}\xi_{\nu,p}\bigl(d(\gamma,\gamma')\bigr)\right)\;<\;\infty\;.
\]
\end{proposition}

\smallskip

For the cyclotron metric the situation is different. In fact, no function $F$ is uniformly
summable on $(\Gamma,d_\star)$. Indeed, let $\gamma=(\bl,r)$ with $r\geqslant1$, and let $S_\gamma$
be the set of points $\gamma'=(\bl,r')$ with $r\leqslant r'\leqslant r+\sqrt{\sfrac r2}$. It
contains $\lfloor\sqrt{\sfrac r2}\rfloor+1>\sqrt{\sfrac r2}$ points, and each of them lies within
unit distance of $\gamma$, since
\[
d_\star(\gamma,\gamma')\;=\;\frac{\sqrt2\,(r'-r)}{\sqrt r+\sqrt{r'}}\;\leqslant\;
\frac{\sqrt2\,\sqrt{\sfrac r2}}{2\sqrt r}\;=\;\frac12\;,\qquad\gamma'\in S_\gamma\;.
\]
Since $F$ is positive, the sum over $\Gamma$ is bounded below by the sum over $S_\gamma$, and
since $F$ is non--increasing, every term of the latter is at least $F(1)$. Therefore
\[
\sum_{\gamma'\in\Gamma}F\bigl(d_\star(\gamma,\gamma')\bigr)\;\geqslant\;
\sum_{\gamma'\in S_\gamma}F\bigl(d_\star(\gamma,\gamma')\bigr)\;\geqslant\;
|S_\gamma|\,F(1)\;\geqslant\;F(1)\,\sqrt{\frac r2}\;.
\]
The right--hand side grows like $\sqrt r$, so the supremum over $\gamma$ is infinite, however
fast $F$ decays. The obstruction is purely geometric since about $\sqrt r$ Landau levels lie
within unit $d_\star$--distance of the $r$--th one, whatever the potential.

\begin{proposition}\label{prop:Phi-w-2}
Let $w$ be a potential and $\Phi_w$ the associated background interaction.
If $w\in\bb W^\star_{\nu,p}$ then
\[
\sum_{X\ni\gamma}\norm{\Phi_w(X)}\;\leqslant\;C_{\nu,p}\,\norm{w}_{\bb W^\star_{\nu,p}}\,(1+r)^{\frac12}\;,
\qquad\gamma=(\bl,r)\;,
\]
with $r=[\gamma]_r$ the energy component of $\gamma$ and
 $C_{\nu,p}>0$ 
a constant which depends only on $\nu$, $p$ and the lattice $\s L$.
\end{proposition}

\smallskip

Propositions~\ref{prop:Phi-w} and~\ref{prop:Phi-w-2} compare the two metrics. In the original
metric an admissible potential has a background interaction of finite norm in the usual
sense, but by Proposition~\ref{prop:strict} already $\cos(\bk_0\cdot\bx)$ is not admissible
relative to $d$, so that these norms miss the simplest local potentials. In the cyclotron
metric all the potentials of Section~\ref{sub:fourier-criterion} have pair terms of finite
range, but the single--site sums grow like $(1+r)^{\sfrac12}$, and no $F$ is uniformly
summable on $(\Gamma,d_\star)$. The obstruction is geometric, not due to the potential. For
this reason the propagation bounds of Section~\ref{sub:propagator} are not derived from a
lattice Lieb--Robinson bound for $\Phi_w$, but from an estimate of the one--body propagator on
the Hilbert space.
\smallskip

The Fourier classes, on which the results of Sections~\ref{sub:propagator}--\ref{sub:almost-local}
rely, play a different role. They do
not bound sums of norms of interaction terms, as \eqref{eq:F-norm} does. They bound, in
operator norm, the commutator of $w$ with the phase--space weight
(Proposition~\ref{prop:conj-potential}).

\subsection{Local generation of the perturbed dynamics}
\label{sub:core-pert}

By Theorem~\ref{theo:rigidity}, for $\varsigma\neq0$ the dynamics $\tau^\varsigma$ does not
preserve the local algebras $\rr A_\Lambda$. It nevertheless keeps two basic locality
properties of the free dynamics: its generator is determined by its action on the local
algebra $\rr A_{\rm loc}$, and the dynamics itself is the limit of the finite--volume
dynamics generated by the local Hamiltonians $H^\Lambda$ of \eqref{eq:hopp_coef}. Both
properties hold for every bounded background potential.

\smallskip

Alongside the short notation \eqref{eq:short}, we introduce also
\[
H^\Lambda_{\varsigma}\;:=\;\dGamma(\imath_\Lambda\,h_\varsigma\,\imath_\Lambda^{*})\;, \qquad 
\tau^{\varsigma,\Lambda}_{t}(\;\cdot\;)\;:=\;\expo{\ii t H^\Lambda_{\varsigma}}(\;\cdot\;)\expo{-\ii t H^\Lambda_{\varsigma}}
\]
for the local Hamiltonians and the local dynamics respectively. 
\begin{theorem}[Local generation of the perturbed dynamics]
\label{theo:core-perturbed}
Let $w\in\bb{B}(\s{H})$ be a bounded  background potential and $\varsigma\in\R$.
Then:
\begin{enumerate}[label=\emph{(\roman*)}]
\item 
$\rr A_{\rm loc}\subset \rr D(\n L_\varsigma)$ is a core for $\n L_\varsigma$ and
\[
\n L_\varsigma(a(\phi))\;=\;-a(h_{\varsigma}\phi)\;,\qquad \forall\,\phi\in\s D(h_B)\;;
\]
\item the one-body Hamiltonian $h_{\varsigma}$ is magnetically compatible and the family of local Hamiltonians
$\{H^\Lambda_{\varsigma}\}_{\Lambda\in\s P_f(\Gamma)}$ forms a $0$--chain realizing
$\n L_\varsigma$ on $\rr A_{\rm loc}$;
\item the full perturbed dynamics is generated locally in the sense that
\begin{equation}\label{eq:conv-pert}
\lim_{\Lambda\nearrow\Gamma}\,\bigl\|\tau^{\varsigma,\Lambda}_{t}(A)
-\tau^\varsigma_{t}(A)\bigr\|\;=\;0\;,\qquad A\in\rr{A}\;,
\end{equation}
uniformly for $t$ in compact intervals.
\end{enumerate}
\end{theorem}

\smallskip

No locality of $w$ is needed. The core property and the local generation of the dynamics
are questions of domains, and a bounded background perturbation does not change the domain,
$\s D(h_{B,\mu,\varsigma})=\s D(h_B)$. The key point of the proof is that $h_{B,\mu}$
commutes with the truncated reconstruction operators, $h_{B,\mu}\imath_\Lambda=\imath_\Lambda h_{B,\mu}$
on $\s D(h_B)$, because $\chi_\gamma$ and $S^{-1}\chi_\gamma$ are eigenvectors of $h_B$ with
the same eigenvalue. The locality of $w$ enters only when quantitative \emph{propagation bounds} are
required, as in Sections~\ref{sub:propagator}--\ref{sub:almost-local}. Finally, as for the
free dynamics \cite[Rem.~3.8]{DeNittis-free}, the convergence \eqref{eq:conv-pert} is not, in general,
uniform in $t\in\R$.
\subsection{Interaction picture and stroboscopic structure}
\label{sub:interaction-picture}

The unperturbed part $h_{B,\mu}$ of $h_\varsigma$ is unbounded but dynamically trivial.
It generates the strictly local dynamics $\tau_{B,\mu}$, which is periodic of period
$T:=\sfrac{2\pi}{\eB}$ up to a gauge phase \cite[Prop.~4.10]{DeNittis-free}. All the
non--locality of $\tau^\varsigma$ comes from the bounded background perturbation. The interaction
picture separates the two: the fast cyclotron motion is factored out exactly, and what
remains is a dynamics generated by a \emph{bounded}, time--periodic potential. This is
the natural setting both for perturbative statements in $\varsigma$ and for the
stroboscopic description over one cyclotron period, where the background acts, to first
order, through its Landau--level average.

\begin{definition}[Interaction picture]\label{def:int-picture}
For $t\in\R$ let
\[
\widetilde w_t\;:=\;\expo{-\ii th_{B,\mu}}\,w\,\expo{\ii th_{B,\mu}}\;,\qquad
\rr u_t\;:=\;\expo{-\ii th_{B,\mu}}\expo{\ii th_\varsigma}\;,
\]
and let $\alpha_t$ be the Bogoliubov automorphism induced by $\rr u_t$,  namely
$\alpha_t(a(\phi)):=a(\rr u_t\phi)$.
\end{definition}

\smallskip

Two properties follow directly from the definition. First, $\widetilde w_t$ is
$T$--periodic, $\widetilde w_{t+T}=\widetilde w_t$, since
$\expo{\ii Th_{B,\mu}}=-\expo{-\ii\mu T}\,\unit$ is a scalar. Second, the passage to the
interaction picture does not change the moduli of the matrix elements in the frame. More precisely one has 
\[
\bigl|[N_{\widetilde w_t}]_{\gamma,\gamma'}\bigr|=\bigl|[N_w]_{\gamma,\gamma'}\bigr|\;,\qquad
\bigl|[W_{\widetilde w_t}]_{\gamma,\gamma'}\bigr|=\bigl|[W_w]_{\gamma,\gamma'}\bigr|\;,\qquad
\bigl|[\widetilde w_t]^\circ_{\gamma,\gamma'}\bigr|=\bigl|[w]^\circ_{\gamma,\gamma'}\bigr|
\]
for every $t\in\R$. In particular this implies $\norm{\widetilde w_t}_{\bb W^{\star}_{\nu,p}}=
\norm{w}_{\bb W^{\star}_{\nu,p}}$. The reason is that $\chi_\gamma$ and $S^{-1}\chi_\gamma$ are eigenvectors
of $h_{B,\mu}$ with the same eigenvalue $\epsilon_r-\mu$, so $\expo{\ii th_{B,\mu}}$
multiplies both by the same phase $\expo{\ii t(\epsilon_r-\mu)}$, and the three matrices
of $\widetilde w_t$ differ from those of $w$ only by the factor
$\expo{-\ii t(\epsilon_r-\epsilon_{r'})}$. Thus admissibility, and every bound expressed
through the moduli of the frame matrices, is preserved along the interaction picture.

\begin{lemma}[Interaction picture]\label{lem:tilde-w}
The family $\{\rr u_t\}_{t\in\R}$ is the unique strongly continuous family of unitaries
such that $\rr u_0=\unit$ and
\[
\frac{\dd}{\dd t}\,\rr u_t\phi\;=\;\ii\varsigma\,\widetilde w_t\,\rr u_t\phi\;,\qquad
\phi\in\s D(h_B)\;.
\]
Moreover $\tau^\varsigma_t=\tau_{B,\mu,t}\circ\alpha_t$ for every $t\in\R$.
\end{lemma}

\smallskip

The interaction picture thus replaces the unbounded part of the hopping matrix, which
generates the strictly local and $T$--periodic dynamics $\tau_{B,\mu}$, by the bounded
time--dependent generator $\varsigma\widetilde w_t$. The periodicity of $\tau_{B,\mu}$
survives the perturbation in the following \emph{stroboscopic} form. Let
\begin{equation}\label{eq:average}
\langle w\rangle\;:=\;\frac1T\int_0^T\widetilde w_s\,\dd s\;=\;\sum_{r\in\N_0}\pi_r\,w\,\pi_r
\end{equation}
be the time average of the interaction--picture potential, the integral being understood
in the strong sense. This average  is the Landau--level projected potential. Indeed, to check the second equality in \eqref{eq:average} it is enough to observe that
$\pi_r\widetilde w_s\pi_{r'}=\expo{-\ii s(\epsilon_r-\epsilon_{r'})}\pi_rw\pi_{r'}$, and
the average over a period vanishes unless $r=r'$, since $\epsilon_r-\epsilon_{r'}\in\eB\Z$. From its very definition it follows that
$\norm{\langle w\rangle}\leqslant\norm w$. Moreover the second equality in \eqref{eq:average} implies that  $\langle w\rangle$ commutes with $h_B$, and that
its frame matrix is the energy--diagonal part of that of $w$. More precisely 
\[
[\langle w\rangle]^\circ_{\gamma,\gamma'}\;=\;\delta_{r,r'}\,[w]^\circ_{\gamma,\gamma'}\;,
\qquad\gamma=(\bl,r)\,,\ \gamma'=(\bl',r')\;.
\]

\smallskip

The next result describes the perturbed dynamics at integer multiples of the cyclotron
period $T$. Over one period the fast cyclotron rotation returns to the identity, up to
parity and a gauge phase, and only the slow effect of the background remains, encoded in
the unitary $\rr u_T$. Item (i) states this exactly: the stroboscopic dynamics is the
iteration of a single Floquet automorphism. Item (ii) identifies this automorphism to
first order in $\varsigma$: over one period the background acts through its Landau--level
average $\langle w\rangle$.

\begin{theorem}[Stroboscopic dynamics]\label{thm:floquet}
Let $w\in\bb{B}(\s{H})$ be a bounded  background potential and $\varsigma\in\R$. Let $\bar\alpha$ be the Bogoliubov automorphism of
$\expo{\ii\varsigma T\langle w\rangle}$, namely $\bar\alpha(a(\phi)):=a(\expo{\ii\varsigma T\langle w\rangle}\phi)$.
\begin{enumerate}[label=\emph{(\roman*)}]
\item \emph{Floquet structure.} Since $\rr u_{t+T}=\rr u_t\,\rr u_T$ for all $t\in\R$, one
has $\rr u_{nT}=\rr u_T^{\,n}$, hence $\alpha_T^n=\alpha_{nT}$, and, the three factors
commuting with each other,
\[
\tau^\varsigma_{nT}\;=\;\sigma^n\circ\vartheta_{-n\mu T}\circ\alpha_{nT}\;,
\qquad n\in\Z\;,
\]
where $\sigma^n$ is the identity for $n$ even and the parity $\sigma$ for $n$ odd.
\item \emph{First--order averaging.} From
\[
\bigl\|\rr u_T-\expo{\ii\varsigma T\langle w\rangle}\bigr\|\;\leqslant\;\varsigma^2T^2\norm{w}^2
\]
one infers
\[
\Bigl\|\tau^\varsigma_{nT}\bigl(a(\phi)\bigr)-\bigl(\sigma\circ\vartheta_{-\mu T}\circ
\bar\alpha\bigr)^n\bigl(a(\phi)\bigr)\Bigr\|\;\leqslant\;|n|\,(\varsigma T)^2\norm{w}^2\norm{\phi}\;
\]
 for every $\phi\in\HH$ and $n\in\Z$.
\end{enumerate}
\end{theorem}

\smallskip

For $t=nT$, recalling that $\norm w=1$ and taking $\norm\phi=1$, the estimate in (ii)
reads
\[
\Bigl\|\tau^\varsigma_{t}\bigl(a(\phi)\bigr)-\bigl(\sigma\circ\vartheta_{-\mu T}\circ
\bar\alpha\bigr)^n\bigl(a(\phi)\bigr)\Bigr\|\;\leqslant\;|t|\,\varsigma^2T\;.
\]
The right--hand side is small as long as
$|t|\ll(\varsigma^2T)^{-1}=\eB/(2\pi\varsigma^2)$. On this time scale, the perturbed
dynamics observed at multiples of the cyclotron period is therefore the cyclotron
automorphism $\sigma\circ\vartheta_{-\mu T}$ \cite[Prop.~4.10]{DeNittis-free} composed
with the Bogoliubov dynamics of $\langle w\rangle$.
 The latter preserves
every Landau level and acts within each of them through $\pi_rw\pi_r$. In other words, to
first order the background does not couple distinct Landau levels. Inter--level
transitions are a second--order effect, of relative size $(\varsigma T)^2=
4\pi^2(\sfrac{\varsigma}{\eB})^2$ per period. This is the dynamical counterpart of the reduction
to a single Landau level.

\subsection{Finite propagation speed of the one--body dynamics}\label{sub:propagator}

Since $\tau^\varsigma_t(a(\phi))=a(\expo{\ii th_\varsigma}\phi)$, the locality of the
perturbed dynamics is encoded in the matrix elements of the one--body propagator between
frame vectors. For $\varsigma=0$ they do not spread at all since up to a phase they equal the
overlaps $\ip{\chi_{\gamma'}}{\chi_\gamma}$ at every time. For $\varsigma\neq0$ we show that they propagate with a finite velocity $v_\lambda$ in
the cyclotron metric, uniformly in the Landau levels, and decay exponentially outside the
region $d_\star(\gamma,\gamma')\leqslant v_\lambda|t|$. The proof combines the phase--space
Combes--Thomas estimate (Lemma~\ref{lem:phase-space-CT0}) with the bound on conjugated
potentials (Proposition~\ref{prop:conj-potential}).

\smallskip

We write $u_t(\gamma,\gamma'):=[N_{\expo{\ii th_\varsigma}}]_{\gamma,\gamma'}=\ip{S^{-1}\chi_\gamma}
{\expo{\ii th_\varsigma}\chi_{\gamma'}}$ for the transfer matrix of the propagator, so that
\begin{equation}\label{eq:tau-on-fields}
\expo{\ii th_\varsigma}\chi_{\gamma'}\;=\;\sum_{\gamma\in\Gamma}u_t(\gamma,\gamma')\,\chi_\gamma\;,
\qquad
\tau^\varsigma_t(a_{\gamma'})\;=\;\sum_{\gamma\in\Gamma}\overline{u_t(\gamma,\gamma')}\;a_\gamma\;,
\end{equation}
by the reconstruction formula and the antilinearity of $a(\cdot)$. By
Lemma~\ref{lem:frame-calculus}\,(iii), $u_{t+s}=u_tu_s$ and $u_0=P_G$.
We use the notation $[x]_+:=\max\{x,0\}$ for the positive part of $x\in\R$.

\begin{theorem}[Level--uniform propagation speed]\label{thm:light-cone}
Let $w\in\bb F_a$, $\varsigma\in\R$ and $\lambda\in\s I_a\setminus\{0\}$, and set
\begin{equation}\label{eq:velocity}
v_\lambda\;:=\;\frac{2\sqrt2\,|\varsigma|\,\nu_w(\lambda)}{\lambda}\;,
\end{equation}
where $\nu_w$ and $\s I_a$ are defined in \eqref{eq:nu-w}
and \eqref{def:I_a}, respectively.
Then, for all $\gamma,\gamma'\in\Gamma$ and $t\in\R$,
\begin{enumerate}[label=\emph{(\roman*)}]
\item the matrix elements of the one--body propagator satisfy
\[
\bigl|\ip{\chi_{\gamma'}}{\expo{\ii th_\varsigma}\chi_\gamma}\bigr|\;\leqslant\;
e_\lambda\,
\expo{-\frac{\lambda}{2\sqrt2}\left[d_\star(\gamma,\gamma')-v_\lambda|t|\right]_+}\;,
\]
with $e_\lambda$ 
defined in \eqref{eq:const_e};
\item the coefficients $u_t(\gamma',\gamma)$ of the expansion of the propagator  \eqref{eq:tau-on-fields} satisfy, for every $0<\eta<\min\bigl\{\sfrac{\lambda}{2\sqrt2},\nu_\ast\bigr\}$,
\[
\bigl|u_t(\gamma',\gamma)\bigr|\;\leqslant\;C_\ast\,m^{\rm sp}_{\nu_\ast-\eta}\,e_\lambda\,
\expo{-\eta\left[d_\star(\gamma,\gamma')-v_\lambda|t|\right]_+}\;,
\]
with $m^{\rm sp}_{\varepsilon}$ defined by \eqref{eq:m-sp}.\end{enumerate}
 \end{theorem}

\smallskip

The bounds are uniform in the Landau levels of $\gamma$ and $\gamma'$. {Let us point out that, within the present proof, the hypothesis $w\in\bb F_a$ cannot be
weakened to the admissibility $w\in\bb W^\star_{\nu,1}$, which holds by
Theorem~\ref{theo:fourier-admissible}. What enters is
the bound on the conjugated potentials of Proposition~\ref{prop:conj-potential}, which makes essential use of the Fourier
representation of $w$, and not of the decay of its frame matrix. The same applies to
Theorem~\ref{thm:gevrey-cone} below.} For $\varsigma=0$
one has $v_\lambda=0$, and (i) is consistent with the almost--orthogonality
\eqref{eq:magloc} of the frame and with the vanishing Lieb--Robinson velocity
of the strictly local dynamics.

\begin{remark}[The velocity and the semiclassical drift]\label{rem:drift}
Since $\nu_w$ is convex with $\nu_w(0)=0$, the velocity $v_\lambda$ is increasing in
$\lambda$, and by \eqref{eq:nu-small} its smallest value is
\[
v_0\;:=\;\lim_{\lambda\downarrow0}v_\lambda\;=\;8\sqrt2\,|\varsigma|\,\lB\int_{\R^2}\dd|m_w|(\bk)\;|\bk|\;.
\]
This value has a transparent physical meaning. In a slowly varying background $w_\epsilon(\bx):=w(\epsilon\bx)$ the guiding centre performs
the $\mathbf E\times\mathbf B$ drift in the field $\varsigma\nabla w_\epsilon$, with maximal speed
\[
v_{\rm drift}\;:=\;|\varsigma|\,\norm{\nabla w_\epsilon}_\infty\,\lB\;,
\]
in units $\hbar=e=1$ and with lengths measured in units of $\lB$, as in $d_\star$. Observe that the 
$v_0$ above is computed for $w_\epsilon$, whose Fourier--Stieltjes measure is the image of $m_w$
under $\bk\mapsto\epsilon\bk$. Since
$\norm{\nabla w_\epsilon}_\infty\leqslant\int|\bk|\,\dd|m_{w_\epsilon}|=\epsilon\int|\bk|\,\dd|m_w|$,
one gets
\[
v_{\rm drift}\;\leqslant\;\frac{v_0}{8\sqrt2}\;.
\]
Thus $v_0$ bounds the drift speed, and both scale like $\epsilon|\varsigma|\lB$. The
factor $8\sqrt2$ comes from the Combes--Thomas argument and is not expected to be sharp.
The price of taking $\lambda$ small is a slow decay, at rate $\sfrac{\lambda}{(2\sqrt2)}$,
outside the region $d_\star\leqslant v_\lambda|t|$.
\hfill$\blacktriangleleft$
\end{remark}

For potentials outside $\bb F_a$, like the Gevrey potentials, the Combes--Thomas argument is applied to a Fourier
truncation of $w$, and the truncation error is controlled by Duhamel's formula. The
result is a decay that is still uniform in the Landau levels but only stretched
exponential, and the region where it fails grows faster than linearly in time.

\begin{theorem}[Superballistic propagation bound]\label{thm:gevrey-cone}
Let $w\in\bb F_{a,\beta}$ with $0<\beta<1$, and set
\[
\theta\;:=\;\frac{\beta}{1+\beta}\;,\qquad
\bar\nu_w\;:=\;(\expo{}-1)\,\norm{w}_{\rm F}\;,\qquad
c_\beta\;:=\;\min\left\{\frac{a}{\lB^{\beta}},\,\frac{1}{8\sqrt2\,\expo{\sqrt2}}\right\}\;.
\]
Then, for all $\gamma,\gamma'\in\Gamma$ and $t\in\R$,
\begin{enumerate}[label=\emph{(\roman*)}]
\item the matrix elements of the one--body propagator satisfy
\[
\bigl|\ip{\chi_{\gamma'}}{\expo{\ii th_\varsigma}\chi_\gamma}\bigr|\;\leqslant\;
\Bigl(C_w|\varsigma||t|+(1+\expo{})\,\expo{|\varsigma|\bar\nu_w|t|}\Bigr)\,
\expo{-c_\beta\,d_\star(\gamma,\gamma')^{\theta}}\;;
\]
\item the coefficients $u_t(\gamma',\gamma)$ of the expansion of the propagator  \eqref{eq:tau-on-fields} satisfy
\[
\bigl|u_t(\gamma',\gamma)\bigr|\;\leqslant\;C_\ast\,M'_\beta\,
\Bigl(C_w|\varsigma||t|+(1+\expo{})\,\expo{|\varsigma|\bar\nu_w|t|}\Bigr)\,
\expo{-c_\beta\,d_\star(\gamma,\gamma')^{\theta}}\;,
\]
 where
\[
M'_\beta\;:=\;\sum_{\bl\in\s L}\expo{-\nu_\ast\frac{|\bl|_1}{\lB}+
c_\beta\left(\frac{|\bl|_1}{\lB}\right)^{\theta}}\;<\;\infty\;.
\]
\end{enumerate}
\end{theorem}

\smallskip

The bound is useful only where $c_\beta\,d_\star^{\theta}$ exceeds
$|\varsigma|\bar\nu_w|t|$, i.e.\ outside the region
$d_\star(\gamma,\gamma')\lesssim(\sfrac{|\varsigma|\bar\nu_w|t|}{c_\beta})^{\sfrac{1}{\theta}}$, whose radius
grows superballistically like $|t|^{\sfrac{(1+\beta)}{\beta}}$,  with an exponent that diverges as $\beta\downarrow0$.
For fixed $t$ the decay in $d_\star$ is stretched exponential with exponent $\theta<\sfrac12$,
uniformly in the Landau levels.

\subsection{Lieb--Robinson bounds}
\label{sub:LR-manybody}

The finite propagation speed of the one--body dynamics translates directly into
Lieb--Robinson bounds for the many--body dynamics $\tau^\varsigma$. Since $\tau^\varsigma$ is
quasi--free, no combinatorial expansion of the dynamics is needed. For the generators the
bound is immediate. Indeed, $\tau^\varsigma_t(a_\gamma)=a(\expo{\ii th_\varsigma}\chi_\gamma)$,
and the {\rm CAR} give, for all $\gamma,\gamma'\in\Gamma$ and $t\in\R$,
\[
\{\tau^\varsigma_t(a_\gamma),a_{\gamma'}\}\;=\;0\;,\qquad
\{\tau^\varsigma_t(a_\gamma),a^*_{\gamma'}\}\;=\;
\ip{\expo{\ii th_\varsigma}\chi_\gamma}{\chi_{\gamma'}}\,\unit\;,
\]
so that, by Theorem~\ref{thm:light-cone}\,(i), the anticommutator is a scalar of modulus
at most
\begin{equation}\label{eq:F-lambda}
F_\lambda\bigl(d_\star(\gamma,\gamma'),t\bigr)\;,\qquad
F_\lambda(x,t)\;:=\;e_\lambda\,
\expo{-\frac{\lambda}{2\sqrt2}\left[x-v_\lambda|t|\right]_+}\;,
\end{equation}
where the velocity $v_\lambda$ is given in \eqref{eq:velocity} and $e_\lambda$ 
is defined in \eqref{eq:const_e}.
For general local observables, the passage from the one--body propagator to the algebra
is provided by the subspace--coupling estimate of \cite{DeNittis-AQL}
(Proposition~\ref{prop:subspace-coupling}), applied to the subspace
$\expo{\ii th_\varsigma}\HH_{\Lambda_1}$ moving with the dynamics.

\begin{theorem}[Lieb--Robinson bounds for the perturbed magnetic dynamics]
\label{thm:pert-LR}
Let $w\in\bb F_a$, $\varsigma\in\R$ and $\lambda\in\s I_a\setminus\{0\}$ as in Theorem \ref{thm:light-cone}, and let
$F_\lambda$ be as in \eqref{eq:F-lambda}. For all $\Lambda_1,\Lambda_2\in\s P_f(\Gamma)$,
all homogeneous $A\in\rr A_{\Lambda_1}$, $B\in\rr A_{\Lambda_2}$, and all $t\in\R$,
\begin{equation}\label{eq:pert-LR-local}
\bigl\|[\tau^\varsigma_t(A),B]_{\rm gr}\bigr\|\;\leqslant\;
\frac{2\pi\,|\Lambda_1|\,|\Lambda_2|}{\sqrt{m(\Lambda_1)\,m(\Lambda_2)}}\;
\norm A\,\norm B\;F_\lambda\bigl(d_\star(\Lambda_1,\Lambda_2),t\bigr)\;.
\end{equation}
If instead $w\in\bb F_{a,\beta}$ with $0<\beta<1$, the same bound holds with
$F_\lambda$ replaced by the right--hand side of
Theorem~\ref{thm:gevrey-cone}\,(i), with $d_\star(\gamma,\gamma')$ replaced by
$d_\star(\Lambda_1,\Lambda_2)$.
\end{theorem}

\smallskip

The proof is that of \cite[Prop.~3.8, Lem.~3.9]{DeNittis-AQL}, with two changes. First,
\eqref{eq:almost-comm-gr-delta} is applied to the moving subspace
$V_1:=\expo{\ii th_\varsigma}\HH_{\Lambda_1}$, since
$\tau^\varsigma_t(\rr A_{\Lambda_1})=\rr A(V_1)$ and $\dim V_1\leqslant|\Lambda_1|$, together with
$\min\{x,y\}\leqslant\sqrt{xy}$.
Second, in the estimate of $\norm{\pi_{\Lambda_2}\pi_{V_1}}$ the overlaps
$\ip{\chi_\delta}{\chi_\gamma}$ are replaced by the matrix elements
$\ip{\chi_\delta}{\expo{\ii th_\varsigma}\chi_\gamma}$, which are bounded by
Theorem~\ref{thm:light-cone}\,(i), or by Theorem~\ref{thm:gevrey-cone}\,(i) in the case
$w\in\bb F_{a,\beta}$. For the free dynamics no such argument is needed, since
$\tau_{B,\mu}$ preserves each $\rr A_\Lambda$ \cite[Thm.~4.4]{DeNittis-free}.

\smallskip

{As Theorems~\ref{thm:light-cone} and~\ref{thm:gevrey-cone}, on which it rests,
Theorem~\ref{thm:pert-LR} is stated for the Fourier classes, and not for the admissibility
classes $\bb W^\star_{\nu,p}$. Whether Lieb--Robinson bounds hold for every admissible
potential is an open question. A direct expansion of the dynamics in the frame, which would
use only the decay \eqref{eq:hopping-new} of the hopping coefficients, pays at each order
the $\asymp\sqrt r$ Landau levels within unit $d_\star$--distance of the $r$--th one, and
does not give a level--uniform bound.}

\smallskip

Some comments on the result above are in order. Information propagates in
$(\Gamma,d_\star)$, and hence in phase space, at the speed $v_\lambda$ (for its relation with
the semiclassical drift see Remark~\ref{rem:drift}). The prefactor in \eqref{eq:pert-LR-local}, on the other
hand, does not depend on the background at all. It is already present in the static
bound at $t=0$, and its only non--explicit ingredient is $m(\Lambda_j)^{-\sfrac{1}{2}}$, whose
behaviour as the volume grows is the subject of \cite[Open Problem~3.12]{DeNittis-AQL}.
Finally, the bound concerns the infinite--volume dynamics $\tau^\varsigma$ and is proved
directly on $\HH$. We do not claim bounds uniform in $\Lambda$ for the local dynamics
$\tau^{\varsigma,\Lambda}$. In fact, these are generated by the oblique compressions
$\imath_\Lambda h_\varsigma \imath_\Lambda^{*}$ (Lemma~\ref{lem:dGamma-local}), and since $\imath_\Lambda$ is
not an orthogonal projection, the argument above does not apply to them with constants
independent of $\Lambda$.

\subsection{Propagation in the simplest periodic background}
\label{sub:LR-example}

All constants in Theorem~\ref{thm:pert-LR} are explicit, and it is instructive to
evaluate them for the simplest periodic background potential $w_{\bk_0}(\bx-\bx_0)$ where $w_{\bk_0}$ is defined by  \eqref{pot_cos}. Set
\[
q_0(\bk_0)\;\equiv\;q_0\;:=\;\lB\,|\bk_0|\;,
\]
the momentum of the harmonic in units of the inverse magnetic length. The translation
by $\bx_0$ only multiplies the Fourier--Stieltjes measure by the phase $\expo{-\ii\bk\cdot\bx_0}$,
so that the translated potential and $w_{\bk_0}$ have the same $|m_{w_{\bk_0}}|$. The measure
$|m_{w_{\bk_0}}|$ has total mass $1$ and is concentrated on $|\bk|=|\bk_0|$. Hence
$w_{\bk_0}\in\bb F_a$ for every $a>0$, and every $\lambda>0$ is allowed in
Theorem~\ref{thm:light-cone}. By \eqref{eq:nu-w} and \eqref{def:kappa}, and since
$\sqrt2\,\kappa(\lambda)=4\lambda\expo{\sqrt2\lambda}$, one has $\nu_{w_{\bk_0}}(\lambda)=\expo{4\lambda\expo{\sqrt2\lambda}q_0}-1$. Consequently the associated Lieb--Robinson velocity is 
\begin{equation}\label{eq_vel_LR}
v_\lambda(\bk_0)\;\equiv\;v_\lambda\;=\;\frac{2\sqrt2\,|\varsigma|}{\lambda}\Bigl(\expo{4\lambda\expo{\sqrt2\lambda}q_0}-1\Bigr)\;,
\end{equation}
and its limit value as $\lambda\downarrow0$ is $
v_0=8\sqrt2\,|\varsigma|\,q_0$. Observe that for low rate,
when $4\lambda\expo{\sqrt2\lambda}q_0\leqslant1$, one has the bounds
\[
v_0\;\leqslant\;v_\lambda\;\leqslant\;(\expo{}-1)\,\expo{\sqrt2\lambda}\,v_0\;.
\]
The lower bound on $v_\lambda$ follows from the convexity of $\nu_w$  (Remark~\ref{rem:drift}) and the upper bound from $\expo x-1\leqslant(\expo{}-1)x$
for $0\leqslant x\leqslant1$. 
The Lieb--Robinson velocity depends neither on the translation $\bx_0$ nor on the direction of $\bk_0$, since $v_\lambda$ depends on the background only through $|m_{w_{\bk_0}}|$, which depends only on $|\bk_0|$.

\smallskip

A direct application of Theorem~\ref{thm:pert-LR} provides
\[
\bigl\|[\tau^\varsigma_t(A),B]_{\rm gr}\bigr\|\;\leqslant\;
\frac{2\pi\,|\Lambda_1|\,|\Lambda_2|}{\sqrt{m(\Lambda_1)\,m(\Lambda_2)}}\;
\norm A\,\norm B\;e_\lambda\,
\expo{-\frac{\lambda}{2\sqrt2}\left[d_\star(\Lambda_1,\Lambda_2)-v_\lambda|t|\right]_+}
\]
for all $\Lambda_1,\Lambda_2\in\s P_f(\Gamma)$, all homogeneous $A\in\rr A_{\Lambda_1}$,
$B\in\rr A_{\Lambda_2}$, all $t,\varsigma\in\R$ and all $\lambda>0$, with $v_\lambda$ given by
\eqref{eq_vel_LR} (which includes the dependence on $\varsigma$), and $e_\lambda$ 
defined in \eqref{eq:const_e}.

\smallskip

In the special case of single sites, $\Lambda_i=\{\gamma_i\}$, 
observing that the basic anti--commutator is 
$\{\tau^\varsigma_t(a_\gamma),a^*_{\gamma'}\}=\ip{\expo{\ii th_\varsigma}\chi_\gamma}{\chi_{\gamma'}}\unit$,
one gets from Theorem~\ref{thm:light-cone}\,(i) that
\[
\bigl\|\{\tau^\varsigma_t(a_\gamma),a^*_{\gamma'}\}\bigr\|\;\leqslant\;e_\lambda\,
\expo{-\frac{\lambda}{2\sqrt2}\left[d_\star(\gamma,\gamma')-v_\lambda|t|\right]_+}\;.
\]

\begin{remark}[Optimizing over $\lambda$]
Since $w_{\bk_0}\in\bb F_a$ for every $a>0$, the parameter $\lambda>0$ is free. As the
left--hand side does not depend on $\lambda$, the Lieb--Robinson bound above can be
optimized pointwise in $(d_\star,t)$.
In fact the \virg{minimizing} $\lambda$ depends on $(d_\star,t)$ in the sense that a larger $\lambda$ improves the decay rate
$\sfrac{\lambda}{(2\sqrt2)}$, but increases the velocity $v_\lambda$, which grows 
double exponentially in $\lambda$.
 Near the \virg{light cone} the relevant choice is a small $\lambda$, for which
$v_\lambda$ is close to the drift scale $v_0$. In the range $4\lambda\expo{\sqrt2\lambda}q_0\leqslant1$
the bounds above give $v_\lambda\leqslant(\expo{}-1)\expo{\sqrt2\lambda}v_0$, so that $v_\lambda$
remains comparable to $v_0$ as long as $\lambda$ is of order one. For instance, if
$q_0\leqslant(4\expo{\sqrt2})^{-1}$ then $v_\lambda\leqslant(\expo{}-1)\expo{\sqrt2}\,v_0<8\,v_0$
for every $0<\lambda\leqslant1$. For a long--wavelength background, $q_0\ll1$, the range
extends up to $\lambda$ of order $\log(\sfrac{1}{q_0})$, but there the factor
$\expo{\sqrt2\lambda}$ is large and the same condition only gives
$v_\lambda\leqslant2\sqrt2(\expo{}-1)\sfrac{|\varsigma|}{\lambda}$. Far
outside the light cone, instead, a large $\lambda$ is preferable. Since every $\lambda$ is
allowed, at fixed $t$ the commutator decays in $d_\star(\Lambda_1,\Lambda_2)$ faster than
any exponential. In fact at a fixed time and for every $\lambda>0$ the exponent is eventually
$-\sfrac{\lambda}{(4\sqrt2)}\,d_\star(\Lambda_1,\Lambda_2)$, once
$d_\star(\Lambda_1,\Lambda_2)\geqslant2v_\lambda|t|$.
\hfill$\blacktriangleleft$
\end{remark}

\subsection{Almost--locality of the perturbed dynamics}
\label{sub:almost-local}

For the free dynamics the local structure is preserved exactly: $\tau_{B,\mu}$ maps each
$\rr A_\Lambda$ into itself, and is therefore an automorphism of the algebra $\rr A_\infty$ of
almost--local observables \cite[Thm.~4.4]{DeNittis-free}. For $\varsigma\neq0$ this is no
longer true, and the natural question is whether $\tau^\varsigma_t$ still maps local
observables into almost--local ones, with quantitative control of the seminorms. We show
that this is the case. By Proposition~\ref{prop:algebras-invariant}, $\rr A_\infty$ may be
described by the seminorms $\norm{\,\cdot\,}^\star_{k,\gamma_0}$ built on the balls
$\Lambda^\star_n(\gamma_0):=\{\gamma\in\Gamma\,|\,d_\star(\gamma,\gamma_0)\leqslant n\}$ of
the cyclotron metric, which are adapted to the propagation bounds of
Section~\ref{sub:propagator}. We will use them throughout this subsection. The tool that
converts one--body propagation into control of the conditional expectations is the
following \emph{rotation trick}, a variant of the argument of \cite[Prop.~3.8]{DeNittis-AQL}.

\begin{lemma}[Rotation trick]\label{lem:rotation}
Let $V\subset\HH$ be a subspace of finite dimension $N$, $\pi_V$ its orthogonal projection,
$\Lambda'\in\s P_f(\Gamma)$, and $\epsilon:=\|(\unit-\pi_{\Lambda'})\pi_V\|$. Then for every
$A\in\rr A(V)$
\[
\bigl\|A-\n E_{\Lambda'}(A)\bigr\|\;\leqslant\;2\pi\,N\,\epsilon\,\norm A\;.
\]
\end{lemma}

\smallskip

\begin{remark}
The result above can be used to replace the expansion of $A$ in ordered monomials used in
\cite[Lem.~4.15]{DeNittis-AQL}, whose cost is a factor $5^{|\Lambda|}$, by a cost
\emph{linear} in $\dim V$. Since the magnetic translations $\alpha_\bz$ of
\cite{DeNittis-AQL} are Bogoliubov automorphisms, with $\alpha_\bz(\rr A_\Lambda)=
\rr A(t_\bz\HH_\Lambda)$, Lemma~\ref{lem:rotation} applies to them verbatim. It removes the factor
$5^{|\Lambda|}$ from the constant of \cite[Lem.~4.15]{DeNittis-AQL}, which becomes
polynomial in $|\Lambda|$ up to the factor $m(\Lambda)^{-\sfrac{1}{2}}$ already present there.
\hfill$\blacktriangleleft$
\end{remark}
\smallskip

To state the main result of this subsection, fix $\Lambda\in\s P_f(\Gamma)$ and $\gamma_0\in\Gamma$, and set
\[
q_\Lambda\;:=\;\max_{\gamma\in\Lambda} d_\star(\gamma,\gamma_0)\;,\qquad
r_\Lambda\;:=\;\max\{r\,|\,(\bl,r)\in\Lambda\}\;,\qquad
\mu_\Lambda\;:=\;\frac{|\Lambda|^{\frac32}}{m(\Lambda)^{\frac12}}\;.
\]
 The leakage of the propagated frame vectors out of the ball
$\Lambda^\star_n(\gamma_0)$ is measured by
\[
\s T_n(\Lambda,t)\;:=\;\max_{\gamma\in\Lambda}
 \bigl\|\bigl(\unit-\pi_{\Lambda^\star_n(\gamma_0)}\bigr)\expo{\ii th_\varsigma}\chi_\gamma\bigr\|\;,
\qquad n\in\N_0\;,\ t\in\R\;.
\]

\begin{theorem}[Almost--locality of the perturbed dynamics]
\label{thm:almost-local}
Let $w\in\bb F_a$, or $w\in\bb F_{a,\beta}$ for $0<\beta<1$, and $\varsigma\in\R$. For all
$A\in\rr A_\Lambda$, $n\in\N_0$ and $t\in\R$, one has
\begin{equation}\label{eq:local-bound}
\bigl\|\tau^\varsigma_t(A)-\n E_{\Lambda^\star_n(\gamma_0)}\bigl(\tau^\varsigma_t(A)\bigr)\bigr\|
\;\leqslant\;2\pi\,\mu_\Lambda\,\s T_n(\Lambda,t)\,\norm A\;.
\end{equation}
Moreover, the following holds:
\begin{enumerate}[label=\emph{(\roman*)}]
\item if $w\in\bb F_a$, then for $\lambda$ and $\eta$ as in Theorem~\ref{thm:light-cone},
\[
\s T_n(\Lambda,t)\;\leqslant\;C\,(1+r_\Lambda)\,(1+n)^2\,
\expo{-\eta\left[n-q_\Lambda-v_\lambda|t|\right]_+}\;,
\]
with $C$ independent of $\Lambda$, $n$ and $t$, and consequently  
\[
\norm{\tau^\varsigma_t(A)}^\star_{k,\gamma_0}\;\leqslant\;C_k\,\mu_\Lambda\,(1+r_\Lambda)\,
(1+q_\Lambda+v_\lambda|t|)^{k+2}\,\norm A\; 
\]
for every $k\in\N_0$;
\item if $w\in\bb F_{a,\beta}$ with $0<\beta<1$, then $\s T_n(\Lambda,t)$ decays faster than
any power of $n$, locally uniformly in $t$.
\end{enumerate}
In particular, in both cases $\tau^\varsigma_t(\rr A_{\rm loc})\subset\rr A_\infty$ for every $t\in\R$.
\end{theorem}

\smallskip

The bound \eqref{eq:local-bound} separates the two sources of non--locality: the frame
constant $\mu_\Lambda$, which depends only on the geometry of $\Lambda$ and is already present
at $t=0$, and the one--body leakage $\s T_n(\Lambda,t)$, which carries all the dependence on
the dynamics. The seminorms grow polynomially in $|t|$, with the propagation speed
$v_\lambda$ of Theorem~\ref{thm:light-cone}.

\begin{corollary}[Almost--locality of the Liouvillian]\label{cor:L-almost-local}
If $w\in\bb W^\star_{\nu,p}$ for some $\nu>0$ and $0<p\leqslant1$, then
$\n L_\varsigma(\rr A_{\rm loc})\subset\rr A_\infty$.
\end{corollary}

\smallskip

{Corollary~\ref{cor:L-almost-local} is the only locality statement of this section which
holds on the whole admissibility class. The Liouvillian involves a single application of
$h_\varsigma$, hence only the decay of the frame matrix of $w$, whereas
Theorem~\ref{thm:almost-local} controls the dynamics at all times and requires the Fourier
classes, through Theorems~\ref{thm:light-cone} and~\ref{thm:gevrey-cone}.}

\smallskip

Theorem~\ref{thm:almost-local} is a \emph{membership} statement: it shows that
$\tau^\varsigma_t$ maps local into almost--local observables, with explicit bounds, and is
the perturbed analogue of \cite[Lem.~4.14, Lem.~4.15]{DeNittis-AQL}. It does not show that
$\tau^\varsigma_t$ is a continuous automorphism of the Fr\'echet algebra $\rr A_\infty$,
i.e.\ that $\norm{\tau^\varsigma_t(A)}^\star_k\leqslant C_k\norm{A}^\star_{k+q}$ for all
$A\in\rr A_\infty$. The bound \eqref{eq:local-bound} has the operator norm of $A$ on the
right--hand side and a constant depending on the support $\Lambda$ through $\mu_\Lambda$ and
$r_\Lambda$. To pass to general $A\in\rr A_\infty$, one decomposes $A$ along an increasing
sequence of balls, and one then needs to control the growth of these constants on the
balls. This is exactly the gap left open for the translations $\alpha_\bz$ in
\cite[Open Problem~4.17]{DeNittis-AQL}. A natural sufficient condition for closing this gap is a polynomial lower bound on
$m(\Lambda)$ over the balls of $d_\star$, a question closely related to
\cite[Open Problem~3.12]{DeNittis-AQL}. Since no such bound is available at present, the
Fr\'echet continuity of $\tau^\varsigma_t$ on $\rr A_\infty$ is left for future
investigation.

\appendix

\section{Proofs and technical results}\label{app:proofs}

\noindent Only the results that are new with respect to \cite{DeNittis-AQL} and
\cite{DeNittis-free} are proved here. In the proofs we systematically write $\ell\equiv\lB$ for brevity.
\subsection{From Section \ref{sec:recap}}\label{ap:proof_recap}

\begin{proof}[Proof of Lemma~\ref{lem:tensor}]
We use the conventions of \cite[\S\,2.1--2.2]{DeNittis-AQL}. The
kinetic and dual momenta are $(\mathrm K_1,\mathrm K_2)$ and $(\mathrm G_1,\mathrm G_2)$, respectively. They
satisfy $[\mathrm K_1,\mathrm K_2]=-\ii\unit=[\mathrm G_1,\mathrm G_2]$ and
$[\mathrm K_i,\mathrm G_j]=0$. The associated  ladder operators are
$\mathfrak a^{\pm}=\sfrac{1}{\sqrt2}(\mathrm K_1\pm\ii\mathrm K_2)$ and
$\mathfrak b^{\pm}=-\sfrac{1}{\sqrt2}(\mathrm G_1\pm\ii\mathrm G_2)$
\cite[\S\,2.1]{DeNittis-AQL}. All the identities below are first checked on the finite linear
combinations of the $\psi_{r,m}$, which are analytic vectors for all the operators involved
\cite[\S\,2.2]{DeNittis-AQL}, and then extended by closure.
From the definition of the 
kinetic and dual momenta one gets
 $\mathrm K_2-\mathrm G_1=x_1/\ell$ and $\mathrm G_2-\mathrm K_1=x_2/\ell$.
With the guiding centre $\bR:=(-\ell\mathrm G_1,\ell\mathrm G_2)$ of
\cite[\S\,2.2]{DeNittis-AQL} and the \emph{cyclotron coordinate}
$\bxi:=(\ell\mathrm K_2,-\ell\mathrm K_1)$ this reads
\[
\bx\;=\;\bR+\bxi\;,\qquad[R_1,R_2]\;=\;\ii\ell^2\;,\qquad[\xi_1,\xi_2]\;=\;-\ii\ell^2\;,\qquad
[R_i,\xi_j]\;=\;0\;,
\]
where $\bx=(x_1,x_2)$ denotes the position operator.
Inverting the definitions of $\mathfrak a^\pm$ and $\mathfrak b^\pm$, one gets
\begin{equation}\label{eq:R-xi-ladder}
\begin{aligned}
R_1&\;=\;\frac{\ell}{\sqrt2}\bigl(\bp+\bmm\bigr)\;,&\qquad
R_2&\;=\;\frac{\ii\ell}{\sqrt2}\bigl(\bp-\bmm\bigr)\;,\\
\xi_1&\;=\;-\frac{\ii\ell}{\sqrt2}\bigl(\ap-\am\bigr)\;,&\qquad
\xi_2&\;=\;-\frac{\ell}{\sqrt2}\bigl(\ap+\am\bigr)\;,
\end{aligned}
\end{equation}
or equivalently 
\[
\bmm\;=\;\frac{R_1+\ii R_2}{\sqrt2\,\ell}\;,\qquad \ap\;=\;\ii\,\frac{\xi_1+\ii\xi_2}{\sqrt2\,\ell}\;,
\]
which shows that $\bR$ is a function of $\mathfrak b^\pm$ alone and $\bxi$ of $\mathfrak a^\pm$ alone.
Let $U:\HH\to\HHa\otimes\HHb$ be the unitary
$U\psi_{r,m}:=|r\rangle\otimes|m\rangle$. Since $\psi_{r,m}=(r!\,m!)^{-1/2}(\ap)^r(\bp)^m\psi_{0,0}$,
with $\am\psi_{0,0}=\bmm\psi_{0,0}=0$ and $[\mathfrak a^\pm,\mathfrak b^\pm]=0$, one has
$\ap\psi_{r,m}=\sqrt{r+1}\,\psi_{r+1,m}$, $\am\psi_{r,m}=\sqrt r\,\psi_{r-1,m}$, and the same for
$\mathfrak b^\pm$ in the index $m$. Hence $U\mathfrak a^\pm U^*=\mathfrak a^\pm\otimes\unit$ and
$U\mathfrak b^\pm U^*=\unit\otimes\mathfrak b^\pm$, with the standard ladder operators on
$\ell^2(\N_0)$ on the right. By \eqref{eq:R-xi-ladder}, every function of $\bxi$ acts on the
first factor and every function of $\bR$ on the second.
For item (i) observe that for $\bz\in\R^2$ the magnetic translation is the unitary
\[
t_{\bz}\;:=\;\expo{-\frac{\ii}{\ell^2}\,(\bz\times\bR)}\;.
\] 
 By \eqref{eq:R-xi-ladder},
\[
\begin{aligned}
-\frac{\ii}{\ell^2}\bigl(\bz\times\bR\bigr)\;&=\;-\frac{\ii}{\ell^2}\bigl(z_1R_2-z_2R_1\bigr)\\
&=\;
\frac{z_1+\ii z_2}{\sqrt2\,\ell}\,\bp-\frac{z_1-\ii z_2}{\sqrt2\,\ell}\,\bmm\;=\;\xi_\bz\bp-
\overline{\xi_\bz}\bmm\;,
\end{aligned}
\]
hence
$t_\bz=\unit\otimes\Db(\xi_\bz)$. For item (ii) one has
$U\psi_{r,0}=|r\rangle\otimes|0\rangle$, and in turn $U\chi_{(\bl,r)}=Ut_\bl\psi_{r,0}=|r\rangle\otimes
\Db(\xi_\bl)|0\rangle$. As a consistency check, the inner product $\ip{g_\bl}{g_{\bl'}}=
\langle0|\Db(\xi_\bl)^*\Db(\xi_{\bl'})|0\rangle$ has modulus $\expo{-\sfrac{|\xi_\bl-\xi_{\bl'}|^2}{2}}=
\expo{-\sfrac{|\bl-\bl'|^2}{(4\ell^2)}}$, in agreement with \eqref{eq:overlap}.
Item (iii) follows by observing that the series defining $S$ converges strongly, and by (ii)
\[
S\;=\;\sum_{r\in\N_0}\sum_{\bl\in\s L}\ketbra{\chi_{(\bl,r)}}{\chi_{(\bl,r)}}\;=\;
\sum_{r\in\N_0}\ketbra{r}{r}\otimes\sum_{\bl\in\s L}\ketbra{g_\bl}{g_\bl}\;=\;\unit\otimes S_{\rm gc}\;.
\]
Likewise $\ip{\chi_{(\bl,r)}}{\chi_{(\bl',r')}}=\ip{r}{r'}\ip{g_\bl}{g_{\bl'}}=\delta_{r,r'}
\ip{g_\bl}{g_{\bl'}}$, that is $G=\unit\otimes G_{\rm gc}$. The continuous functional calculus
commutes with the tensor splitting $X\mapsto\unit\otimes X$, so $S^{-1}=\unit\otimes S_{\rm gc}^{-1}$, $G^+=\unit\otimes
G_{\rm gc}^+$ and $P_G=\unit\otimes P_{G_{\rm gc}}$. Finally, the frame bounds of $\{g_\bl\}_{\bl\in\s L}$ in $\HHb$
are those of $\{\chi_\gamma\}_{\gamma\in\Gamma}$ in $\HH$.
For item (iv), since $\bR$ and $\bxi$ commute,
$\expo{\ii\bk\cdot\bx}=\expo{\ii\bk\cdot\bR}\,\expo{\ii\bk\cdot\bxi}$, the two factors acting on
different tensor factors. For the first, $\bz\times\bR=z_1R_2-z_2R_1$ shows that
$-\sfrac{\ii}{\ell^2}(\bz\times\bR)=\ii\bk\cdot\bR$ exactly when $\bz=\ell^2\bk^\perp$, so that
$\expo{\ii\bk\cdot\bR}=t_{\ell^2\bk^\perp}=\unit\otimes\Db(\zeta'_\bk)$ by (i). For the second,
\eqref{eq:R-xi-ladder} gives
\[
\begin{aligned}
\ii\bk\cdot\bxi\;&=\;\ii\bigl(k_1\xi_1+k_2\xi_2\bigr)\\
&=\;\frac{\ell}{\sqrt2}\Bigl((k_1-\ii k_2)\,\ap-
(k_1+\ii k_2)\,\am\Bigr)\;=\;\zeta_\bk\ap-\overline{\zeta_\bk}\am\;,
\end{aligned}
\]
so that $\expo{\ii\bk\cdot\bxi}=\Da(\zeta_\bk)\otimes\unit$. The moduli
$|\zeta'_\bk|=|\zeta_\bk|=\sfrac{\ell|\bk|}{\sqrt2}$ follow from \eqref{eq:xi-zeta}.
\end{proof}

\smallskip

\begin{proof}[Proof of Lemma~\ref{lem:frame-calculus}]
For item (i), since $\Dd G=\Dd\Dd^*\Dd=S\Dd$, one has $\Dd=S^{-1}\Dd G$, hence
$\Dd G^+=S^{-1}\Dd GG^+=S^{-1}\Dd P_G=S^{-1}\Dd$, because $\Dd$ vanishes on
$\ker G=\ker\Dd$. Taking adjoints gives $\Dd^*S^{-1}=G^+\Dd^*$, and
$\Dd G^+\Dd^*=S^{-1}\Dd\Dd^*=\unit$. For item (ii) observe that from (i) it follows that
$N_x=G^+\Dd^*x\Dd$, $W_x=G^+\Dd^*x\Dd G^+$, and $GW_xG=P_G[x]^\circ P_G=[x]^\circ$ since
$\Dd P_G=\Dd$. For item (iii) observe that a direct computation shows 
\[
N_xN_y\;=\;\Dd^*S^{-1}x(\Dd\Dd^*)S^{-1}y\Dd\;=\;\Dd^*S^{-1}xSS^{-1}y\Dd\;=\;N_{xy}\;,
\] 
$N_{\unit}=\Dd^*S^{-1}\Dd=G^+G=P_G$  by (i) and
$P_GN_x=N_x=N_xP_G$ by (ii) and $\Dd P_G=\Dd$. (iv) One gets 
$[x]^\circ G^+[y]^\circ=\Dd^*x(\Dd G^+\Dd^*)y\Dd=[xy]^\circ$ from (i). Moreover,
$W_xGW_y=\Dd^*S^{-1}x\bigl(S^{-1}\Dd\Dd^*\Dd\Dd^*S^{-1}\bigr)yS^{-1}\Dd=W_{xy}$.
\end{proof}

\smallskip

\begin{proof}[Proof of Corollary~\ref{cor:ineq:1}]
The first
claim follows from $G\leqslant c_+\unit$ and
\[
\begin{aligned}
\norm{\Dd {\bf a}}^2\;=\;\ip{{\bf a}}{\Dd^*\Dd\,{\bf a}}\;=\;\ip{{\bf a}}{G{\bf a}}\;\leqslant\;\norm{G}\,\norm{{\bf a}}^2\;\leqslant\;c_+\norm{{\bf a}}^2\;.
\end{aligned}
\]
For the second claim fix $\psi\in\HH$ and let ${\bf a}:=\Dd^*S^{-1}\psi$, that is ${\bf a}:=\{a_\gamma\}_{\gamma\in\Gamma}$ with
${a}_\gamma:=\ip{\chi_\gamma}{S^{-1}\psi}=\ip{S^{-1}\chi_\gamma}{\psi}$.
Then ${\bf a}\in\ell^2(\Gamma)$ with $\norm{{\bf a}}\leqslant c_+^{\sfrac{1}{2}}c_-^{-1}\norm\psi$. The reconstruction
formula \eqref{eq:rec_can} is $\psi=\Dd {\bf a}=\Dd\Dd^*S^{-1}\psi$, and by definition
$\imath_\Lambda\psi=\sum_{\gamma\in\Lambda}a_\gamma\chi_\gamma=\Dd{\bf a}_\Lambda$, where
${\bf a}_\Lambda$ denotes the sequence equal to $a_\gamma$ for $\gamma\in\Lambda$ and to zero otherwise.
By linearity of $\Dd$,
\[
(\unit-\imath_\Lambda)\psi\;=\;\Dd {\bf a}-\Dd{\bf a}_\Lambda\;=\;\Dd{\bf a}_{\Gamma\setminus\Lambda}\;,
\]
and the first claim, applied to the sequence ${\bf a}_{\Gamma\setminus\Lambda}$, gives
\[
\bigl\|(\unit-\imath_\Lambda)\psi\bigr\|^2\;\leqslant\;c_+\,\bigl\|{\bf a}_{\Gamma\setminus\Lambda}
\bigr\|^2\;=\;c_+\sum_{\gamma\notin\Lambda}\bigl|\ip{S^{-1}\chi_\gamma}{\psi}\bigr|^2\;.
\]
The argument holds for every $\Lambda\subseteq\Gamma$, finite or not. 
\end{proof}

\subsection{From Section \ref{sec:d-phi}}\label{ap:proof_S0}

\begin{proof}[Proof of Lemma \ref{lem:d-phi-geometry}]
By {($\phi$1)} the map $\phi$ is
injective, so $\mathfrak{d}_{\phi}(r,r'):=|\phi(r)-\phi(r')|$ is the pullback of
the euclidean distance on $[0,\infty)$ along an injection. Symmetry and the
triangle inequality are inherited, and $\mathfrak{d}_{\phi}(r,r')=0$ forces
$\phi(r)=\phi(r')$, hence $r=r'$. 
Since $\ell^{-1}|\bl-\bl'|_{1}$ is a metric on $\s{L}$, and a sum of metrics on
the two factors of a product is a metric on the product, \eqref{eq:d-phi} is a
metric on $\Gamma=\s{L}\times\N_0$.
 The map
$\gamma\mapsto\gamma+(\bl_1,0)$ translates the first label and fixes the second,
and both summands of \eqref{eq:d-phi} are invariant under this.
For
 (i) observe that when  $r\geqslant r'$ the telescoping sum and {($\phi$2)} give
\[
\phi(r)-\phi(r')\;=\;\sum_{j=r'}^{r-1}\theta_{j}\;\leqslant\;\theta_{\max}\,(r-r')\;.
\]
Hence $\mathfrak{d}_{\phi}(r,r')\leqslant\theta_{\max}|r-r'|$ for all $r,r'$ by symmetry. Since the
spatial summands of $d_{\phi}$ and of $d$ coincide, one obtains the claimed dominance where the factor $1$ in $\max\{1,\theta_{\max}\}$ accounts for the spatial summand.
For item (ii)
 the first inclusion is a restatement of  {(i)}. For the second,
let $\gamma=(\bl,r)\in\Lambda^{\phi}_{k}(\gamma_0)$. Both summands of
$d_{\phi}$ being non--negative, one has separately
\[
\frac{1}{\ell}\bigl|\bl-\bl_0\bigr|_{1}\;\leqslant\;k\;,
\qquad
\bigl|\phi(r)-\phi(r_0)\bigr|\;\leqslant\;k\;.
\]
The second gives $\phi(r)\leqslant\phi(r_0)+k$.
Hence
$r\leqslant\phi^{-1}(\phi(r_0)+k)$ by the very definition
\eqref{eq:phi-inverse} of $\phi^{-1}$. Since also
$r_0\leqslant\phi^{-1}(\phi(r_0))\leqslant\phi^{-1}(\phi(r_0)+k)$ and both indices
are non--negative, $|r-r_0|\leqslant\phi^{-1}(\phi(r_0)+k)$. Adding the two separate bounds  gives $d(\gamma,\gamma_0)\leqslant\psi(k,r_0)$. For the bound on $\psi$,
the inversion of {($\phi$3)} provides
\[
\phi^{-1}(s)\;\leqslant\;\Bigl(1+\frac{s}{c_{\phi}}\Bigr)^{\frac1\alpha}-1\;.
\]
The telescopic argument of (i) along with $\phi(0)=0$
provides $\phi(r_0)\leqslant\theta_{\max}r_0$.
Inserting
$s=\phi(r_0)+k\leqslant \theta_{\max}r_0+k$ 
one gets
$$
\psi(k,r_0)\;\leqslant\;k+\Bigl(1+\frac{\theta_{\max}r_0+k}{c_\phi}\Bigr)^{\frac1\alpha}\;\leqslant\;c\,(1+k)^{\frac1\alpha}(1+r_0)^{\frac1\alpha}\;,
$$
where the last inequality follows from three elementary steps: (a) the factorization
$1+x+y\leqslant(1+x)(1+y)$ for $x,y\geqslant0$; (b) the normalization
$1+ax\leqslant\max\{1,a\}(1+x)$, applied to each of the two factors; and, (c) $k\leqslant(1+k)^{\sfrac1\alpha}$ for the
additive $k$ outside the parentheses  which
uses $\alpha\leqslant1$. The resulting constant is
\[
c\;\equiv\;c(\alpha,c_{\phi},\theta_{\max})\;:=\;
1+\left[\max\Bigl\{1,{\theta_{\max}c_\phi^{-1}}\Bigr\}
\max\Bigl\{1,{c_\phi^{-1}}\Bigr\}\right]^{\frac1\alpha}\;.
\]
For {(iii)} fix $\gamma=(\bl,r)$ and $\rho\geqslant0$. As in {(ii)}, a point
$\gamma'=(\bl',r')$ of the ball satisfies $|\bl'-\bl|_{1}\leqslant\ell\rho$ and
$r'\leqslant\phi^{-1}(\phi(r)+\rho)$. The first condition is met by at most
$c_{\s{L}}(1+\rho)^{2}$ lattice points, $\s{L}$ being a two--dimensional lattice,
and the second by at most $\phi^{-1}(\phi(r)+\rho)+1\leqslant
c\,(1+\rho)^{\sfrac1\alpha}(1+r)^{\sfrac1\alpha}$ values of $r'$, the indices
being non--negative, by the bound on $\phi^{-1}$ just proved.
 Multiplying the two counts gives
\eqref{eq:vol-phi} with $\kappa_\phi:=c_{\s{L}} c$ and $c_{\s L}$ depending only on $\ell/\ell_1,\ell/\ell_2$.
 For
\eqref{eq:unif-summ-phi}, decompose the sum over the shells
$n\leqslant d_{\phi}(\gamma,\gamma')<n+1$, $n\in\N_0$, and use
\eqref{eq:vol-phi} on each of them. This provides
\[
\begin{aligned}
m^{\phi}_{\epsilon}(\gamma)\;&\leqslant\;\sum_{n\in\N_0}\expo{-\epsilon n}\;
\left|\bigl\{\gamma'\,|\,d_{\phi}(\gamma,\gamma')\leqslant n+1\bigr\}\right|\\
&\leqslant\;\kappa_{\phi}\,(1+r)^{\frac1\alpha}
\sum_{n\in\N_0}\expo{-\epsilon n}\,(2+n)^{2+\frac1\alpha}\;,
\end{aligned}
\]
and the last series converges, with value $O\bigl(\epsilon^{-(3+\sfrac1\alpha)}\bigr)$
as $\epsilon\downarrow0$.
\end{proof}

\smallskip

\begin{proof}[Proof of Lemma~\ref{lem:bounded-geometry}]
Throughout, $d_{\phi}$ splits over the two labels. The lattice sum
$\sup_{\bl}(\sum_{\bl'\in\s{L}}\expo{-\epsilon|\bl-\bl'|_1/\ell})$ is finite, and the
lattice ball of radius $\rho$ contains at most $c_{\s L}(1+\rho)^{2}$ points; both bounds
are uniform in the base point, by translation invariance. Only the energy factor is at
issue, and we may work with the increasing sequence $s_{r}:=\phi(r)$.
We first observe that $\delta_{\phi}$, although defined through intervals centred at a
level, controls \emph{every} interval of unit length. If $I\subset\R$ has length $1$ and
contains some level $s_{r_{0}}$, then $I\subseteq[s_{r_{0}}-1,s_{r_{0}}+1]$, so that $I$
contains at most $\delta_{\phi}$ levels; if $I$ contains no level there is nothing to prove.
Let us start with {(c)$\Rightarrow$(a)}. The window $\{r'\,|\,|s_{r'}-s_{r}|\in[n,n+1)\}$ is the union
of the two unit intervals $[s_{r}+n,s_{r}+n+1)$ and $(s_{r}-n-1,s_{r}-n]$, and therefore
contains at most $2\delta_{\phi}$ levels for every $n\in\N_0$. Hence
$\sum_{r'\in\N_0}\expo{-\epsilon|s_{r'}-s_{r}|}\leqslant2\delta_{\phi}(1-\expo{-\epsilon})^{-1}$,
uniformly in $r$, and multiplying by the lattice sum gives (a).
The case
{(c)$\Rightarrow$(b)} is  the same count. The window $|s_{r'}-s_{r}|\leqslant\rho$
meets at most $2\rho+2$ unit windows, hence contains at most $2\delta_{\phi}(\rho+1)$
levels, uniformly in $r$. Multiplying by the lattice count bounds the $d_\phi$--ball of
radius $\rho$ by $2c_{\s L}\delta_\phi(1+\rho)^3$, and a set $\Lambda$ is contained in the
ball of radius $\diam_\phi\Lambda$ centred at any of its points, which gives (b).
For
{(a)$\Rightarrow$(c) and (b)$\Rightarrow$(c)} observe that every level $r'$ with
$|s_{r'}-s_r|\leqslant1$ contributes at least $\expo{-\epsilon}$ to
$m^\phi_\epsilon((\bl,r))$, so that (a) gives
$\delta_\phi\leqslant\expo{\epsilon}\sup_\gamma (m^\phi_\epsilon(\gamma))$. The set
$\Lambda=\{(\bl,r')\,|\,|s_{r'}-s_r|\leqslant1\}$ has $\diam_\phi\Lambda\leqslant2$, so
that (b) gives $\delta_\phi\leqslant27\,\kappa$.
For the last statements, assume $\delta_{\phi}<\infty$ and let $r>r'$ with
$L:=s_{r}-s_{r'}$. The interval $[s_{r'},s_{r}]$ is covered by $\lceil L\rceil+1$ unit
windows and contains the $r-r'+1$ levels $s_{r'},\dots,s_{r}$, so that
$r-r'+1\leqslant\delta_{\phi}(L+2)$, that is
\begin{equation}\label{eq:density-to-linear}
\bigl|\phi(r)-\phi(r')\bigr|\;\geqslant\;
\frac{|r-r'|+1}{\delta_{\phi}}\;-\;2\;.
\end{equation}
Taking $r'=0$ and absorbing the finitely many small $r$ into the constant gives
{($\phi$3)} with $\alpha=1$. If instead $\theta_{\min}>0$, telescoping gives
$|\phi(r)-\phi(r')|\geqslant\theta_{\min}|r-r'|$; since the spatial summands of $d_\phi$
and $d$ coincide, this gives the left inequality in \eqref{eq:metric-equivalence}, and
the right one is Lemma~\ref{lem:d-phi-geometry}\,(i). In particular
$\delta_{\phi}\leqslant2\theta_{\min}^{-1}+1$. Conversely, if $c\,d\leqslant d_\phi$ for some
$c>0$, applying it to the pair $(\bl,r),(\bl,r+1)$ gives $\theta_r\geqslant c$ for every
$r$, hence $\theta_{\min}\geqslant c>0$. That $\theta_{\min}>0$ is not necessary for
$\delta_\phi<\infty$ is seen on $\theta_{r}=1$ for $r$ even and $\theta_{r}=2^{-r}$ for $r$
odd, for which $\theta_{\min}=0$ while $\delta_{\phi}=3$ and $\phi(r)\geqslant\sfrac{(r-1)}{2}$,
since any two consecutive increments add up to at least $1$.
\end{proof}
\smallskip

\begin{proof}[Proof of Proposition~\ref{prop:diagonal-algebra}]
Let us start with (i). Write $\varpi(\gamma,\gamma'):=\expo{\nu d_\phi(\gamma,\gamma')^p}\geqslant1$. For
$0<p\leqslant1$ the triangle inequality and $(x+y)^p\leqslant x^p+y^p$ give
$\varpi(\gamma,\gamma')\leqslant \varpi(\gamma,\gamma'')\,\varpi(\gamma'',\gamma')$ for all
$\gamma,\gamma',\gamma''\in\Gamma$. Hence, interchanging the order of summation by Tonelli,
\[
\begin{aligned}
\sum_{\gamma'\in\Gamma}\bigl|[AB]_{\gamma,\gamma'}\bigr|\,\varpi(\gamma,\gamma')\;&\leqslant\;
\sum_{\gamma''\in\Gamma}\bigl|[A]_{\gamma,\gamma''}\bigr|\,\varpi(\gamma,\gamma'')
\sum_{\gamma'\in\Gamma}\bigl|[B]_{\gamma'',\gamma'}\bigr|\,\varpi(\gamma'',\gamma')\\
&\leqslant\;
\nnnorm{A}_{\nu,p}\,\nnnorm{B}_{\nu,p}
\end{aligned}
\]
for every $\gamma$. The same bound holds for the column sums, summing first over
$\gamma$. Thus $\nnnorm{AB}_{\nu,p}\leqslant\nnnorm{A}_{\nu,p}\nnnorm{B}_{\nu,p}$. If $A$ and $B$
are energy--diagonal, $[AB]_{\gamma,\gamma'}$ only involves intermediate indices $\gamma''$ in the
level of $\gamma$ and in that of $\gamma'$, so it vanishes for $r\neq r'$. Since
$[A^*]_{\gamma,\gamma'}=\overline{[A]_{\gamma',\gamma}}$ and $d_\phi$ is symmetric, the adjoint
exchanges row and column sums, so $\nnnorm{A^*}_{\nu,p}=\nnnorm{A}_{\nu,p}$ and $A^*$ is
energy--diagonal together with $A$. The identity belongs to $\bb D_{\nu,p}$ with $\nnnorm{\unit}_{\nu,p}=\varpi(\gamma,\gamma)=\expo{0}=1$. Thus
$\bb D_{\nu,p}$ is a unital Banach algebra, with the same unit as $\bb B(\ell^2(\Gamma))$. Since
$\varpi\geqslant1$, the unweighted row and column sums of $A$ are bounded by
$\nnnorm{A}_{\nu,p}$, and the Schur test gives $\norm{A}_{\bb B(\ell^2(\Gamma))}\leqslant
\nnnorm{A}_{\nu,p}$. In particular the matrix product above is the product of bounded
operators. For completeness, let $(A_n)$ be Cauchy for $\nnnorm{\,\cdot\,}_{\nu,p}$. It is
Cauchy in $\bb B(\ell^2(\Gamma))$, hence converges in norm, and entrywise, to some $A$, which
is energy--diagonal since every entry with $r\neq r'$ vanishes along the sequence. Given
$\epsilon>0$, choose $N$ with $\nnnorm{A_n-A_m}_{\nu,p}\leqslant\epsilon$ for $n,m\geqslant N$. For
fixed $n\geqslant N$ and $\gamma$, the entries of $A_n-A_m$ converge to those of $A_n-A$ as
$m\to\infty$, and Fatou's lemma for sums gives
\[
\sum_{\gamma'\in\Gamma }\bigl|[A_n-A]_{\gamma,\gamma'}\bigr|\,\varpi(\gamma,\gamma')\;\leqslant\;
\liminf_{m\to\infty}\sum_{\gamma'\in\Gamma}\bigl|[A_n-A_m]_{\gamma,\gamma'}\bigr|\,\varpi(\gamma,\gamma')\;\leqslant\;
\epsilon\;.
\]
The same holds for the column sums, and taking the supremum over $\gamma$ gives
$\nnnorm{A_n-A}_{\nu,p}\leqslant\epsilon$ for $n\geqslant N$. Hence
$\nnnorm{A}_{\nu,p}\leqslant\nnnorm{A_N}_{\nu,p}+\epsilon<\infty$, that is $A\in\bb D_{\nu,p}$, and
$A_n\to A$ in $\nnnorm{\,\cdot\,}_{\nu,p}$. Independence of $\phi$
is \eqref{eq:energy-diagonal-equal}.
{For (ii) we first prove a Combes--Thomas bound \cite{Combes-Thomas} for the resolvent
of $A\in\bb D_{\nu,1}$. Fix $\gamma_0\in\Gamma$ and $n\in\N$, and let $Y$ be the diagonal
operator on $\ell^2(\Gamma)$ with entries
$[Y]_{\gamma,\gamma'}:=\delta_{\gamma,\gamma'}\,\min\{d(\gamma,\gamma_0),n\}$. Then $0\leqslant
Y\leqslant n\unit$, so that $\expo{\pm sY}$ are bounded for every $s\geqslant0$, and
$\expo{\pm sY}e_{\gamma_0}=e_{\gamma_0}$. The operator $V:=\expo{sY}A\expo{-sY}-A$ has entries
$[A]_{\gamma,\gamma'}(\expo{s([Y]_{\gamma,\gamma}-[Y]_{\gamma',\gamma'})}-1)$, and
$|[Y]_{\gamma,\gamma}-[Y]_{\gamma',\gamma'}|\leqslant d(\gamma,\gamma')$ because
$x\mapsto\min\{x,n\}$ is $1$--Lipschitz. Since $|\expo{u}-1|\leqslant\expo{|u|}-1$, the row
and column sums of $|[V]_{\gamma,\gamma'}|$ are bounded by
\[
\sum_{\gamma'\in\Gamma}\bigl|[A]_{\gamma,\gamma'}\bigr|\bigl(\expo{sd(\gamma,\gamma')}-1\bigr)\;\leqslant\;
\theta(s,\nu)\,\nnnorm{A}_{\nu,1}\;,\qquad 0\leqslant s<\nu\;,
\]
with
\begin{equation}\label{eq:theta1}
\theta(s,\nu)\;:=\;\sup_{x\geqslant0}\left(
\frac{\expo{s x}-1}{\expo{\nu x}}\right)\;=\;
\frac{s}{\nu-s}\Bigl(1-\frac{s}{\nu}\Bigr)^{\frac{\nu}{s}}\;\sim\;\frac{s}{\expo{}\,\nu}\quad
(s\downarrow0)\;.
\end{equation}
Note that the diagonal of $A$ does not contribute to these sums. By the Schur test
$\norm V\leqslant\theta(s,\nu)\nnnorm{A}_{\nu,1}$, uniformly in $n$ and $\gamma_0$. Let now
$z\in\C$ with $z\unit-A$ invertible, and set $\rho(z):=\norm{(z\unit-A)^{-1}}^{-1}$. If
$s\in(0,\nu)$ is such that $\theta(s,\nu)\nnnorm{A}_{\nu,1}\leqslant\sfrac{\rho(z)}{2}$, then
$\expo{sY}(z\unit-A)\expo{-sY}=(z\unit-A)-V$ is invertible by a Neumann series, with inverse
of norm at most $\sfrac{2}{\rho(z)}$. Since 
\[(z\unit-A)^{-1}=\expo{-sY}\bigl((z\unit-A)-V\bigr)^{-1}\expo{sY}\;,
\]
one gets
\[
\begin{aligned}
\bigl|[(z\unit-A)^{-1}]_{\gamma,\gamma_0}\bigr|\;&=\;\expo{-s\min\{d(\gamma,\gamma_0),n\}}\,
\bigl|\ip{e_\gamma}{((z\unit-A)-V)^{-1}e_{\gamma_0}}\bigr|\\
&\leqslant\;\frac{2}{\rho(z)}\,
\expo{-s\min\{d(\gamma,\gamma_0),n\}}\;.
\end{aligned}
\]
The bound is uniform in $n$, and letting $n\to\infty$ we get
\begin{equation}\label{eq:CT-resolvent}
\bigl|[(z\unit-A)^{-1}]_{\gamma,\gamma_0}\bigr|\;\leqslant\;\frac{2}{\rho(z)}\,
\expo{-s\,d(\gamma,\gamma_0)}\;,\qquad\gamma,\gamma_0\in\Gamma\;,
\end{equation}
for every $s\in(0,\nu)$ with $\theta(s,\nu)\nnnorm{A}_{\nu,1}\leqslant\sfrac{\rho(z)}{2}$. Such an
$s$ exists since $\theta(s,\nu)\to0$ as $s\downarrow0$. If $A$ is invertible, the case
$z=0$ gives $|[A^{-1}]_{\gamma,\gamma_0}|\leqslant2\norm{A^{-1}}\expo{-sd(\gamma,\gamma_0)}$. If $A$ is
self--adjoint with
\[
\spec(A)\setminus\{0\}\;\subseteq\;\{x\in\R\;|\;|x|\geqslant g\}\;,\qquad  g\;>\;0\;,
\]
let $\s C$ be a finite union of closed contours encircling $\spec(A)\setminus\{0\}$ at
distance $\sfrac{g}{2}$ from $\spec(A)$, so that $0$ is not encircled and $|z|\geqslant\sfrac g2$
on $\s C$. By the holomorphic functional calculus
\begin{equation}\label{eq:PM_inv}
A^+\;=\;\frac{1}{2\pi\ii}\oint_{\s C}\frac{\dd z}{z}\; (z\unit-A)^{-1}\;,
\end{equation}
and $\rho(z)=\dist(z,\spec(A))\geqslant\sfrac g2$ on $\s C$. Choosing $s$ with
$\theta(s,\nu)\nnnorm{A}_{\nu,1}\leqslant\sfrac g4$, \eqref{eq:CT-resolvent} holds uniformly for
$z\in\s C$ and gives
\[
|[A^+]_{\gamma,\gamma_0}|\;\leqslant\;\frac{|\s C|}{2\pi}\frac{8}{g^2}\expo{-sd(\gamma,\gamma_0)}\;.
\] 
In
both cases the operator is energy--diagonal, since it commutes with the level projections
because $A$ does, so that its Jaffard sums run over the lattice only, and
$A^{-1},A^+\in\bb D_{\nu',1}$ for every $\nu'<s$, by the observation preceding the
statement of the proposition.}
For the last item
(iii), by \eqref{eq:energy-diagonal-equal} we may take $\phi(r)=r$, so that the Jaffard
norm is computed in the metric $d$. The map $(\bl,r)\mapsto\bk:=(\sfrac{l_1}{\ell_1},\sfrac{l_2}{\ell_2},r)$
identifies $\Gamma$ with $\Z^2\times\N_0\subset\Z^3$, and $d(\gamma,\gamma')=\|\bk-\bk'\|$ for the
norm $\|\bx\|:=\ell^{-1}(\ell_1|x_1|+\ell_2|x_2|)+|x_3|$ on $\R^3$. The weight
$v(\bx):=\expo{\nu\|\bx\|^p}$ is of the form $\expo{\varrho(\|\bx\|)}$ with
$\varrho(t)=\nu t^p$ continuous, concave, $\varrho(0)=0$ and $\sfrac{\varrho(t)}{t}\to0$. Therefore, it is
admissible in the sense of \cite[\S\,2.1]{GroechenigLeinert2006}, and it satisfies the growth
condition $v(\bx)\geqslant C(1+\|\bx\|)^\delta$ of \cite[eq.~(13)]{GroechenigLeinert2006} for
some $C>0$ and $\delta\in(0,1]$. Let $A\in\bb D_{\nu,p}$ be invertible on $\ell^2(\Gamma)$, and let
$\widetilde A:=A\oplus\unit$ on $\ell^2(\Z^3)=\ell^2(\Gamma)\oplus\ell^2(\Z^2\times\Z_{<0})$.
Then $\widetilde A$ is invertible, its weighted Schur norm with respect to $v$ is
$\max\{\nnnorm{A}_{\nu,p},1\}<\infty$, and \cite[Cor.~7]{GroechenigLeinert2006} gives
$\widetilde A^{-1}=A^{-1}\oplus\unit$ in the same algebra. As a consequence,  $\nnnorm{A^{-1}}_{\nu,p}<\infty$.
Since $\bb D_{\nu,p}$ is then inverse--closed, the Riesz functional calculi in $\bb D_{\nu,p}$
and in $\bb B(\ell^2(\Gamma))$ coincide \cite[Cor.~4]{GroechenigLeinert2006}, and the
Moore--Penrose inverse $A^+$ defined by \eqref{eq:PM_inv} belongs to $\bb
D_{\nu,p}$. \end{proof}

\smallskip

\begin{proof}[Proof of Lemma~\ref{lem:conv-diagonal}]
Let $\gamma=(\bl,r)$, $\gamma'=(\bl',r')$. Since $A$ is energy--diagonal,
$[AB]_{\gamma,\gamma'}=\sum_{\bl_1\in\s L}[A]_{\gamma,\gamma_1}[B]_{\gamma_1,\gamma'}$ with
$\gamma_1=(\bl_1,r)$. Set  $s_1:=d_\phi(\gamma,\gamma_1)=\sfrac{|\bl-\bl_1|_1}{\ell}$. By the triangle
inequality and the subadditivity of $x\mapsto x^p$,
$d_\phi(\gamma,\gamma')^p\leqslant s_1^p+d_\phi(\gamma_1,\gamma')^p$. Since $\eta\leqslant\nu$,
\[
\bigl|[B]_{\gamma_1,\gamma'}\bigr|\;\leqslant\;b\,\expo{-\eta d_\phi(\gamma_1,\gamma')^p}\;\leqslant\;
b\,\expo{-\eta d_\phi(\gamma,\gamma')^p}\,\expo{\eta s_1^p}\;,
\]
and therefore $|[AB]_{\gamma,\gamma'}|\leqslant ab\,\expo{-\eta d_\phi(\gamma,\gamma')^p}
\sum_{\bl_1\in\s L}\expo{-\lambda s_1+\eta s_1^p}$. The last sum is bounded by
$M_{\lambda,\eta,p}$, which is finite. In fact  for $p<1$ the function $s\mapsto\eta s^p-s(\sfrac\lambda2)$ vanishes at $s=0$,
tends to $-\infty$ and attains its maximum
$c:=(1-p)\,\eta\,(\sfrac{2\eta p}{\lambda})^{\sfrac{p}{(1-p)}}$, so that $\eta s^p-\lambda s\leqslant
c-s(\sfrac\lambda2)$ and in turn
$M_{\lambda,\eta,p}\leqslant\expo{c}\,m^{\rm sp}_{\sfrac{\lambda}{2}}$ according to \eqref{eq:m-sp}. For $p=1$ one has
$M_{\lambda,\eta,1}=m^{\rm sp}_{\lambda-\eta}$, which is finite because $\eta<\lambda$.
The case of $BA$ is identical.
\end{proof}

\smallskip

\begin{proof}[Proof of Lemma~\ref{lem:G-plus-loc}]
{Since $G$ is self--adjoint with $\spec(G)\subseteq\{0\}\cup[c_-,c_+]$,   its Moore--Penrose inverse $G^+$ is bounded by
  $\norm{G^+}\leqslant c_-^{-1}$. We apply the proof of
Proposition~\ref{prop:diagonal-algebra}\,(ii) to $A=G$, with an explicit contour: the
positively oriented circle $\s C$ of centre $\sfrac{(c_-+c_+)}{2}$ and radius
$\sfrac{(c_+-c_-)}{2}+\sfrac{c_-}{4}$. It encircles $[c_-,c_+]$ and not $0$, and an elementary
computation gives
\[
\min_{z\in\s C}|z|\;=\;\frac{3c_-}{4}\;,\qquad
\dist\bigl(\s{C},\spec(G)\bigr)\;=\;\frac{c_-}{4}\;,\qquad
\frac{|\s{C}|}{2\pi\min_{z\in\s C}|z|}\;=\;\frac{2c_+-c_-}{3c_-}\;.
\]
Since $[G]_{\gamma,\gamma'}=\ip{\chi_\gamma}{\chi_{\gamma'}}$, the almost--orthogonality
\eqref{eq:magloc} and the uniform summability \eqref{eq:unif-summ-cos} give
$\nnnorm{G}_{\lambda}<\infty$ for every $\lambda>0$. Fix $\lambda>0$ and choose
$\nu_\ast\in(0,\lambda)$ with $\theta(\nu_\ast,\lambda)\nnnorm{G}_{\lambda}\leqslant\sfrac{c_-}{8}$ and $\theta$ as in \eqref{eq:theta1}. Since $\rho(z)=\dist(z,\spec(G))\geqslant\sfrac{c_-}{4}$
on $\s C$, the bound \eqref{eq:CT-resolvent} gives
\[
\big|[(z\unit-G)^{-1}]_{\gamma,\gamma'}\big|\;\leqslant\;\frac{8}{c_-}\,\expo{-\nu_\ast d(\gamma,\gamma')}
\]
uniformly for $z\in\s C$. Inserting this in \eqref{eq:PM_inv} with $A=G$ yields
\[
\left|[G^{+}]_{\gamma,\gamma'}\right|\;\leqslant\;\frac{|\s C|}{2\pi\min_{z\in\s C}|z|}\;
\frac{8}{c_-}\;\expo{-\nu_\ast d(\gamma,\gamma')}\;=\;C_\ast\,\expo{-\nu_\ast d(\gamma,\gamma')}\;,
\]
where
\[
C_\ast\;:=\;\frac{8\,(2c_+-c_-)}{3c_-^{2}}\;.
\]
Since $G^+$ is energy--diagonal, $\nnnorm{G^+}_{\nu}\leqslant C_\ast\,m^{\rm sp}_{\nu_\ast-\nu}$
for every $\nu<\nu_\ast$, with $m^{\rm sp}_\epsilon$ as in \eqref{eq:m-sp}.}
\end{proof}

\smallskip

\begin{proof}[Proof of Proposition~\ref{prop:algebras-invariant}]
We first observe that enlarging the region can increase the tail at most by a factor two.
If $\Lambda\subseteq\Lambda'$, then $B:=\n{E}_{\Lambda}(A)\in\rr{A}_{\Lambda}\subseteq\rr{A}_{\Lambda'}$,
so that $\n E_{\Lambda'}(B)=B$, and $\norm{\n{E}_{\Lambda'}}=1$ gives
\[
\norm{A-\n{E}_{\Lambda'}(A)}\;=\;\norm{(A-B)+\n{E}_{\Lambda'}(B-A)}\;\leqslant\;
2\norm{A-\n{E}_{\Lambda}(A)}\;.
\]
Let $c:=\max\{1,\theta_{\max}\}$ and write $\Lambda_n$,
$\Lambda^{\phi}_m$ for the balls of radius $n$, $m$ centred at $0:=(\mathbf 0,0)$ in $d$,
$d_\phi$.
Let $A\in\rr{A}_k$. For every $m\in\N_0$ set $n:=\lfloor \sfrac{m}{c}\rfloor$. Then $cn\leqslant m$, and
$\Lambda_n\subseteq\Lambda^{\phi}_{cn}\subseteq\Lambda^{\phi}_m$ by \eqref{eq:ball-comparison}.
Moreover $1+n> \sfrac{m}{c}$, hence $1+m<c(1+n)+1\leqslant(1+c)(1+n)$. Therefore
\[
\norm{A-\n{E}_{\Lambda^{\phi}_m}(A)}\;\leqslant\;2\norm{A}_k(1+n)^{-k}\;\leqslant\;
2(1+c)^{k}\norm{A}_k(1+m)^{-k}\;,
\]
that is $\norm{A}^\phi_k\leqslant\bigl(1+2(1+c)^k\bigr)\norm{A}_k$ and $A\in\rr{A}^{\phi}_k$.
Conversely, let $A\in\rr{A}^{\phi}_k$. By \eqref{eq:ball-comparison} with $r_0=0$,
$\Lambda^{\phi}_m\subseteq\Lambda_{R(m)}$ with $R(m):=\psi(m,0)\leqslant c'(1+m)^{\sfrac1\alpha}$,
where $c'$ is the constant of Lemma~\ref{lem:d-phi-geometry}\,(ii). The function $R$ is
non--decreasing, $R(0)=\phi^{-1}(0)=0$ and $R(m)\geqslant m$. Hence, for every $n\in\N_0$, the
largest $m\in\N_0$ with $R(m)\leqslant n$ exists, and $\Lambda^\phi_m\subseteq\Lambda_n$. By
maximality $n<R(m+1)\leqslant c'(2+m)^{\sfrac1\alpha}\leqslant c'2^{\sfrac1\alpha}(1+m)^{\sfrac1\alpha}$.
For $n\geqslant1$ this gives $1+m\geqslant c''(1+n)^{\alpha}$ with
$c'':=\min\{1,(2^{1+\sfrac1\alpha}c')^{-\alpha}\}$, where $n\geqslant\sfrac12(1+n)$ has been used. For $n=0$ the
same bound holds since $c''\leqslant1$. Therefore
\[
\begin{aligned}
\norm{A-\n{E}_{\Lambda_n}(A)}\;&\leqslant\;2\norm{A-\n{E}_{\Lambda^{\phi}_m}(A)}\\
&\leqslant\;
2\norm{A}^{\phi}_k(1+m)^{-k}\;\leqslant\;2c''^{\,-k}\norm{A}^{\phi}_k\,(1+n)^{-\alpha k}\;,
\end{aligned}
\]
which gives $A\in\rr{A}_{\lfloor\alpha k\rfloor}$, with $\norm{A}_{\lfloor\alpha k\rfloor}\leqslant
(1+2c''^{\,-k})\norm{A}^\phi_k$.
The two inclusions show that each seminorm of one family is dominated by a seminorm of the
other. Therefore, the two families
define the same set $\rr{A}_\infty$ and the same Fr\'echet topology. The algebraic operations
do not involve the metric.
\end{proof}

\smallskip

\begin{proof}[Proof of Lemma \ref{lem:star-volume}]
Let $s:=\sqrt{2r}$ and $u_{r'}:=|\sqrt{2r'}-s|$. A point $(\bl',r')$ lies in the ball if and
only if $u_{r'}\leqslant\rho$ and $|\bl'-\bl|_1\leqslant\ell(\rho-u_{r'})$. Since
$\{|\bx|_1\leqslant R\}\subseteq\{|x_1|\leqslant R,|x_2|\leqslant R\}$, the number of such $\bl'$ is
at most $(1+\sfrac{2\ell\rho}{\ell_1})(1+\sfrac{2\ell\rho}{\ell_2})\leqslant c_{\s L}(1+\rho)^2$. The condition
$u_{r'}\leqslant\rho$ amounts to $\sfrac12[s-\rho]_+^2\leqslant r'\leqslant\sfrac12(s+\rho)^2$, an
interval containing at most $2s\rho+\sfrac{\rho^2}{2}+1$ integers. Hence the ball contains at
most 
\[c_{\s L}(1+\rho)^2\left(2s\rho+\frac{\rho^2}2+1\right)\;\leqslant\; c_{\s L}(1+\rho)^3\left(1+2s+\frac\rho2\right)
\]
points. The bound on $m^\star_\epsilon$ follows by summing over the shells
$n\leqslant d_\star(\gamma,\gamma')<n+1$, as in the proof of Lemma~\ref{lem:d-phi-geometry}\,(iii).
\end{proof}

\subsection{From Section \ref{sec:perturbed}}\label{ap:proof_S1}

\smallskip

\begin{proof}[Proof of Proposition~\ref{prop:W-monotone}]
The vector space structure and the norm property are immediate. Item (i) follows from
$\xi_{\nu,p}\geqslant\xi_{\nu',p}$ for $\nu'\geqslant\nu$, and from $\xi_{\nu,p'}\leqslant\expo{\nu}\xi_{\nu,p}$ for $p'\geqslant p$. For the latter claim, for $x\geqslant1$ one has
$x^{p'}\geqslant x^p$, so that $\xi_{\nu,p'}(x)\leqslant\xi_{\nu,p}(x)$. On the other hand, for $x\in[0,1]$ one has
$0\leqslant x^p-x^{p'}\leqslant1$, so that $\xi_{\nu,p'}(x)=\xi_{\nu,p}(x)\,\expo{\nu(x^p-x^{p'})}\leqslant
\expo{\nu}\xi_{\nu,p}(x)$. The factor $\expo{\nu}$ is needed since distinct points of $\Gamma$ may be at
distance smaller than $1$. 
For item (ii)  the spatial summands of $d_\phi$ and $d_\psi$ coincide, so that the hypothesis
gives $d_\phi\leqslant C\,d_\psi$ with $C:=\max\{1,c\}$. Since $\xi_{\nu,p}$ is decreasing and
$\xi_{\nu,p}(\sfrac{x}{C})=\xi_{\nu C^{-p},p}(x)$, one gets $\xi_{\nu,p}(d_\psi)\leqslant\xi_{\nu C^{-p},p}(d_\phi)$. 
 \end{proof}

\smallskip

\begin{proof}[Proof of Lemma~\ref{lem:bridge}] For the norm estimate apply
Lemma~\ref{lem:conv-diagonal} twice, with $A=G^+$, $a=C_\ast$ and $\lambda=\nu_\ast$
(Lemma~\ref{lem:G-plus-loc}), first to $G^+[w]^\circ$ and then to $(G^+[w]^\circ)G^+$, both
times at the same rate $\eta$. 
\end{proof}

\smallskip

\begin{proof}[Proof of Lemma \ref{lemma:comp:F}] The first inclusion follows from
\[
|m_w|\bigl(\{|\bk|>K\}\bigr)\;\leqslant\;\expo{-aK}\int_{\{|\bk|>K\}}\dd|m_w|(\bk)\;\expo{a|\bk|} 
\;\leqslant\;C_w\,\expo{-aK}\;,
\]
 with $C_w:=\int_{\R^2}\expo{a|\bk|}\,\dd|m_w|(\bk)$. 
For the converse inclusion, writing
\[
\expo{a'|\bk|}\;=\;1+\int_0^{|\bk|}\dd K\; a'\expo{a'K}\,
\] 
and integrating
against $|m_w|$, Tonelli's theorem gives the layer--cake formula
\[
\begin{aligned}
\int_{\R^2}\dd|m_w|(\bk)\; \expo{a'|\bk|}\;=\;&\norm{w}_{\rm F}+\int_0^\infty \dd K\; a'\expo{a'K}\,
|m_w|\bigl(\{|\bk|>K\}\bigr)\\
&\leqslant\;\norm{w}_{\rm F}+\frac{a'\,C_w}{a-a'}\;,
\end{aligned}
\]
the last bound following from $|m_w|(\{|\bk|>K\})\leqslant C_w\expo{-aK}$. 
\end{proof}

\smallskip

\begin{lemma}\label{lem:planewave}
For all $\gamma=(\bl,r)$, $\gamma'=(\bl',r')$ and $\bk\in\R^{2}$,
\begin{equation*}
\Bigl|\ip{\chi_{\gamma}}{\expo{\ii\bk\cdot\bx}\chi_{\gamma'}}\Bigr|
\;=\;\bigl|\langle r|\Da(\zeta_{\bk})|r'\rangle\bigr|\;
\expo{-\frac{\bigl|\ell^{2}\bk^{\perp}-(\bl-\bl')\bigr|^{2}}{4\ell^{2}}}\;,
\qquad |\zeta_{\bk}|\;=\;\frac{\ell|\bk|}{\sqrt{2}}\;,
\end{equation*}
with $\bk^\perp:=(-k_2,k_1)$. Explicitly, 
\begin{equation}\label{eq:displacement}
\bigl|\langle r|\Da(\zeta)|r'\rangle\bigr|\;=\;
\sqrt{\frac{r_-!}{(r_-+\Delta)!}}\;|\zeta|^{\Delta}\;\expo{-\frac{|\zeta|^{2}}{2}}\;
\bigl|L^{\Delta}_{r_-}\bigl(|\zeta|^{2}\bigr)\bigr|\;\leqslant\;1\;,
\end{equation}
with $\Delta:=|r-r'|$, $r_{-}:=\min\{r,r'\}$, and $L^{\Delta}_{r_-}$ the generalized Laguerre polynomial.
\end{lemma}
\begin{proof}
By Lemma~\ref{lem:tensor} (iv), 
\[
\big|\ip{\chi_\gamma}{\expo{\ii\bk\cdot\bx}\chi_{\gamma'}}\big|\;=\;\big|\langle r|\Da(\zeta_\bk)|r'\rangle\big|\;
\big|\ip{g_\bl}{\Db(\zeta'_\bk)g_{\bl'}}\big|\;,
\]
and 
\[
\begin{aligned}
\big|\ip{g_\bl}{\Db(\zeta'_\bk)g_{\bl'}}\big|\;&=\;
\big|\langle0|\Db(\zeta'_{\bk}+\xi_{\bl'}-\xi_\bl)|0\rangle\big|\\
&=\;\expo{-\frac{|\xi_{\ell^2\bk^\perp}+\xi_{\bl'}-\xi_{\bl}|^2}{2}}\;=\;\expo{-\frac{\bigl|\ell^{2}\bk^{\perp}-(\bl-\bl')\bigr|^{2}}{4\ell^{2}}}
\;,
\end{aligned}
\]
where we used the Weyl relations, $\zeta'_\bk=\xi_{\ell^2\bk^\perp}$ and the linearity of $\bz\mapsto\xi_\bz$ in \eqref{eq:xi-zeta}. 
 Formula \eqref{eq:displacement} is the classical expression of the
matrix elements of the displacement operator in the number basis \cite[eq. (3.30)]{CahillGlauber1969}, and the bound by $1$ is
unitarity.
The computation relies on the displacement relation
$\Da(\zeta)^*\,\am\,\Da(\zeta)=\am+\zeta\unit$, which follows from the Baker--Campbell--Hausdorff
formula and $[\am,\ap]=\unit$.\end{proof}

\smallskip

For the next result we first need some notation. Let
\begin{equation}\label{def:kappa}
\kappa(\lambda)\;:=\;2\sqrt{2}\,\lambda\,\expo{\sqrt{2}\lambda}\;,\qquad\lambda\geqslant0\;,
\end{equation}
and let $\varphi:\N_0\to\R$ be any function such that
\begin{equation}\label{eq:increments}
\bigl|\varphi(m+1)-\varphi(m)\bigr|\;\leqslant\;\theta_m\;:=\;\sqrt{2(m+1)}-\sqrt{2m}\;,
\qquad m\in\N_0\;.
\end{equation}
Finally, let $\rr{n}:=\ap\am$ be the \emph{number operator} of the oscillator, which acts
diagonally on the number basis, $\rr{n}|m\rangle=m|m\rangle$.

\begin{lemma}[Radial Combes--Thomas estimate]\label{lem:displacement-radial}
Let $\varphi$ satisfy \eqref{eq:increments} and let $X:=\varphi(\rr{n})$. If $X$ is bounded, then
for all $\lambda\in\R$ and $\zeta\in\C$
\begin{equation}\label{eq:conj-D}
\bigl\|\expo{\lambda X}\,\Da(\zeta)\,\expo{-\lambda X}-\Da(\zeta)\bigr\|\;\leqslant\;
\expo{\kappa(|\lambda|)|\zeta|}-1\;.
\end{equation}
Moreover, for the cyclotron reparametrization $\phi_\star(r)=\sqrt{2r}$, for which $\phi_\star(\rr{n})$ is
unbounded,
\begin{equation}\label{eq:radial-pointwise}
\bigl|\langle r|\Da(\zeta)|r'\rangle\bigr|\;\leqslant\;
\expo{\kappa(\lambda)\,|\zeta|}\;
\expo{-\lambda\,|\phi_\star(r)-\phi_\star(r')|}
\end{equation}
for all $r,r'\in\N_0$, $\zeta\in\C$ and $\lambda\geqslant0$.
\end{lemma}

\begin{proof}
Write $\zeta=|\zeta|\expo{\ii\omega}$ and $B:=\expo{\ii\omega}\ap-\expo{-\ii\omega}\am$, the
anti--self--adjoint generator of $\R\ni s\mapsto\Da(s\expo{\ii\omega})$, so that
$\Da(\zeta)=\expo{|\zeta|B}$. Let $\vartheta_m:=\varphi(m+1)-\varphi(m)$, so that
$|\vartheta_m|\leqslant\theta_m$ by \eqref{eq:increments}. Since $\ap$ raises the number by one,
\[
\expo{\lambda X}\ap\expo{-\lambda X}\;=\;\ap M_\lambda\;,\qquad
\expo{\lambda X}\am\expo{-\lambda X}\;=\;\am\widetilde M_\lambda\;,
\]
with $M_\lambda|m\rangle=\expo{\lambda\vartheta_m}|m\rangle$ and $\widetilde
M_\lambda|m\rangle=\expo{-\lambda\vartheta_{m-1}}|m\rangle$. Hence, $X$ being bounded,
$\expo{\lambda X}B\expo{-\lambda X}=B+V_\lambda$ on $\s D(B)$, with
\[
V_\lambda\;:=\;\expo{\ii\omega}\ap(M_\lambda-\unit)-\expo{-\ii\omega}\am(\widetilde M_\lambda-\unit)\;.
\]
Both terms are weighted shifts. By $|\expo u-1|\leqslant|u|\expo{|u|}$,
\[
\begin{aligned}
\bigl\|\ap(M_\lambda-\unit)\bigr\|\;&=\;\sup_{m\in\N_0}\left(\sqrt{m+1}\,\bigl|\expo{\lambda\vartheta_m}-1\bigr|\right)\\&\leqslant\;|\lambda|\,\expo{\sqrt2|\lambda|}\,\sup_{m\in\N_0}\left(\sqrt{m+1}\,\theta_m\right)\;=\;\sqrt2\,|\lambda|\,
\expo{\sqrt2|\lambda|}\;=\;\frac{\kappa(|\lambda|)}{2}\;,
\end{aligned}
\]
because $\theta_m\leqslant\theta_0=\sqrt2$ and $\sqrt{m+1}\,\theta_m=\sfrac{\sqrt{2(m+1)}}{(\sqrt{m+1}+\sqrt m)}
\leqslant\sqrt2$. The same bound holds for the second term, so that
$\norm{V_\lambda}\leqslant\kappa(|\lambda|)$. 
Since $T:=\expo{\lambda X}$ is bounded with bounded inverse, $s\mapsto T\expo{sB}T^{-1}$ is a
$C_0$--group with generator $TBT^{-1}$ on $T\,\s D(B)$. The finite linear combinations of the
$|m\rangle$ form a core for $B$, being analytic vectors, and are invariant under $T^{\pm1}$. The
identity $TBT^{-1}=B+V_\lambda$ holds on them, and extends to $T\,\s D(B)=\s D(B)$ by closedness
of $B$ and boundedness of $V_\lambda$. Hence $B+V_\lambda$, with domain $\s D(B)$, generates
 the $C_0$--group
$\R\ni s\mapsto\expo{\lambda X}\expo{sB}\expo{-\lambda X}$, and by the Duhamel formula
\[
\expo{s(B+V_\lambda)}-\expo{sB}\;=\;\int_0^s\dd u\;\expo{(s-u)(B+V_\lambda)}\,V_\lambda\,\expo{uB}\;,
\qquad s\geqslant0\;.
\]
Together with $\norm{\expo{s(B+V_\lambda)}}\leqslant\expo{s\norm{V_\lambda}}$
\cite[Thm.~III.1.3]{Engel-Nagel} and $\norm{\expo{uB}}=\norm{\Da(u\expo{\ii\omega})}=1$ by
unitarity, the Duhamel formula gives
\[
\norm{\expo{s(B+V_\lambda)}-\expo{sB}}\;\leqslant\;\norm{V_\lambda}\int_0^s\dd u\;\expo{(s-u)\norm{V_\lambda}}\,
\;=\;\expo{s\norm{V_\lambda}}-1\;.
\]
At $s=|\zeta|$
this yields \eqref{eq:conj-D}.
For \eqref{eq:radial-pointwise}, since $\phi_\star(\rr{n})$ is unbounded, consider the truncations
$\phi_\star^{(n)}(r):=\min\{\phi_\star(r),n\}$, with $n\in\N$, and the associated operators
$X_n:=\phi_\star^{(n)}(\rr{n})$, which are bounded with $\norm{X_n}\leqslant n$. Since
$x\mapsto\min\{x,n\}$ is $1$--Lipschitz and the increments of $\phi_\star$ are exactly the
$\theta_m$, each $\phi_\star^{(n)}$ satisfies \eqref{eq:increments}.
Therefore, since $\Da(\zeta)$ is unitary, \eqref{eq:conj-D} applied to $X_n$ with
$\pm\lambda$ in place of $\lambda$ and the triangle inequality give
\[
\norm{\expo{\pm\lambda X_n}\Da(\zeta)\expo{\mp\lambda X_n}}
\;\leqslant\;\norm{\Da(\zeta)}+\expo{\kappa(\lambda)|\zeta|}-1
\;=\;\expo{\kappa(\lambda)|\zeta|}\;,\qquad\lambda\geqslant0\;.
\]
 Writing
\[
\langle r|\Da(\zeta)|r'\rangle\;=\;\expo{\mp\lambda(X_n(r)-X_n(r'))}\,
\langle r|\expo{\pm\lambda X_n}\Da(\zeta)\expo{\mp\lambda X_n}|r'\rangle\;, 
\]
with the sign chosen as the sign of $X_n(r)-X_n(r')$, one obtains
\[
|\langle r|\Da(\zeta)|r'\rangle|\;\leqslant\;\expo{\kappa(\lambda)|\zeta|}\expo{-\lambda|X_n(r)-X_n(r')|}\;.
\]  For
$n\geqslant\max\{\phi_\star(r),\phi_\star(r')\}$ one has $X_n(r)=\phi_\star(r)$ and $X_n(r')=\phi_\star(r')$,
which gives \eqref{eq:radial-pointwise}.
\end{proof}

\smallskip

\begin{remark}[On the increments condition]\label{rem:increments}
The role of
\eqref{eq:increments} is to compensate the growth of the ladder operators. Conjugation by
$\expo{\lambda X}$ multiplies the matrix element
$\langle m+1|\ap|m\rangle=\sqrt{m+1}$ by $\expo{\lambda(\varphi(m+1)-\varphi(m))}$, so the
perturbation $V_\lambda$ of the generator has entries of order
$\sqrt{m+1}\,\bigl(\expo{\lambda\theta_m}-1\bigr)$. These stay bounded because
$\sqrt{m+1}\,\theta_m\leqslant\sqrt2$. The growth $\sqrt m$ of the creation operator is
exactly balanced by the decay $\sfrac{1}{\sqrt m}$ of the increments of $\sqrt{2m}$.
This is precisely what makes the cyclotron reparametrization $\phi_\star$ the natural choice.
If the energy label itself were used, i.e.\ $\varphi(m)=m$, the
increments would be constant, the entries of $V_\lambda$ would grow like
$\sqrt{m+1}\,(\expo{\lambda}-1)$, and the conjugated generator would be unbounded.
\hfill$\blacktriangleleft$
\end{remark}

\begin{proof}[Proof of Theorem~\ref{theo:fourier-admissible}]
By Lemma~\ref{lem:bridge} it suffices to show that
\begin{equation}\label{eq:star-goal}
\bigl|[w]^\circ_{\gamma,\gamma'}\bigr|\;\leqslant\;c\,(C_w+\norm{w}_{\rm F})\,
\expo{-\mu\,d_\star(\gamma,\gamma')^{p}}
\end{equation}
with $\mu=\nu_{\rm F}(a,\beta)$ if $\beta<1$, for every $\mu<\min\{\nu_{\rm F}(a,1),\nu_\kappa(a)\}$ if $\beta=1$,
and finally for every $\mu>0$ if $\beta>1$. Indeed, for $p<1$ Lemma~\ref{lem:bridge} transfers
\eqref{eq:star-goal} to $W_w$ at the same rate, while for $p=1$ it gives every rate
$\nu<\min\{\mu,\nu_\ast\}$.
Set $\bu:=\bl-\bl'$, $u:=|\phi_\star(r)-\phi_\star(r')|$, and $\varrho:=\max\{\ell^{-1}|\bu|_1,u\}$, so that
$\sfrac12d_\star\leqslant\varrho\leqslant d_\star$. By \eqref{eq:FS} and
Lemma~\ref{lem:planewave},
\begin{equation}\label{eq:star-step0}
\bigl|[w]^\circ_{\gamma,\gamma'}\bigr|\;\leqslant\;\int_{\R^{2}}\dd|m_w|(\bk)\;
\bigl|\langle r|\Da(\zeta_{\bk})|r'\rangle\bigr|\;
\expo{-\frac{|\ell^{2}\bk^{\perp}-\bu|^{2}}{4\ell^{2}}}\;.
\end{equation}
Both factors in the integrand are bounded by $1$: the radial one by \eqref{eq:displacement} and
the Gaussian trivially. Moreover, each of them decays only in its own variable, the
Gaussian in $\bu$ and the radial factor in $u$, whereas $d_\star$ involves both. We
therefore distinguish two geometric situations, according to which of the two parts of $\varrho$
dominates, and in each case we exploit only the corresponding factor, bounding the other
by $1$. Within each case the integral is split at a frequency proportional to the dominant
distance: low frequencies cannot connect distant states, while high frequencies are
controlled by the tail of $|m_w|$.
The \emph{case (1)} is $\varrho=\ell^{-1}|\bu|_1$. Split \eqref{eq:star-step0} at
$|\bk|=K:=\sfrac{|\bu|}{(2\ell^2)}$. For $|\bk|\leqslant K$ one has
$|\ell^2\bk^\perp-\bu|\geqslant|\bu|-\ell^2|\bk|\geqslant\sfrac{|\bu|}{2}$, so the Gaussian is at most
$\expo{-\sfrac{|\bu|^2}{(16\ell^2)}}\leqslant\expo{-\sfrac{\varrho^2}{32}}$, since
$|\bu|\geqslant\sfrac{|\bu|_1}{\sqrt2}=\sfrac{\ell\varrho}{\sqrt2}$. For $|\bk|>K$ one uses the bound $1$ for
both factors and $\sfrac{|\bu|}{(2\ell^2)}\geqslant\sfrac{\varrho}{(2\sqrt2\ell)}$. Altogether,
\begin{equation}\label{eq:caseA}
\bigl|[w]^\circ_{\gamma,\gamma'}\bigr|\;\leqslant\;\norm{w}_{\rm F}\,\expo{-\frac{\varrho^2}{32}}
\;+\;C_w\,\expo{-a(2\sqrt2\ell)^{-\beta}\varrho^\beta}\;,\qquad \varrho\;=\;\frac{|\bu|_1}{\ell}\;.
\end{equation}
The \emph{case (2)} is $\varrho=u$. Here we bound the Gaussian by $1$ and use
\eqref{eq:radial-pointwise} at a rate $\lambda>0$, with
$|\zeta_\bk|=\sfrac{\ell|\bk|}{\sqrt2}$ and $\sfrac{\kappa(\lambda)}{\sqrt2}=2\lambda\expo{\sqrt2\lambda}$.
Two bounds will be used. Splitting at $|\bk|=K:=\sfrac{\eta u}{\ell}$, with $\eta>0$, gives
\begin{equation}\label{eq:caseB-split}
\bigl|[w]^\circ_{\gamma,\gamma'}\bigr|\;\leqslant\;\norm{w}_{\rm F}\,
\expo{-\lambda(1-2\eta\expo{\sqrt2\lambda})\,\varrho}\;+\;C_w\,\expo{-a\left(\frac{\eta}{\ell}\right)^\beta \varrho^\beta}\;,\qquad \varrho\;=\;u\;.
\end{equation}
We are now in position to analyze the three items listed in the claim. Item (i) prescribes
 $0<\beta<1$.  In \eqref{eq:caseB-split} take $\eta:=\sfrac{1}{2\sqrt2}$ and
$\lambda_0:=\sfrac{\log2}{4\sqrt2}$, so that $2\eta\expo{\sqrt2\lambda_0}=2^{-\sfrac{1}{4}}$ and the first
term decays at the rate $c_0:=\lambda_0(1-2^{-\sfrac{1}{4}})>0$. Set
$\mu':=a(2\sqrt2\ell)^{-\beta}$. Since $\beta<1$, both $\expo{-c_0\varrho}$ in \eqref{eq:caseB-split}
and $\expo{-\varrho^2/32}$ in \eqref{eq:caseA}
are bounded by a constant times $\expo{-\mu'\varrho^\beta}$. Hence both cases give
\[
|[w]^\circ_{\gamma,\gamma'}|\;\leqslant\; c\,(C_w+\norm{w}_{\rm F})\expo{-\mu'\varrho^\beta}\;,
\]
and $\varrho\geqslant(\sfrac12)d_\star$ yields \eqref{eq:star-goal} with
$\mu=2^{-\beta}\mu'=\nu_{\rm F}(a,\beta)$.
For item (iii), which prescribes  $\beta>1$, set  $\mu'>0$
and take $\lambda:=2\mu'$ and $\eta:=(\sfrac14)\expo{-2\sqrt2\mu'}$
in \eqref{eq:caseB-split}, so that
$2\eta\expo{\sqrt2\lambda}=\sfrac12$.
Therefore, the  first term becomes 
$\norm{w}_{\rm F}\expo{-\mu'\varrho}$. The second term of \eqref{eq:caseB-split} and both terms of
\eqref{eq:caseA} decay super--exponentially, because $\beta>1$, and are therefore bounded
by a constant times $\expo{-\mu'\varrho}$. Since $\varrho\geqslant\frac12d_\star$, this gives
\eqref{eq:star-goal} with $\mu=\sfrac{\mu'}{2}$, and $\mu'$ is arbitrary.
Finally, consider item (ii), namely $\beta=1$. In the geometric case  $\varrho=u$, we do not
split the integral. Applying \eqref{eq:radial-pointwise} at a rate $\lambda>0$ on the
whole of $\R^2$, and then the layer--cake formula as in the proof of
$\bb F_{a,1}\subseteq\bb F_{a'}$ in Lemma~\ref{lemma:comp:F}, one gets
\begin{equation}\label{eq:caseB-full}
\begin{aligned}
\bigl|[w]^\circ_{\gamma,\gamma'}\bigr|\;&\leqslant\;\expo{-\lambda u}\int_{\R^2}\dd|m_w|(\bk)\;
\expo{a'|\bk|}\,\\
&\leqslant\;\Bigl(\norm{w}_{\rm F}+\frac{a'}{a-a'}\,C_w\Bigr)\expo{-\lambda u}\;,
\qquad a':=\frac{\kappa(\lambda)\,\ell}{\sqrt2}\;,
\end{aligned}
\end{equation}
provided that $a'<a$, i.e.\ $\kappa(\lambda)<\sfrac{\sqrt2a}{\ell}$. Now let
\[
\mu'\;<\;\min\left\{\kappa^{-1}\left(\frac{\sqrt2\,a}{\ell}\right),\,
\frac{a}{2\sqrt2\,\ell}\right\}\;=\;2\min\{\nu_\kappa(a),\nu_{\rm F}(a,1)\}\;,
\]
where $\kappa^{-1}$ denotes the inverse of the increasing bijection
$\kappa:[0,\infty)\to[0,\infty)$. 
Set $\lambda:=\mu'$ in
 \eqref{eq:caseB-full}, which is allowed since $\kappa(\mu')<\sfrac{\sqrt2a}{\ell}$. 
Observe that the  
Gaussian term of \eqref{eq:caseA} is bounded by a constant times $\expo{-\mu'\varrho}$,
and the second term decays at the rate $\sfrac{a}{2\sqrt2\ell}>\mu'$. Hence in both cases
\[
\bigl|[w]^\circ_{\gamma,\gamma'}\bigr|\;\leqslant\;c\,(C_w+\norm{w}_{\rm F})\,
\expo{-\mu'\varrho}\;\leqslant\;c\,(C_w+\norm{w}_{\rm F})\,
\expo{-\frac{\mu'}{2}d_\star(\gamma,\gamma')}\;,
\]
which is \eqref{eq:star-goal} for every $\mu<\min\{\nu_{\rm F}(a,1),\nu_\kappa(a)\}$.
In all three cases the constant $c$ depends only on $\mu,a,\beta,\ell$, and the bound is
linear in $C_w+\norm{w}_{\rm F}$. Lemma~\ref{lem:bridge} multiplies it by $C_\ast^2M^2$.
\end{proof}

\smallskip

\begin{proof}[Proof of Corollary~\ref{cor:bandlimited}]

Let $\gamma=(\bl,r)$, $\gamma'=(\bl',r')$, and set $\bu:=\bl-\bl'$,
$u:=|\phi_\star(r)-\phi_\star(r')|$, so that $d_\star(\gamma,\gamma')=\ell^{-1}|\bu|_1+u$.
Since $m_w$ is supported in $\{|\bk|\leqslant R\}$, the integral in \eqref{eq:star-step0}
runs only over this disc, and we bound the two factors of the integrand separately.
For the radial factor we use \eqref{eq:radial-pointwise} at rate $\lambda$. Since
$|\zeta_\bk|=\sfrac{\ell|\bk|}{\sqrt2}\leqslant\sfrac{\ell R}{\sqrt2}$,
\[
\bigl|\langle r|\Da(\zeta_\bk)|r'\rangle\bigr|\;\leqslant\;
\expo{\frac{\kappa(\lambda)\ell R}{\sqrt2}}\,\expo{-\lambda u}\;.
\]
For the Gaussian, set $x:=|\ell^2\bk^\perp-\bu|\geqslant0$. Expanding
$\bigl(\sfrac{x}{2\ell}-\sqrt2\lambda\bigr)^2\geqslant0$ gives
\[
\frac{x^2}{4\ell^2}\;\geqslant\;\frac{\sqrt2\lambda}{\ell}\,x-2\lambda^2\;.
\]
Moreover $x\geqslant|\bu|-\ell^2|\bk|\geqslant|\bu|_1/\sqrt2-\ell^2R$, and since
$\lambda\geqslant0$ this lower bound may be inserted on the right-hand side even when
it is negative. Hence
\[
\expo{-\frac{x^2}{4\ell^2}}\;\leqslant\;\expo{2\lambda^2}\,
\expo{-\frac{\sqrt2\lambda}{\ell}\bigl(\frac{|\bu|_1}{\sqrt2}-\ell^2R\bigr)}
\;=\;\expo{2\lambda^2+\sqrt2\lambda\ell R}\,\expo{-\lambda\frac{|\bu|_1}{\ell}}\;.
\]
Multiplying the two bounds and integrating against $\dd|m_w|$, whose total mass is
$\norm{w}_{\rm F}$, gives
\[
\bigl|[w]^\circ_{\gamma,\gamma'}\bigr|\;\leqslant\;\norm{w}_{\rm F}\,
\expo{\frac{\kappa(\lambda)\ell R}{\sqrt2}+\sqrt2\lambda\ell R+2\lambda^2}\,
\expo{-\lambda\left(\frac{|\bu|_1}{\ell}+u\right)}\;,
\]
which is the claimed estimate.
To conclude the proof, given $\nu<\nu_\ast$, fix $\lambda\in(\nu,\nu_\ast)$. Observe that the estimate above is
the hypothesis of Lemma~\ref{lem:bridge} with $\phi=\phi_\star$, $p=1$, rate $\lambda$ and
$b=\norm{w}_{\rm F}a_{\lambda,R}$. Therefore, $w\in\bb W^\star_{\nu,1}$.
\end{proof}

\smallskip

\begin{proof}[Proof of Corollary~\ref{cor:periodic}]
For $b>0$ set $S_b:=\sum_{\bK\in\s L^\ast_w}\expo{-b|\bK|^\beta}$.
This series of positive
terms converges, since the number of points of $\s L^\ast_w$ in the disc
$\{|\bk|\leqslant n\}$ grows at most like $(1+n)^2$.
 The measure associated with $w$ is $m_w=\sum_\bK c_\bK\delta_\bK$. 
 Since $w$ is real one has $c_{-\bK}=\overline{c_\bK}$, and $\norm{w}_{\rm F}=\sum_\bK|c_\bK|\leqslant C_wS_a<\infty$.
Hence $w$ is of the form \eqref{eq:FS}.
Fix $a'<a$. For every $K\geqslant0$ one has $\expo{-a'|\bK|^\beta}\leqslant\expo{-a'K^\beta}$ for $|\bK|>K$.
Writing
$\expo{-a|\bK|^\beta}=\expo{-a'|\bK|^\beta}\expo{-(a-a')|\bK|^\beta}$ 
 one gets
\[
|m_w|\bigl(\{|\bk|>K\}\bigr)\;=\;\sum_{|\bK|>K}|c_\bK|\;\leqslant\;
C_w\,S_{a-a'}\,\expo{-a'K^\beta}\;,
\]
that is, $w\in\bb F_{a',\beta}$ with constant $C_wS_{a-a'}$. If $\beta=1$, then in the same
way
\[
\int_{\R^2}\dd|m_w|(\bk)\;\expo{a'|\bk|}\;=\;\sum_{\bK\in\s L^\ast_w}|c_\bK|\,\expo{a'|\bK|}\;\leqslant\;
C_w\,S_{a-a'}\;<\;\infty\;,
\]
that is, $w\in\bb F_{a'}$. Theorem~\ref{theo:fourier-admissible} applied with $a'$ in place of $a$
gives the ranges (i)--(iii) with $a'$ in place of $a$. Since $a'\mapsto\nu_{\rm F}(a',\beta)$ and $a'\mapsto\nu_\kappa(a')$ are continuous and increasing (the latter because $\kappa$, hence $\kappa^{-1}$, is a continuous increasing bijection of $[0,\infty)$), letting $a'\uparrow a$ gives the stated ranges. The
last claim follows from the case $\beta=1$.
\end{proof}

\smallskip

\begin{proof}[Proof of Corollary~\ref{cor:localized}]
The bound on $\hat w$ implies $\hat w\in L^1(\R^2)$, so that $w$ is of the form
\eqref{eq:FS} with $\dd m_w=(2\pi)^{-1}\hat w\,\dd\bk$ and
$\norm{w}_{\rm F}=(2\pi)^{-1}\norm{\hat w}_{L^1}<\infty$. Moreover,
$w$ is real by assumption and this implies the related symmetry for 
$m_w$. Fix $a'<a$. For $|\bk|>K\geqslant0$ one has
$\expo{-a|\bk|^\beta}\leqslant\expo{-a'K^\beta}\expo{-(a-a')|\bk|^\beta}$, hence, in
polar coordinates,
\[
\begin{aligned}
|m_w|\bigl(\{|\bk|>K\}\bigr)\;&\leqslant\;\frac{C}{2\pi}\int_{|\bk|>K}\dd\bk\;\expo{-a|\bk|^\beta}
\\
&\leqslant\;C\,\left(\int_0^\infty\dd\rho\;\rho\,\expo{-(a-a')\rho^\beta}\,\right)\,
\expo{-a'K^\beta}\;.
\end{aligned}
\]
The integral in brackets is finite, so $w\in\bb F_{a',\beta}$, and
Theorem~\ref{theo:fourier-admissible} applies with $a'$ in place of $a$.
\end{proof}

\smallskip

\begin{proof}[Proof of Corollary~\ref{cor:gevrey}]
Since 
\[
(\ii k_j)^N\hat w(\bk)\;=\:\left(\widehat{\partial_j^Nw}\right)(\bk)\;,\qquad N\in\N_0\;,\;\;j=1,2\;,
\] and $w$ has compact support,
\eqref{eq:gevrey} with $\alpha=N\mathbf e_j$ gives, 
\[
|k_j|^N\,|\hat w(\bk)|\;\leqslant\;\frac{1}{2\pi}\int_{\supp w}\dd\bx\; |\partial_j^Nw|
\;\leqslant\;C''\,R^N(N!)^s\;,\qquad C'':=\frac{|\supp w|\,C}{2\pi}\;.
\]
Choosing $j$ with $|k_j|=\max\{|k_1|,|k_2|\}\geqslant\sfrac{|\bk|}{\sqrt2}$ and using
$N!\leqslant N^N$,
\[
|\hat w(\bk)|\;\leqslant\;C''\left(\frac{\sqrt2\,R\,N^s}{|\bk|}\right)^N\;.
\]
For $N:=\bigl\lfloor\bigl(\sfrac{|\bk|}{(\expo{}\sqrt2R)}\bigr)^{\sfrac1s}\bigr\rfloor$ the base is at most
$\expo{-1}$, so that
\[
|\hat w(\bk)|\;\leqslant\;C''\expo{-N}\;\leqslant\;\expo{}\,C''\,
\expo{-\epsilon|\bk|^{\frac{1}{s}}}\;,
\]
where the second inequality follows from
\[
N\;>\;\left(\frac{|\bk|}{\expo{}\sqrt2R}\right)^{\frac{1}{s}}-1\;.
\]
This proves the first claim with $C'=\expo{}\,C''$. Corollary~\ref{cor:localized} with
$\beta=\sfrac{1}{s}<1$ then shows that the conclusions of Theorem~\ref{theo:fourier-admissible} (i)
hold for every $a'<\epsilon$. Therefore, $w\in\bb W^\star_{\nu,1/s}$ for every
$\nu<\nu_{\rm F}(a',1/s)$. Letting $a'\uparrow\epsilon$ gives the stated range.
\end{proof}

\smallskip

\begin{proof}[Proof of Proposition~\ref{prop:strict}]
Write $w\equiv w_{\bk_0}$, $\gamma=(\bl,r)$, and let $\rr{n}=\ap\am$ act on the cyclotron
factor of \eqref{eq:tensor}, so that $\rr{n}\chi_{\gamma'}=r'\chi_{\gamma'}$. The proof
compares a lower and an upper bound for $\|(\rr{n}-r)\,w\,\chi_\gamma\|$. By Lemma~\ref{lem:tensor}\,(iv) and
$\zeta_{-\bk}=-\zeta_\bk$, $\zeta'_{-\bk}=-\zeta'_\bk$, one gets
\[
w\chi_\gamma\;=\;\frac12\bigl(x'_+\otimes u_++x'_-\otimes u_-\bigr)\;,\qquad
x'_\pm:=\Da(\pm\zeta_0)|r\rangle\;,\quad u_\pm:=\Db(\pm\xi_0)g_\bl\;,
\]
with $\zeta_0:=\zeta_{\bk_0}$, $\xi_0:=\zeta'_{\bk_0}$, $|\zeta_0|=|\xi_0|=\sfrac{\ell|\bk_0|}{\sqrt2}$,
and $\norm{u_\pm}=1$. Set $x_\pm:=(\rr{n}-r\unit)x'_\pm$. From $\Da(\zeta)^*\am\Da(\zeta)=\am+\zeta\unit$
and $\rr{n}|r\rangle=r|r\rangle$ one infers
\[
\Da(\zeta)^*(\rr{n}-r\unit)\Da(\zeta)|r\rangle\;=\;\bigl(\zeta\ap+\overline\zeta\am+|\zeta|^2\bigr)
|r\rangle\;,
\]
and since $\ap|r\rangle$, $\am|r\rangle$ and $|r\rangle$ are mutually orthogonal,
\[
\norm{x_\pm}^2\;=\;|\zeta_0|^2(r+1)+|\zeta_0|^2r+|\zeta_0|^4\;=\;
|\zeta_0|^2(2r+1)+|\zeta_0|^4\;=:\;X_r^2\;,
\]
independently of the sign. A direct computation provides 
\[
\begin{aligned}
\bigl\|(\rr{n}-r\unit)w\chi_\gamma\bigr\|^2\;&=\;\frac14\bigl\|x_+\otimes u_++x_-\otimes u_-\bigr\|^2
\\
&=\;
\frac14\Bigl(\norm{x_+}^2+\norm{x_-}^2
+2\re\bigl(\ip{x_+}{x_-}\ip{u_+}{u_-}\bigr)\Bigr)\\
&\geqslant\;
\frac{X_r^2}{2}\,\bigl(1-|\ip{u_+}{u_-}|\bigr)\;,
\end{aligned}
\]
where the last inequality follows from  $|\ip{x_+}{x_-}|\leqslant X_r^2$.
Finally, $g_\bl$ is a coherent state of the guiding--centre oscillator, so that
$|\ip{u_+}{u_-}|=|\langle0|\Db(2\xi_0)|0\rangle|=\expo{-2|\xi_0|^2}=
\expo{-\ell^2|\bk_0|^2}<1$. Hence
\begin{equation}\label{eq:moment-growth}
\bigl\|(\rr{n}-r)\,w\,\chi_\gamma\bigr\|^2\;\geqslant\;\frac{X_r^2}{2}\Bigl(1-\expo{-\ell^2|\bk_0|^2}\Bigr)
\;\xrightarrow[r\to\infty]{}\;\infty\;
\end{equation}
since $X_r^2\to\infty$.
Assume now, by contradiction,
that $w\in\bb W_{\nu,p}$ for some $\nu>0$ and $0<p\leqslant1$. Since $N_w=W_wG$ by
Lemma~\ref{lem:frame-calculus}\,(ii), and $G$ is energy--diagonal and exponentially
localized in $d$, Lemma~\ref{lem:conv-diagonal} gives $|[N_w]_{\gamma',\gamma}|\leqslant
C\expo{-\eta\,d(\gamma,\gamma')^p}$ for some $C,\eta>0$. Hence the expansion
\eqref{eq:ac_on_fr},
\[
w\chi_\gamma\;=\;\sum_{\gamma'\in\Gamma}[N_w]_{\gamma',\gamma}\,\chi_{\gamma'}\;,
\]
converges absolutely, and so does its image under $\rr{n}-r\unit$. Since $\rr{n}$ is closed one has
\[
(\rr{n}-r\unit)\,w\chi_\gamma\;=\;\sum_{\gamma'\in\Gamma}[N_w]_{\gamma',\gamma}\,(\rr{n}-r\unit)\chi_{\gamma'}
\;=\;\sum_{\gamma'\in\Gamma}[N_w]_{\gamma',\gamma}\,(r'-r)\,\chi_{\gamma'}\;.
\]
By the triangle inequality, $\norm{\chi_{\gamma'}}=1$ and $|r'-r|\leqslant d(\gamma,\gamma')$, one obtains
\[
\bigl\|(\rr{n}-r\unit)\,w\chi_\gamma\bigr\|\;\leqslant\;C\,\sup_{\tilde\gamma\in\Gamma}\left(
\sum_{\gamma'\in\Gamma}d(\tilde\gamma,\gamma')\,\expo{-\eta\,d(\tilde\gamma,\gamma')^p}\right)
\qquad\text{for every }\gamma\in\Gamma\;,
\]
and the right--hand side is finite by the bounded geometry \eqref{eq:vol_boun} of
$(\Gamma,d)$. This contradicts \eqref{eq:moment-growth} as $r\to\infty$.
This proves that 
$w\notin\bb W_{\nu,p}$
for any $\nu>0$ and $0<p\leqslant1$.
The last part of the claim then follows from Corollary~\ref{cor:bandlimited}, as explained
in the discussion preceding the proposition.
\end{proof}
\smallskip

\begin{proof}[Proof of Lemma~\ref{lem:phase-space-CT0}]
Let $\gamma=(\bl,r)$, $\gamma'=(\bl',r')$, and set $u:=|\sqrt{2r'}-\sqrt{2r}|$ and
$s:=\sfrac{|\bl-\bl'|}{\ell}$, so that $d_\star(\gamma,\gamma')=\ell^{-1}|\bl-\bl'|_1+u$. The two terms of $\rr d_\gamma$ act on different factors of
\eqref{eq:tensor} and commute, hence
\[
\expo{-\lambda \rr d_\gamma}\;=\;\expo{-\lambda|\sqrt{2\rr{n}}-\sqrt{2r}\unit|}\otimes
\expo{-\lambda\sqrt{2\rr{m}_\bl}}\;.
\]
Since $\chi_{\gamma'}=|r'\rangle\otimes g_{\bl'}$ and $\rr{n}|r'\rangle=r'|r'\rangle$, one gets
\begin{equation}\label{eq:CT-factor}
\bigl\|\expo{-\lambda \rr d_\gamma}\chi_{\gamma'}\bigr\|\;=\;\expo{-\lambda u}\,
\bigl\|\expo{-\lambda\sqrt{2\rr{m}_\bl}}\,g_{\bl'}\bigr\|\;.
\end{equation}
From $\rr{m}_\bl=t_\bl \rr{m}t_\bl^*$
one gets
\[
\expo{-\lambda\sqrt{2\rr{m}_\bl}}\;=\;t_\bl\expo{-\lambda\sqrt{2\rr{m}}}t_\bl^*\;.
\]
 By the Weyl relations
and Lemma~\ref{lem:tensor} (i), one infers that $t_\bl^*g_{\bl'}=t_\bl^*t_{\bl'}g_0$ coincides, up to a
phase, with the coherent state $|\alpha\rangle:=\Db(\alpha)|0\rangle$ with
$|\alpha|=\sfrac{|\bl-\bl'|}{(\sqrt2\ell)}=\sfrac{s}{\sqrt2}$. Since $t_\bl$ is unitary, one obtains
\[
\left\|\expo{-\lambda\sqrt{2\rr{m}_\bl}}\,g_{\bl'}\right\|^2\;=\;
\left\|\expo{-\lambda\sqrt{2\rr{m}}}|\alpha\rangle\right\|^2\;=\;
\sum_{m\in\N_0}p_m\,\expo{-2\lambda\sqrt{2m}}\;,
\]
with
\[
p_m\;:=\;|\langle m|\alpha\rangle|^2\;=\;\expo{-\varpi}\frac{\varpi^m}{m!}\;,\qquad \varpi\;:=\;|\alpha|^2=\frac{s^2}{2}\;.
\]
Split the sum at $\sfrac{\varpi}{4}=\sfrac{s^2}{8}$. For $m\geqslant \sfrac{s^2}{8}$ one
has $\sqrt{2m}\geqslant \sfrac{s}{2}$, so these terms contribute at most $\expo{-\lambda s}$,
since $\sum_{m\in\N_0}p_m=1$. For the remaining terms we use $\expo{-2\lambda\sqrt{2m}}\leqslant1$
and the following elementary bound, valid for $0<a<1$ and $t>0$:
\[
\sum_{m<a\varpi}p_m\;\leqslant\;\sum_{m\in\N_0}p_m\,\expo{t(a\varpi-m)}\;=\;
\expo{ta\varpi}\,\expo{-\varpi}\sum_{m\in\N_0}\frac{(\varpi\expo{-t})^m}{m!}\;=\;
\expo{ta\varpi+\varpi(\expo{-t}-1)}\;.
\]
In the first inequality  we inserted the factor $\expo{t(a\varpi-m)}$, which is $\geqslant1$ for $m<a\varpi$ and
positive otherwise. The choice $t=\log a^{-1}$ gives
$\sum_{m<a\varpi}p_m\leqslant\expo{-\varpi(1-a+a\log a)}$. With $a=\frac14$ this is
$\expo{-c_0s^2}$, where $c_0:=\sfrac38-\sfrac18\log4>\sfrac15$. Hence
\[
\left\|\expo{-\lambda\sqrt{2\rr{m}}}|\alpha\rangle\right\|^2\;\leqslant\;\expo{-c_0s^2}+
\expo{-\lambda s}\;,
\]
which yields
\[
\left\|\expo{-\lambda\sqrt{2\rr{m}}}|\alpha\rangle\right\|\;\leqslant\;\expo{-\frac{c_0}{2}s^2}+
\expo{-\frac{\lambda}{2}s}\;=\;\left(1+\expo{\frac\lambda2s-\frac{c_0}{2}s^2}\right)\,\expo{-\frac{\lambda}{2}s}\;.
\]
Finally, since $(\sfrac\lambda2)s-(\sfrac{c_0}{2})s^2\leqslant\sfrac{\lambda^2}{8c_0}\leqslant\lambda^2$
for every $s\geqslant0$, one obtains
\begin{equation}\label{eq:CT-gc}
\left\|\expo{-\lambda\sqrt{2\rr{m}_\bl}}\,g_{\bl'}\right\|\;\leqslant\;e_\lambda
\,\expo{-\frac{\lambda}{2}s}\;.
\end{equation}
Since $|\bl-\bl'|\geqslant\sfrac{|\bl-\bl'|_1}{\sqrt2}$, one has
$(\sfrac\lambda2)s\geqslant(\sfrac{\lambda}{2\sqrt2})\,\ell^{-1}|\bl-\bl'|_1$. Moreover
$\lambda u\geqslant(\sfrac{\lambda}{2\sqrt2})u$. Inserting these bounds and \eqref{eq:CT-gc}
into \eqref{eq:CT-factor} gives
\[
\left\|\expo{-\lambda \rr d_\gamma}\chi_{\gamma'}\right\|\;\leqslant\;e_\lambda
\,\expo{-\frac{\lambda}{2\sqrt2}\bigl(\frac{|\bl-\bl'|_1}{\ell}+u\bigr)}\;=\;
e_\lambda\,\expo{-\frac{\lambda}{2\sqrt2}\,d_\star(\gamma,\gamma')}\;.
\]
The last statement of the lemma follows from \eqref{eq:trunc-conv}, since
$\norm{\chi_{\gamma'}}=1$.
\end{proof}

\smallskip

\begin{proof}[Proof of Corollary~\ref{cor:CT-planewave}]
By Lemma~\ref{lem:tensor}\,(iv), $\expo{\ii\bk\cdot\bx}=\Da\otimes\Db$ with
$\Da:=\Da(\zeta_\bk)$, $\Db:=\Db(\zeta'_\bk)$ and $|\zeta_\bk|=|\zeta'_\bk|=\sfrac{\ell|\bk|}{\sqrt2}$.
Moreover $\rr d^{(n)}_\gamma=\rr d_1\otimes\unit+\unit\otimes \rr d_2$, with
\[
\rr d_1\;:=\;\min\left\{|\sqrt{2\rr{n}}-\sqrt{2r}|,n\unit\right\}\;,\quad
\rr d_2\;:=\;t_\bl\,\widetilde{\rr d}_2\,t_\bl^*\;,\quad
\widetilde{\rr d}_2\;:=\;\min\left\{\sqrt{2\bp\bmm},n\unit\right\}\;,
\]
so that $\expo{\pm\lambda \rr d^{(n)}_\gamma}=\expo{\pm\lambda \rr d_1}\otimes\expo{\pm\lambda \rr d_2}$
and
\[
\expo{\lambda \rr d^{(n)}_\gamma}\expo{\ii\bk\cdot\bx}\expo{-\lambda \rr d^{(n)}_\gamma}\;=\;
\rr k_1\otimes \rr k_2\;,\qquad 
\]
with
\[
\rr k_1:=\expo{\lambda \rr d_1}\Da\expo{-\lambda \rr d_1}\;,\qquad
\rr k_2:=\expo{\lambda \rr d_2}\Db\expo{-\lambda \rr d_2}\;.
\]
Both $\rr d_1$ and $\widetilde{\rr d}_2$ are diagonal in the number basis of the respective
oscillator and satisfy \eqref{eq:increments}, since $x\mapsto\min\{|x-c|,n\}$ is
$1$--Lipschitz for every $c\geqslant0$ and the increments of $m\mapsto\sqrt{2m}$ are the
$\theta_m$. Hence
Lemma~\ref{lem:displacement-radial} gives
\[
\norm{\rr k_1-\Da}\;\leqslant\;\expo{\kappa(|\lambda|)|\zeta_\bk|}-1\;.
\]
 For the second factor,
by the Weyl relations $t_\bl^*\Db t_\bl=c\,\Db$ with $|c|=1$, so that
\[
\rr k_2-\Db\;=\;c\,t_\bl\left(\expo{\lambda\widetilde{\rr d}_2}\Db\expo{-\lambda\widetilde{\rr d}_2}-\Db\right)
t_\bl^*\;,
\]  and Lemma~\ref{lem:displacement-radial}, applied to the guiding--centre
oscillator, gives 
\[
\norm{\rr k_2-\Db}\;\leqslant\;\expo{\kappa(|\lambda|)|\zeta'_\bk|}-1\;,
\]
 hence also
$\norm{\rr k_2}\leqslant\expo{\kappa(|\lambda|)|\zeta'_\bk|}$. Writing
\[
\rr k_1\otimes \rr k_2-\Da\otimes\Db\;=\;(\rr k_1-\Da)\otimes \rr k_2+\Da\otimes(\rr k_2-\Db)
\] and using
$\norm{\Da}=1$, one gets
\[
\bigl\|\rr k_1\otimes \rr k_2-\Da\otimes\Db\bigr\|\;\leqslant\;
\bigl(\expo{\kappa|\zeta_\bk|}-1\bigr)\expo{\kappa|\zeta'_\bk|}+\expo{\kappa|\zeta'_\bk|}-1
\;=\;\expo{\kappa(|\zeta_\bk|+|\zeta'_\bk|)}-1\;,
\]
with $\kappa=\kappa(|\lambda|)$. Since $|\zeta_\bk|+|\zeta'_\bk|=\sqrt2\ell|\bk|$, this is
\eqref{eq:CT-planewave}.
\end{proof}

\smallskip

\begin{proof}[Proof of Proposition~\ref{prop:conj-potential}]
By \eqref{eq:FS},
\[
\rr v^{(n)}_{\gamma,\lambda}=\int_{\R^2}\dd m_w(\bk)\;\bigl(\expo{\lambda \rr d^{(n)}_\gamma}\expo{\ii\bk\cdot\bx}
\expo{-\lambda \rr d^{(n)}_\gamma}-\expo{\ii\bk\cdot\bx}\bigr)\,,
\]
 the integral
converging in norm. Therefore, Corollary~\ref{cor:CT-planewave} gives
$\norm{\rr v^{(n)}_{\gamma,\lambda}}\leqslant\nu_w(\lambda)$. Next, since
$\expo{\lambda \rr d^{(n)}_\gamma}\chi_\gamma=\chi_\gamma$ and $\rr d^{(n)}_\gamma$ is
self--adjoint,
\[
\begin{aligned}
[w]^\circ_{\gamma',\gamma}\;&=\;\left\langle{\chi_{\gamma'}},{\expo{-\lambda \rr d^{(n)}_\gamma}
\bigl(w+\rr v^{(n)}_{\gamma,\lambda}\bigr)\expo{\lambda \rr d^{(n)}_\gamma}\chi_\gamma}\right\rangle\\
&=\;
\left\langle{\expo{-\lambda \rr d^{(n)}_\gamma}\chi_{\gamma'}},{\bigl(w+\rr v^{(n)}_{\gamma,\lambda}\bigr)
\chi_\gamma}\right\rangle\;,
\end{aligned}
\]
whence
$|[w]^\circ_{\gamma',\gamma}|\leqslant\bigl(\norm{w}+\nu_w(\lambda)\bigr)
\norm{\expo{-\lambda \rr d^{(n)}_\gamma}\chi_{\gamma'}}$. Letting $n\to\infty$ by
\eqref{eq:trunc-conv} and applying Lemma~\ref{lem:phase-space-CT0} gives
\eqref{eq:CT-admissible}.
\end{proof}

\subsection{From Section \ref{sec:background}}\label{ap:proof_S3}

\begin{proof}[Proof of Lemma~\ref{lem:hopping-decay-new}]
Since $S^{-1}=\unit\otimes S_{\rm gc}^{-1}$ acts on the guiding--centre factor only,
$S^{-1}\chi_{\gamma'}$ lies in $\s D(h_B)$ and
$h_{B,\mu}S^{-1}\chi_{\gamma'}=(\epsilon_{r'}-\mu)S^{-1}\chi_{\gamma'}$. Hence
\[
W_{h_{B,\mu}}\;=\;\Dd^*S^{-1}h_{B,\mu}S^{-1}\Dd\;=\;\Dd^*S^{-2}\Dd\;
{\rm diag}(\epsilon_{r'}-\mu)\;.
\]
By Lemma~\ref{lem:frame-calculus}, $\Dd^*S^{-1}=G^+\Dd^*$ and $\Dd^*S^{-1}\Dd=P_G$, so that
$\Dd^*S^{-2}\Dd=G^+P_G=G^+$. Since $G^+$ is energy--diagonal, this gives the first term
of \eqref{eq:hopping-exact}. The second is $\varsigma W_w$ by linearity.
For \eqref{eq:hopping-new}, the first term is bounded by Lemma~\ref{lem:G-plus-loc}: on
the blocks $r=r'$ the radial parts of $d$ and $d_\star$ both vanish, so that
$d(\gamma,\gamma')=d_\star(\gamma,\gamma')$ there. The second term is bounded by the
definition \eqref{eq:W-assumption-star} of $\norm{w}_{\bb W^{\star}_{\nu,p}}$.
\end{proof}

\smallskip

\begin{proof}[Proof of Lemma~\ref{lem:dGamma-local}]
Since $a_\gamma=a(\chi_\gamma)$, the definition of $\dGamma$ and the expression of
$h_\Lambda$ give
\[
\dGamma(h_\Lambda)\;=\;\sum_{\gamma,\gamma'\in\Lambda}h(\gamma,\gamma')\,
\dGamma\bigl(\ketbra{\chi_\gamma}{\chi_{\gamma'}}\bigr)\;=\;
\sum_{\gamma,\gamma'\in\Lambda}h(\gamma,\gamma')\,a^*_\gamma a_{\gamma'}\;=\;H^\Lambda\;.
\]
For the dynamics, let $k$ be a finite--rank self--adjoint operator, so that $\dGamma(k)$
is bounded and self--adjoint. For $\phi,\psi,\eta\in\HH$ the {\rm CAR} give
\[
\begin{aligned}
\bigl[a^*(\phi)a(\psi),a^*(\eta)\bigr]\;&=\;a^*(\phi)\{a(\psi),a^*(\eta)\}-
\{a^*(\phi),a^*(\eta)\}\,a(\psi)\\
&=\;\ip{\psi}{\eta}\,a^*(\phi)\;,
\end{aligned}
\]
that is, $[\dGamma(\ketbra{\phi}{\psi}),a^*(\eta)]=a^*(\ketbra{\phi}{\psi}\eta)$, and by
linearity $[\dGamma(k),a^*(\eta)]=a^*(k\eta)$. Set
$F(t):=\expo{\ii t\dGamma(k)}\,a^*\bigl(\expo{-\ii tk}\eta\bigr)\,\expo{-\ii t\dGamma(k)}$.
All operators involved are bounded and $\eta\mapsto a^*(\eta)$ is linear and isometric, so
$F$ is norm differentiable, with
\[
F'(t)\;=\;\expo{\ii t\dGamma(k)}\Bigl(\ii\bigl[\dGamma(k),a^*(\expo{-\ii tk}\eta)\bigr]
-\ii\,a^*\bigl(k\expo{-\ii tk}\eta\bigr)\Bigr)\expo{-\ii t\dGamma(k)}\;=\;0\;.
\]
Hence $F(t)=F(0)=a^*(\eta)$, which implies
\[
\expo{\ii t\dGamma(k)}a^*(\eta)\expo{-\ii t\dGamma(k)}\;=\;a^*(\expo{\ii tk}\eta)\;.
\]
With
$k=h_\Lambda$ this gives $\tau^\Lambda_t(a^*(\phi))=a^*(\expo{\ii th_\Lambda}\phi)$, and
taking adjoints, $\tau^\Lambda_t(a(\phi))=a(\expo{\ii th_\Lambda}\phi)$.
\end{proof}

\smallskip

\begin{proof}[Proof of Proposition~\ref{prop:Phi-w}]
By \eqref{eq:vol_boun} a ball of radius $\rho$ in $(\Gamma,d)$ contains at most
$\kappa_B(1+2\rho)^3$ points. Grouping the $\gamma'$ according to $n\leqslant
d(\gamma,\gamma')<n+1$, $n\in\N_0$, gives $M_{\nu,p}\leqslant\kappa_B\sum_{n}(3+2n)^3\expo{-\nu n^p}
<\infty$, uniformly in $\gamma$. The bound on the norm then follows from \eqref{eq:bound_norm}.
\end{proof}

\smallskip
\begin{proof}[Proof of Proposition~\ref{prop:Phi-w-2}]
By the bound on the single--site sums established above, applied with $\phi=\phi_\star$,
\[
\sum_{X\ni\gamma}\norm{\Phi_w(X)}\;\leqslant\;2\,\norm{w}_{\bb W^\star_{\nu,p}}
\sum_{\gamma'\in\Gamma}\xi_{\nu,p}\bigl(d_\star(\gamma,\gamma')\bigr)\;,
\]
so it suffices to bound the last sum. Let $\gamma=(\bl,r)$ and, for $n\in\N_0$, let
$A_n:=\{\gamma'\,|\,n\leqslant d_\star(\gamma,\gamma')<n+1\}$. These shells cover $\Gamma$, and
$A_n$ is contained in the ball of radius $n+1$ around $\gamma$, so Lemma~\ref{lem:star-volume} gives
\[
\begin{aligned}
|A_n|\;&\leqslant\;c_{\s L}\,(2+n)^3\Bigl(1+2\sqrt{2r}+\frac{n+1}{2}\Bigr)\\
&\leqslant\;
c_{\s L}\,\bigl(1+2\sqrt{2r}\bigr)\,(2+n)^3\Bigl(1+\frac{n+1}{2}\Bigr)\;,
\end{aligned}
\]
where we used $a+b\leqslant a(1+b)$ for $a\geqslant1$, $b\geqslant0$. Since $\xi_{\nu,p}$ is
non--increasing, $\xi_{\nu,p}(d_\star(\gamma,\gamma'))\leqslant\expo{-\nu n^p}$ for $\gamma'\in A_n$.
Hence
\[
\sum_{\gamma'\in\Gamma}\xi_{\nu,p}\bigl(d_\star(\gamma,\gamma')\bigr)\;\leqslant\;
\sum_{n\in\N_0}|A_n|\,\expo{-\nu n^p}\;\leqslant\;c_{\s L}\,\bigl(1+2\sqrt{2r}\bigr)\,S_{\nu,p}\;,
\]
where
\[
S_{\nu,p}\;:=\;\sum_{n\in\N_0}(2+n)^3\Bigl(1+\frac{n+1}{2}\Bigr)\expo{-\nu n^p}\;.
\]
One has $S_{\nu,p}<\infty$ since $p>0$, so that the stretched exponential beats every polynomial.
Finally, $1+2\sqrt{2r}\leqslant3(1+r)^{\sfrac12}$: after squaring, this reduces to
$4\sqrt2\sqrt r\leqslant8+r$, which holds by the arithmetic--geometric mean inequality. The claim follows with
$C_{\nu,p}:=6\,c_{\s L}\,S_{\nu,p}$, which depends only on $\nu$, $p$ and $\s L$.
\end{proof}

\smallskip

\begin{proof}[Proof of Theorem~\ref{theo:core-perturbed}]
Let us start with item (i).
Since $\varsigma w$ is bounded, $\s D(h_\varsigma)=\s D(h_B)$.
 Let $\rr P$ be the $\ast$--algebra
generated by $\{a(\phi)\,|\,\phi\in\s D(h_B)\}$. It is dense in $\rr A$, since
$\s D(h_B)$ is dense in $\HH$ and $\norm{a(\psi)}=\norm\psi$, and it is invariant under
$\tau^\varsigma$, since $\expo{\ii th_\varsigma}\s D(h_\varsigma)=\s D(h_\varsigma)$.
 For
$\phi\in\s D(h_B)$ the map $t\mapsto\tau^\varsigma_t(a(\phi))=a(\expo{\ii th_\varsigma}\phi)$
is norm differentiable, and its derivative at $t=0$ is $a(\ii h_\varsigma\phi)=-\ii\,a(h_\varsigma\phi)$.
Since $\tau^\varsigma_t=\expo{\ii t\n L_\varsigma}$, this means
$a(\phi)\in\rr D(\n L_\varsigma)$ and $\n L_\varsigma(a(\phi))=-a(h_\varsigma\phi)$, as claimed.  As $\n L_\varsigma$ is a $\ast$--derivation on its domain,
$\rr P\subset\rr D(\n L_\varsigma)$. A dense subspace of the domain of the generator of a
strongly continuous group, invariant under the group, is a core
\cite[Cor.~3.1.7]{Bratteli-Robinson-1}. Therefore, $\rr P$ is a core for $\n L_\varsigma$.
 Since $\chi_\gamma\in\s D(h_B)$, one has
$\rr A_{\rm loc}\subset\rr P\subset\rr D(\n L_\varsigma)$. Since $\rr P$ is a core, it suffices to show
that the closure of $\rr A_{\rm loc}$ in the graph norm of $\n L_\varsigma$ contains
$\rr P$. Because $h_{B,\mu}\chi_\gamma=(\epsilon_r-\mu)\chi_\gamma$ and
$h_{B,\mu}S^{-1}\chi_\gamma=(\epsilon_r-\mu)S^{-1}\chi_\gamma$, one has
\[
h_{B,\mu}\imath_\Lambda\phi\;=\;\sum_{\gamma\in\Lambda}(\epsilon_r-\mu)\,\chi_\gamma\,
\ip{S^{-1}\chi_\gamma}{\phi}\;=\;\sum_{\gamma\in\Lambda}\chi_\gamma\,
\ip{S^{-1}\chi_\gamma}{h_{B,\mu}\phi}\;=\;\imath_\Lambda h_{B,\mu}\phi\;,
\]
for every $\phi\in\s D(h_B)$.
In the same way $h_{B,\mu}\imath_\Lambda^{*}\phi=\imath_\Lambda^{*} h_{B,\mu}\phi$. Now let
$\phi\in\s D(h_B)$. Then $\imath_\Lambda\phi\in\HH_\Lambda$, so
$a(\imath_\Lambda\phi)\in\rr A_{\rm loc}$, and
$\norm{a(\imath_\Lambda\phi)-a(\phi)}=\norm{(\imath_\Lambda-\unit)\phi}\to0$ as
$\Lambda\nearrow\Gamma$ \cite[Lem.~2.5]{DeNittis-AQL}. By the formula for $\n L_\varsigma$ and the intertwining above,
\[
\begin{aligned}
\bigl\|\n L_\varsigma\bigl(a(\imath_\Lambda\phi)\bigr)-\n L_\varsigma\bigl(a(\phi)\bigr)\bigr\|
\;&=\;\bigl\|h_\varsigma(\imath_\Lambda-\unit)\phi\bigr\|\\
&\leqslant\;
\bigl\|(\imath_\Lambda-\unit)h_{B,\mu}\phi\bigr\|+|\varsigma|\,\norm{w}\,
\bigl\|(\imath_\Lambda-\unit)\phi\bigr\|\;\longrightarrow\;0\;.
\end{aligned}
\]
Thus every generator $a(\phi)$ of $\rr P$ is a graph--norm limit of elements of
$\rr A_{\rm loc}$. If $A_n\to A$ and $B_n\to B$ in graph norm, then
$\n L_\varsigma(A_nB_n)=\n L_\varsigma(A_n)B_n+A_n\n L_\varsigma(B_n)\to\n L_\varsigma(AB)$,
and similarly for adjoints and linear combinations. Hence the graph--norm closure of
$\rr A_{\rm loc}$ contains $\rr P$, and $\rr A_{\rm loc}$ is a core for $\n L_\varsigma$.
For items (ii) and (iii)
observe that the vectors $\chi_\gamma$ and
$S^{-1}\chi_\gamma=|r\rangle\otimes S_{\rm gc}^{-1}g_\bl$ belong to
$\s D(h_B)=\s D(h_\varsigma)$, so $h_\varsigma$ is magnetically compatible. By the
intertwining property proved above one has
$h_{B,\mu}(\imath_\Lambda^{*}-\unit)\chi_\gamma=(\epsilon_r-\mu)(\imath_\Lambda^{*}-\unit)\chi_\gamma$,
hence
\[
\bigl\|h_\varsigma(\imath_\Lambda^{*}-\unit)\chi_\gamma\bigr\|\;\leqslant\;
\bigl(|\epsilon_r-\mu|+|\varsigma|\,\norm{w}\bigr)\,
\bigl\|(\imath_\Lambda^{*}-\unit)\chi_\gamma\bigr\|\;\longrightarrow\;0\;,
\]
since $\imath_\Lambda^{*}\to\unit$ strongly \cite[Lem.~2.5]{DeNittis-AQL}. This is
\eqref{eq:hip_conv} for $h_\varsigma$. Since, moreover, $\rr A_{\rm loc}$ is a core for
$\n L_\varsigma$ by (i), Proposition~\ref{lem:cardine-gen} applies, the local Hamiltonians
$H^\Lambda_\varsigma$ being those of \eqref{eq:hopp_coef} by Lemma~\ref{lem:dGamma-local}. As a consequence, the family
$\{H^\Lambda_\varsigma\}_{\Lambda\in\s P_f(\Gamma)}$ is a $0$--chain realizing
$\n L_\varsigma$ on $\rr A_{\rm loc}$. 
Moreover,
$\tau^{\varsigma,\Lambda}_t(A)\to\tau^\varsigma_t(A)$ in norm for every $A\in\rr A$,
uniformly for $t$ in compact intervals.
\end{proof}

\smallskip

\begin{proof}[Proof of Lemma~\ref{lem:tilde-w}]
Recall that $\s D(h_\varsigma)=\s D(h_B)$, since $\varsigma w$ is bounded. Moreover, 
$s\mapsto\widetilde w_s$ is strongly continuous with $\norm{\widetilde w_s}=\norm w$,
being the conjugation of $w$ by a strongly continuous unitary group.
 Clearly $\rr u_t$ is unitary, $\rr u_0=\unit$,
and $t\mapsto\rr u_t$ is strongly continuous. Let $\phi\in\s D(h_B)$. Then
$\psi(t):=\expo{\ii th_\varsigma}\phi\in\s D(h_B)$ is differentiable with
$\psi'(t)=\ii h_\varsigma\psi(t)$, and since $\s D(h_{B,\mu})=\s D(h_B)$ the product rule
gives
\[
\begin{aligned}
\frac{\dd}{\dd t}\,\rr u_t\phi\;&=\;\expo{-\ii th_{B,\mu}}\bigl(-\ii h_{B,\mu}\psi(t)+
\ii h_\varsigma\psi(t)\bigr)\\
&=\;\ii\varsigma\,\expo{-\ii th_{B,\mu}}\,w\,
\expo{\ii th_{B,\mu}}\,\rr u_t\phi\;=\;\ii\varsigma\,\widetilde w_t\,\rr u_t\phi\;.
\end{aligned}
\]
Let $\{\rr u'_t\}_{t\in\R}$ be a strongly continuous family of unitaries
with $\rr u'_0=\unit$ satisfying the same equation on $\s D(h_B)$. For
$\phi,\psi\in\s D(h_B)$, since $\widetilde w_t$ is self--adjoint,
\[
\frac{\dd}{\dd t}\ip{\rr u_t\psi}{\rr u'_t\phi}\;=\;
-\ii\varsigma\ip{\widetilde w_t\rr u_t\psi}{\rr u'_t\phi}+
\ii\varsigma\ip{\rr u_t\psi}{\widetilde w_t\rr u'_t\phi}\;=\;0\;,
\]
so that $\ip{\psi}{\rr u_t^*\rr u'_t\phi}=\ip{\psi}{\phi}$ for all $t$. By density,
$\rr u_t^*\rr u'_t=\unit$, i.e.\ $\rr u'_t=\rr u_t$.
For $\phi\in\HH$, the equality
$\expo{\ii th_\varsigma}=\expo{\ii th_{B,\mu}}\rr u_t$ gives
\[
\begin{aligned}
\tau^\varsigma_t\bigl(a(\phi)\bigr)\;&=\;a\bigl(\expo{\ii th_\varsigma}\phi\bigr)\;=\;
a\bigl(\expo{\ii th_{B,\mu}}\rr u_t\phi\bigr)\\
&=\;
\tau_{B,\mu,t}\bigl(a(\rr u_t\phi)\bigr)\;=\;\tau_{B,\mu,t}\bigl(\alpha_t(a(\phi))\bigr)\;.
\end{aligned}
\]
Since both sides are $\ast$--automorphisms of $\rr A$ agreeing on the generators, one concludes
$\tau^\varsigma_t=\tau_{B,\mu,t}\circ\alpha_t$.
\end{proof}

\smallskip

\begin{proof}[Proof of Theorem~\ref{thm:floquet}]
For item (i) recall that $\expo{\ii Th_{B,\mu}}=c\,\unit$ with $c:=-\expo{-\ii\mu T}$. Therefore, one has
$\rr u_{t+T}=\expo{-\ii th_{B,\mu}}\,c^{-1}\expo{\ii th_\varsigma}\expo{\ii Th_\varsigma}
=\rr u_t\,\rr u_T$. Hence $\rr u_{nT}=\rr u_T^n$ and $\expo{\ii nTh_\varsigma}=c^n\,\rr u_T^n$.
The Bogoliubov automorphism of the scalar $c$ is $\tau_{B,\mu,T}=\sigma\circ\vartheta_{-\mu T}$
\cite[Prop.~4.10]{DeNittis-free}. It commutes with every Bogoliubov automorphism, and
$\sigma$ commutes with $\vartheta$. This gives the formula for $\tau^\varsigma_{nT}$.
For item (ii), we first write the equation of Lemma~\ref{lem:tilde-w} in integral form.
For $\phi\in\s D(h_B)$, integrating
 over $[0,t]$ gives
\begin{equation}\label{eq:U-integral}
\rr u_t\phi\;=\;\phi+\ii\varsigma\int_0^t\dd s\;\widetilde w_s\,\rr u_s\phi\;.
\end{equation}
Since both sides are bounded in $\phi$, uniformly for $t$ in compact sets,
\eqref{eq:U-integral} extends to every $\phi\in\HH$ by density. The integrals are
understood in the strong sense, the integrand being strongly continuous and bounded by
$\norm w\norm\phi$. Inserting \eqref{eq:U-integral} with $t=s$ into the integrand of
\eqref{eq:U-integral} with $t=T$, i.e.\ iterating once, one gets
\[
\rr u_T\;=\;\unit+\ii\varsigma\int_0^T\dd s\;\widetilde w_s\,+(\ii\varsigma)^2
\int_0^T\dd s\;\widetilde w_s\left(\int_0^s\dd u\;\widetilde w_u\,\rr u_u\right)\;,
\]
that is,
\[
\rr u_T-\unit-\ii\varsigma\int_0^T\widetilde w_s\,\dd s\;=\;-\varsigma^2\int_0^T\!\!\int_0^s\dd u\,\dd s\;
\widetilde w_s\widetilde w_u\,\rr u_u\;.
\]
Since $\norm{\widetilde w_s}=\norm{\widetilde w_u}=\norm w$ and $\rr u_u$ is unitary, the
integrand has norm at most $\norm w^2$, and the integration domain
$\{0\leqslant u\leqslant s\leqslant T\}$ has area $\sfrac{T^2}{2}$. Hence the right--hand side has
norm at most $(\sfrac12)\varsigma^2T^2\norm w^2$.
 By its very definition
$\int_0^T\dd s\;\widetilde w_s=T\langle w\rangle$ with $\norm{\langle w\rangle}\leqslant\norm w$,
so that also
$\norm{\expo{\ii\varsigma T\langle w\rangle}-\unit-\ii\varsigma T\langle w\rangle}\leqslant(\sfrac12)\varsigma^2T^2\norm w^2$.
The two bounds give the first claim. For the second,
$\norm{\rr u_T^n-\rr f^n}\leqslant|n|\,\norm{\rr u_T-\rr f}$ for unitaries $\rr u_T$ and
$\rr f:=\expo{\ii\varsigma T\langle w\rangle}$
by a standard telescoping identity. 
Finally, by (i) and since $\sigma\circ\vartheta_{-\mu T}$ commutes with Bogoliubov
automorphisms, one has
\[
\begin{aligned}
\tau^\varsigma_{nT}\bigl(a(\phi)\bigr)\;&=\;(\sigma\circ\vartheta_{-\mu T})^n
\bigl(a(\rr u_T^n\phi)\bigr)\;,\\
\bigl(\sigma\circ\vartheta_{-\mu T}\circ\bar\alpha\bigr)^n\bigl(a(\phi)\bigr)\;&=\;
(\sigma\circ\vartheta_{-\mu T})^n\bigl(a(\rr f^n\phi)\bigr)\;.
\end{aligned}
\]
As $(\sigma\circ\vartheta_{-\mu T})^n$ is isometric and $\norm{a(\psi)}=\norm\psi$, the
norm of the difference is
$\norm{(\rr u_T^n-\rr f^n)\phi}\leqslant|n|\,\norm{\rr u_T-\rr f}\,\norm\phi\leqslant
|n|\,\varsigma^2T^2\norm w^2\norm\phi$, which is the estimate.
\end{proof}

\smallskip

\begin{proof}[Proof of Theorem~\ref{thm:light-cone}]
Let us start with item (i). Fix $\gamma\in\Gamma$ and $n\in\N$, and write $\rr d:=\rr d^{(n)}_\gamma$ and
$\rr v:=\rr v^{(n)}_{\gamma,\lambda}$
with the notation of Definition \ref{def:X-gamma}
and Proposition \ref{prop:conj-potential}, respectively.
 The operator $\rr d$ is bounded and self--adjoint and commutes
with $h_{B,\mu}$, so $\expo{\pm\lambda \rr d}$ are bounded, mutually inverse, and map
$\s D(h_B)$ onto itself. Consequently $t\mapsto\expo{\lambda \rr d}\expo{\ii th_\varsigma}
\expo{-\lambda \rr d}$ is a $C_0$--group, and its generator is
$\ii\,\expo{\lambda \rr d}h_\varsigma\expo{-\lambda \rr d}$ on $\s D(h_B)$. Since $\rr d$ commutes with
$h_{B,\mu}$,
\[
\expo{\lambda \rr d}h_\varsigma\expo{-\lambda \rr d}\;=\;h_{B,\mu}+\varsigma\,\expo{\lambda \rr d}w
\expo{-\lambda \rr d}\;=\;h_\varsigma+\varsigma \rr v\;,
\]
a bounded perturbation of the self--adjoint operator $h_\varsigma$. By
\cite[Thm.~III.1.3]{Engel-Nagel} and Proposition~\ref{prop:conj-potential},
\[
\bigl\|\expo{\lambda \rr d}\expo{\ii th_\varsigma}\expo{-\lambda \rr d}\bigr\|\;\leqslant\;
\expo{|\varsigma||t|\norm{\rr v}}\;\leqslant\;\expo{|\varsigma||t|\nu_w(\lambda)}\;.
\]
Since $\expo{-\lambda \rr d}\chi_\gamma=\chi_\gamma$ and $\rr d$ is self--adjoint,
\[
\ip{\chi_{\gamma'}}{\expo{\ii th_\varsigma}\chi_\gamma}\;=\;
\ip{\expo{-\lambda \rr d}\chi_{\gamma'}}{\expo{\lambda \rr d}\expo{\ii th_\varsigma}\expo{-\lambda \rr d}
\chi_\gamma}\;,
\]
and hence
$|\ip{\chi_{\gamma'}}{\expo{\ii th_\varsigma}\chi_\gamma}|\leqslant
\norm{\expo{-\lambda \rr d^{(n)}_\gamma}\chi_{\gamma'}}\,\expo{|\varsigma||t|\nu_w(\lambda)}$.
Letting $n\to\infty$ by \eqref{eq:trunc-conv} and using \eqref{eq:CT-frame}, one gets
\[
\begin{aligned}
\bigl|\ip{\chi_{\gamma'}}{\expo{\ii th_\varsigma}\chi_\gamma}\bigr|\;&\leqslant\;
e_\lambda\,\expo{-\frac{\lambda}{2\sqrt2}d_\star(\gamma,\gamma')
+|\varsigma|\nu_w(\lambda)|t|}\\
&=\;e_\lambda\,
\expo{-\frac{\lambda}{2\sqrt2}\left(d_\star(\gamma,\gamma')-v_\lambda|t|\right)}\;,
\end{aligned}
\]
by the definition \eqref{eq:velocity} of $v_\lambda$. Since the left--hand side is also
at most $1\leqslant e_\lambda$, the positive part may be inserted in the exponent.
Now item
(ii).  By \eqref{eq:dual-expansion},
$S^{-1}\chi_{\gamma'}=\sum_{\delta\in\Gamma}[G^+]_{\delta,\gamma'}\chi_\delta$, the sum running over
the sites $\delta=(\bl'',r')$ in the Landau level of $\gamma'=(\bl',r')$, since $G^+$ is
energy--diagonal. For such $\delta$ one has
$d(\delta,\gamma')=d_\star(\delta,\gamma')=z_\delta:=\sfrac{|\bl''-\bl'|_1}{\ell}$. Therefore, the definition of $u_t(\gamma',\gamma)$ along with
Lemma~\ref{lem:G-plus-loc} gives
\[
\bigl|u_t(\gamma',\gamma)\bigr|\;\leqslant\;C_\ast\sum_{\delta\in\Gamma}\expo{-\nu_\ast z_\delta}\,
\bigl|\ip{\chi_\delta}{\expo{\ii th_\varsigma}\chi_\gamma}\bigr|\;.
\]
Since $\eta\leqslant\sfrac{\lambda}{2\sqrt2}$, item (i) gives
$|\ip{\chi_\delta}{\expo{\ii th_\varsigma}\chi_\gamma}|\leqslant e_\lambda
\expo{-\eta[d_\star(\delta,\gamma)-v_\lambda|t|]_+}$. Using the triangle inequality
$d_\star(\delta,\gamma)\geqslant d_\star(\gamma',\gamma)-z_\delta$ and
$[x-z]_+\geqslant [x]_+-z$ for $z\geqslant0$, one obtains
\[
\expo{-\eta\left[d_\star(\delta,\gamma)-v_\lambda|t|\right]_+}\;\leqslant\;
\expo{-\eta\left[d_\star(\gamma',\gamma)-v_\lambda|t|\right]_+}\,\expo{\eta z_\delta}\;.
\]
Hence
\[
\bigl|u_t(\gamma',\gamma)\bigr|\;\leqslant\;C_\ast\,e_\lambda\,
\expo{-\eta\left[d_\star(\gamma',\gamma)-v_\lambda|t|\right]_+}\sum_{\bl''\in\s L}
\expo{-(\nu_\ast-\eta)\frac{|\bl''-\bl'|_1}{\ell}}\;,
\]
and the last sum equals $m^{\rm sp}_{\nu_\ast-\eta}$ by \eqref{eq:m-sp}, which is finite
since $\eta<\nu_\ast$.
\end{proof}
\smallskip

\begin{proof}[Proof of Theorem~\ref{thm:gevrey-cone}]
Let us start with item (i). For $K>0$ let us introduce the Fourier truncation 
$w_K(\bx):=\int_{\{|\bk|\leqslant K\}}\dd m_w(\bk)\;\expo{\ii\bk\cdot\bx}$. Since the disc
$\{|\bk|\leqslant K\}$ is symmetric, $w_K$ is real. Moreover
$\norm{w_K}_{\rm F}\leqslant\norm{w}_{\rm F}$ and
\[
\norm{w-w_K}\;\leqslant\;|m_w|\bigl(\{|\bk|>K\}\bigr)\;\leqslant\;C_w\,\expo{-aK^\beta}\;.
\]
Let $h_K:=h_{B,\mu}+\varsigma w_K$. By Duhamel's formula,
\[
\expo{\ii th_\varsigma}-\expo{\ii th_K}\;=\;\ii\varsigma\int_0^t\dd s\;\expo{\ii(t-s)h_\varsigma}
(w-w_K)\expo{\ii sh_K}\;,
\] hence
\begin{equation}\label{eq:gevrey-duhamel}
\bigl\|\expo{\ii th_\varsigma}-\expo{\ii th_K}\bigr\|\;\leqslant\;|\varsigma||t|\,C_w\,
\expo{-aK^\beta}\;.
\end{equation}
 Set
$\lambda_K:=(4\expo{\sqrt2}\ell K)^{-1}$ and assume $\lambda_K\leqslant1$. Since
$\kappa(\lambda)\leqslant2\sqrt2\,\expo{\sqrt2}\lambda$ for $\lambda\leqslant1$, one has
$\sqrt2\,\kappa(\lambda_K)\ell|\bk|\leqslant4\expo{\sqrt2}\lambda_K\ell K=1$ for
$|\bk|\leqslant K$. Therefore
\[
\nu_{w_K}(\lambda_K)\;=\;\int_{\{|\bk|\leqslant K\}}\dd|m_w|(\bk)\;\Bigl(\expo{\sqrt2\kappa(\lambda_K)\ell|\bk|}
-1\Bigr)\;\leqslant\;(\expo{}-1)\,\norm{w}_{\rm F}\;=\;\bar\nu_w\;.
\]
The proof of Theorem~\ref{thm:light-cone}\,(i) uses only the finiteness of
$\nu_{w_K}(\lambda_K)$, which holds since $m_{w_K}$ has compact support. Applied to $h_K$
at rate $\lambda_K$, and using $e_{\lambda_K}\leqslant1+\expo{}$, it gives
\[
\bigl|\ip{\chi_{\gamma'}}{\expo{\ii th_K}\chi_\gamma}\bigr|\;\leqslant\;(1+\expo{})\,
\expo{|\varsigma|\bar\nu_w|t|}\,\expo{-\frac{\lambda_K}{2\sqrt2}d_\star(\gamma,\gamma')}\;.
\]
Together with \eqref{eq:gevrey-duhamel}, this yields
\begin{equation}\label{eq:gevrey-two-terms}
\bigl|\ip{\chi_{\gamma'}}{\expo{\ii th_\varsigma}\chi_\gamma}\bigr|\;\leqslant\;
|\varsigma||t|\,C_w\,\expo{-aK^\beta}+(1+\expo{})\,\expo{|\varsigma|\bar\nu_w|t|}\,
\expo{-\frac{\lambda_K}{2\sqrt2}d_\star(\gamma,\gamma')}\;.
\end{equation}
Let $d_\star:=d_\star(\gamma,\gamma')$. If $d_\star\geqslant1$, choose
$K:=\ell^{-1}d_\star^{\sfrac{1}{1+\beta}}$. Then
$\lambda_K=(4\expo{\sqrt2})^{-1}d_\star^{-\sfrac{1}{1+\beta}}\leqslant1$, and the two exponents
in \eqref{eq:gevrey-two-terms} become
\[
aK^\beta\;=\;\frac{a}{\ell^{\beta}}\,d_\star^{\theta}\;,\qquad
\frac{\lambda_K}{2\sqrt2}\,d_\star\;=\;\frac{1}{8\sqrt2\,\expo{\sqrt2}}\,d_\star^{\theta}\;,
\]
both at least $c_\beta d_\star^\theta$, which gives (i). If $d_\star<1$, the left--hand side of (i)
is at most $1$, while the right--hand side is at least
$(1+\expo{})\expo{-c_\beta}\geqslant1$, since $c_\beta\leqslant(8\sqrt2\,\expo{\sqrt2})^{-1}<
\log(1+\expo{})$.
Item 
(ii) follows as in the proof of Theorem~\ref{thm:light-cone} (ii). With $\delta=(\bl'',r')$
running over the Landau level of $\gamma'$ and $z_\delta:=\sfrac{|\bl''-\bl'|_1}{\ell}$,
\[
\bigl|u_t(\gamma',\gamma)\bigr|\;\leqslant\;C_\ast\sum_{\delta\in\Gamma}\expo{-\nu_\ast z_\delta}\,
\bigl|\ip{\chi_\delta}{\expo{\ii th_\varsigma}\chi_\gamma}\bigr|\;.
\]
By the triangle inequality,
$d_\star(\delta,\gamma)\geqslant d_\star(\gamma',\gamma)-z_\delta$. Since
$x\mapsto x^\theta$ is subadditive on $[0,\infty)$ for $0<\theta<1$, this implies
$d_\star(\delta,\gamma)^\theta\geqslant d_\star(\gamma',\gamma)^\theta-z_\delta^\theta$.
When $d_\star(\gamma',\gamma)\leqslant z_\delta$ the right--hand side is non--positive,
and otherwise $d_\star(\gamma',\gamma)^\theta\leqslant(d_\star(\gamma',\gamma)-z_\delta)^\theta
+z_\delta^\theta$. Hence, by (i),
\[
\bigl|\ip{\chi_\delta}{\expo{\ii th_\varsigma}\chi_\gamma}\bigr|\;\leqslant\;
\Bigl(C_w|\varsigma||t|+(1+\expo{})\,\expo{|\varsigma|\bar\nu_w|t|}\Bigr)\,
\expo{-c_\beta d_\star(\gamma',\gamma)^\theta}\,\expo{c_\beta z_\delta^\theta}\;.
\]
Summing over $\delta$, i.e.\ over $\bl''\in\s L$, produces the factor
$M'_\beta$.
This sum is finite because $\theta<1$.
\end{proof}

\smallskip

\begin{proof}[Proof of Lemma~\ref{lem:rotation}]
We follow the proof of \cite[Prop.~3.8]{DeNittis-AQL}, with the roles of the two
subspaces exchanged: $V$ is rotated \emph{into} $\HH_{\Lambda'}$ rather than into the
orthogonal complement of a second subspace. If $\epsilon=1$, the claim follows from
$\norm{\n E_{\Lambda'}}=1$. Let now $\epsilon<1$.
In the cosine--sine decomposition (Step~1) one takes an orthonormal basis
$\{\phi_j\}_{j=1}^N$ of $V$ of eigenvectors of $\pi_V\pi_{\Lambda'}\pi_V\restriction_V$, and measures
the angles from $\HH_{\Lambda'}$, namely $\norm{\pi_{\Lambda'}\phi_j}=\cos(\theta_j)$ and consequently 
$\norm{(\unit-\pi_{\Lambda'})\phi_j}=\sin(\theta_j)\leqslant\epsilon<1$, so that all $\theta_j<\sfrac\pi2$ and
$\phi_j=\cos(\theta_j)\varrho_j+\sin(\theta_j)\psi_j$ with $\varrho_j\in\HH_{\Lambda'}$,
$\psi_j\in\HH_{\Lambda'}^\perp$ orthonormal. The rotation of Steps~2 and~4 then gives an even
unitary $U=\expo{\Sigma}$ with $Ua^\sharp(\phi_j)U^*=a^\sharp(\varrho_j)$ and
\[
\norm{A-UAU^*}\;\leqslant\;2\norm\Sigma\norm A\;\leqslant\;2\norm A\sum_{j=1}^N\theta_j\;\leqslant\;
\pi\,N\,\epsilon\,\norm A\;,
\]
by $\theta\leqslant\sfrac{\pi}{2}\sin(\theta)$. Step~3 is replaced by the following observation:
$A_0:=UAU^*$ belongs to $\rr A({\rm span}\{\varrho_j\})\subseteq\rr A_{\Lambda'}$, hence
$\n E_{\Lambda'}(A_0)=A_0$, and since $\norm{\n E_{\Lambda'}}=1$,
\[
\bigl\|A-\n E_{\Lambda'}(A)\bigr\|\;=\;\bigl\|(A-A_0)-\n E_{\Lambda'}(A-A_0)\bigr\|\;\leqslant\;
2\norm{A-A_0}\;\leqslant\;2\pi\,N\,\epsilon\,\norm A\;.
\]
No parity assumption on $A$ is needed.
\end{proof}

\smallskip

\begin{proof}[Proof of Theorem~\ref{thm:almost-local}]
Let $\Lambda':=\Lambda^\star_n(\gamma_0)$ and
$V:=\expo{\ii th_\varsigma}\HH_\Lambda$. Since $\tau^\varsigma_t$ is the Bogoliubov
automorphism of $\expo{\ii th_\varsigma}$, one has $\tau^\varsigma_t(A)\in\rr A(V)$ and
$\dim V\leqslant|\Lambda|$. A unit vector of $V$ has the form
$\expo{\ii th_\varsigma}\sum_{\gamma\in\Lambda}c_\gamma\chi_\gamma$ with
$\norm c_1\leqslant(\sfrac{|\Lambda|}{m(\Lambda)})^{\sfrac{1}{2}}$, as in the proof of
\cite[Lem.~3.9]{DeNittis-AQL}. Hence
\[
\bigl\|(\unit-\pi_{\Lambda'})\pi_V\bigr\|\;\leqslant\;\left(\frac{|\Lambda|}{m(\Lambda)}
\right)^{\frac12}\,\s T_n(\Lambda,t)\;,
\]
and Lemma~\ref{lem:rotation} with $N\leqslant|\Lambda|$ gives \eqref{eq:local-bound}.
For item (i),
 let $\gamma\in\Lambda$. Since $\imath_{\Lambda'}\psi\in\HH_{\Lambda'}$ for every
$\psi$, the orthogonal projection gives the smaller error, and by
Corollary~\ref{cor:ineq:1},
\[
\bigl\|(\unit-\pi_{\Lambda'})\expo{\ii th_\varsigma}\chi_\gamma\bigr\|^2\;\leqslant\;
\bigl\|(\unit-\imath_{\Lambda'})\expo{\ii th_\varsigma}\chi_\gamma\bigr\|^2\;\leqslant\;
c_+\sum_{\delta\notin\Lambda'}\bigl|u_t(\delta,\gamma)\bigr|^2\;.
\]
For $\delta\notin\Lambda'$ one has $d_\star(\delta,\gamma)\geqslant
d_\star(\delta,\gamma_0)-d_\star(\gamma,\gamma_0)>n-q_\Lambda$. We group these $\delta$ into
the shells $j<d_\star(\delta,\gamma)\leqslant j+1$, $j\geqslant J:=\lfloor n-q_\Lambda\rfloor$.
By Lemma~\ref{lem:d-phi-geometry}\,(iii) for $\phi_\star$, each shell contains at most
$\kappa_{\phi_\star}(2+j)^4(1+r_\Lambda)^2$ sites, and by Theorem~\ref{thm:light-cone}\,(ii) each
term is at most $C^2\expo{-2\eta[j-v_\lambda|t|]_+}$. If $J\geqslant v_\lambda|t|$, then
\[
\begin{aligned}
\sum_{\delta\notin\Lambda'}\bigl|u_t(\delta,\gamma)\bigr|^2\;&\leqslant\;C'(1+r_\Lambda)^2
\sum_{j\geqslant J}(2+j)^4\,\expo{-2\eta(j-v_\lambda|t|)}\\&\leqslant\;C''(1+r_\Lambda)^2
(1+n)^4\,\expo{-2\eta(n-q_\Lambda-v_\lambda|t|)}\;,
\end{aligned}
\]
with constants independent of $\Lambda$, $n$ and $t$. Taking square roots and the maximum
over $\gamma\in\Lambda$ gives the bound on $\s T_n$. If instead $J<v_\lambda|t|$, then
$[n-q_\Lambda-v_\lambda|t|]_+<1$, and the trivial bound $\s T_n\leqslant1$ has the same
form, with the constant enlarged by $\expo{\eta}$.
For the bound of the seminorms, set $Q:=q_\Lambda+v_\lambda|t|$. By \eqref{eq:local-bound} and the bound
on $\s T_n$,
\[
\begin{aligned}
\bigl\|\tau^\varsigma_t(A)-\n E_{\Lambda^\star_n(\gamma_0)}(\tau^\varsigma_t(A))\bigr\|
\;&\leqslant\;2\pi C\,\mu_\Lambda(1+r_\Lambda)\,(1+n)^{2}\expo{-\eta[n-Q]_+}\,\norm A\;.
\end{aligned}
\]
Multiply both sides by $(1+n)^k$.
For $n\leqslant Q$ the right--hand side is at most a constant times
$\mu_\Lambda(1+r_\Lambda)(1+Q)^{k+2}\norm A$. For $n=Q+s$ with $s>0$, the inequality
$1+Q+s\leqslant(1+Q)(1+s)$ and $\sup_{s>0}(1+s)^{k+2}\expo{-\eta s}<\infty$ give the same
bound. Since $\mu_\Lambda\geqslant1$, because $m(\Lambda)\leqslant1$, the term $\norm A$ in the
seminorm is absorbed, and the bound on $\norm{\tau^\varsigma_t(A)}^\star_{k,\gamma_0}$
follows.
For item (ii)
the same argument applies, with Theorem~\ref{thm:gevrey-cone} (ii) in
place of Theorem~\ref{thm:light-cone} (ii). The shell sum becomes
\[
\sum_{j\geqslant J}(2+j)^4\,\expo{-2c_\beta j^\theta}\;,
\]
which decays faster than any power of $J$, while the prefactor of
Theorem~\ref{thm:gevrey-cone} is bounded for $t$ in compact sets.
In both cases all the seminorms
$\norm{\tau^\varsigma_t(A)}^\star_{k,\gamma_0}$ are finite, so that
$\tau^\varsigma_t(A)\in\rr A_\infty$ by Proposition~\ref{prop:algebras-invariant}.
\end{proof}

\smallskip

\begin{proof}[Proof of Corollary~\ref{cor:L-almost-local}]
By Theorem~\ref{theo:core-perturbed}, $\rr A_{\rm loc}\subset\rr D(\n L_\varsigma)$ and
$\n L_\varsigma(a(\phi))=-a(h_\varsigma\phi)$ for $\phi\in\s D(h_B)$. For a frame field
$a_\gamma$, with $\gamma=(\bl,r)$, this gives
\[
\n L_\varsigma(a_\gamma)\;=\;-(\epsilon_r-\mu)\,a_\gamma-\varsigma\,a(w\chi_\gamma)\;.
\]
Moreover, $\n L_\varsigma(a^*_\gamma)=\n L_\varsigma(a_\gamma)^*$. Since $a_\gamma\in\rr A_{\rm loc}
\subset\rr A_\infty$, it suffices to show that $a(w\chi_\gamma)\in\rr A_\infty$.
Fix $\gamma_0$, let $\Lambda'_n:=\Lambda^\star_n(\gamma_0)$, and let
$q:=d_\star(\gamma,\gamma_0)$. Since $\n E_{\Lambda'_n}(a(\psi))=a(\pi_{\Lambda'_n}\psi)$ and
$\norm{a(\psi)}=\norm\psi$, and arguing as in the proof of Theorem~\ref{thm:almost-local},
\[
\bigl\|a(w\chi_\gamma)-\n E_{\Lambda'_n}\bigl(a(w\chi_\gamma)\bigr)\bigr\|^2\;=\;
\bigl\|(\unit-\pi_{\Lambda'_n})w\chi_\gamma\bigr\|^2\;\leqslant\;c_+\sum_{\delta\notin\Lambda'_n}
\bigl|[N_w]_{\delta,\gamma}\bigr|^2\;,
\]
because $\ip{S^{-1}\chi_\delta}{w\chi_\gamma}=[N_w]_{\delta,\gamma}$. Now $N_w=W_wG$ by
Lemma~\ref{lem:frame-calculus}. Since $w\in\bb W^\star_{\nu,p}$ and $G$ is energy--diagonal and
exponentially localized, Lemma~\ref{lem:conv-diagonal} gives
$|[N_w]_{\delta,\gamma}|\leqslant C\,\xi_{\eta,p}(d_\star(\delta,\gamma))$ for some $C,\eta>0$.
For $\delta\notin\Lambda'_n$ one has $d_\star(\delta,\gamma)>n-q$. Summing over the shells
$j<d_\star(\delta,\gamma)\leqslant j+1$, each containing at most $\kappa_{\phi_\star}(2+j)^4(1+r)^2$
sites by Lemma~\ref{lem:d-phi-geometry} (iii), yields
\[
\sum_{\delta\notin\Lambda'_n}\bigl|[N_w]_{\delta,\gamma}\bigr|^2\;\leqslant\;
C'(1+r)^2\sum_{j\geqslant\lfloor n-q\rfloor}(2+j)^4\,\expo{-2\eta j^p}\;,
\]
which decays faster than any power of $n$. Hence all the seminorms
$\norm{a(w\chi_\gamma)}^\star_{k,\gamma_0}$ are finite, and $a(w\chi_\gamma)\in\rr A_\infty$ by
Proposition~\ref{prop:algebras-invariant}.
Finally, every $A\in\rr A_{\rm loc}$ is a polynomial in finitely many $a^\sharp_\gamma$.
Since $\n L_\varsigma$ is a $\ast$--derivation on its domain, $\n L_\varsigma(A)$ is a finite
sum of products of the $a^\sharp_\gamma$ and of the $\n L_\varsigma(a^\sharp_\gamma)$, all of
which lie in $\rr A_\infty$. Since $\rr A_\infty$ is a $\ast$--algebra
\cite[Thm.~4.9]{DeNittis-AQL}, $\n L_\varsigma(A)\in\rr A_\infty$.
\end{proof}

\renewcommand{\refname}{References}

\end{document}